\pdfoutput=1
\documentclass[11pt]{article}
\usepackage[margin=1in]{geometry}
\usepackage{amsmath,amssymb,amsthm,booktabs,enumitem,xcolor}
\usepackage{pgfplots}
\pgfplotsset{compat=1.16}
\usetikzlibrary{arrows.meta}
\usepackage[colorlinks=true,linkcolor=blue!50!black,citecolor=blue!50!black,urlcolor=blue!50!black]{hyperref}
\newtheorem{theorem}{Theorem}
\newcommand{\thmadp}{Theorem~\ref{thm:lb}(b)}
\newtheorem{lemma}[theorem]{Lemma}
\newtheorem{conjecture}[theorem]{Conjecture}
\newtheorem{proposition}[theorem]{Proposition}
\newtheorem{corollary}[theorem]{Corollary}
\theoremstyle{definition}\newtheorem{definition}{Definition}
\theoremstyle{remark}\newtheorem{remark}{Remark}
\theoremstyle{plain}\newtheorem*{observation}{Observation (one random reserve for all buyer values)}
\newcommand{\idea}[1]{\paragraph{#1}}
\newcommand{\step}[2]{\medskip\noindent\textbf{Step #1: #2.}}
\newcommand{\E}{\mathbb{E}}
\newcommand{\FB}{\mathrm{FB}}
\setlist{itemsep=2pt,topsep=4pt}
\title{Improved Welfare Bounds for Buyer-Offering\\ with a Reserve in Bilateral Trade}
\author{Saurav Bellam\\ \small The University of Texas at Austin\\ \small \texttt{sauravbellam@utexas.edu}}
\date{December 2026}
\begin{document}
\maketitle

\begin{abstract}
In bilateral trade, the best fixed price guarantees about $0.738$ of the optimal social welfare, and no fixed price can do better. Dobzinski and Shaulker (2026) showed that another simple mechanism beats this barrier:
the buyer makes a take-it-or-leave-it offer, but may not offer less than a reserve price; some reserve always secures $0.746$ of the optimal welfare. How much can \emph{buyer-offering with a reserve} guarantee?
We show that the answer lies between $0.784$ and $0.8016$; the bounds known before were $0.746$ and $0.8883$.
For the lower bound, we bound the welfare of one buyer under many reserves at once; after a logarithmic change of variables these bounds form a convex
program, and the final inequalities are certified by computer in interval arithmetic. The reserve can be drawn at random using the seller's distribution alone; for a buyer with finitely many values there is also, up to an arbitrarily small loss, such a reserve that uses the buyer's distribution alone.
For the upper bound, we construct an instance on which every reserve obtains at most $\rho^\ast\approx 0.8015$, a constant with a closed form in terms of the exponential integral, and we show that no other buyer is worse for the seller of this instance.
When the seller has only two possible costs we determine the guarantee exactly; its worst case is approximately $0.8706$.
Gains from trade behave differently: against a two-cost seller the mechanism always obtains $2/3$ of the first best, and this is tight, but in general it has no constant-factor guarantee.
The bound $2/3$ extends to every set of allowed offers, on either side: with two types on one side, no such price menu guarantees more than a reserve or a cap does.
Without a reserve the guarantee against a seller with $k$ costs is exactly $1-(1-1/k)^k$, which decreases from $3/4$ for two costs to the known bound $1-1/e$.
We also state a conjecture for the exact guarantee with $k\ge 3$ costs and show that the methods apply to seller-offering with a price cap. Several of the results are formalized in Lean~4.
\end{abstract}



\section{Introduction}

\subsection{The problem}

A seller owns an item that is worth a private cost $c$ to him, and a buyer values it at a private value $v$; the two numbers are drawn independently from known
distributions. Whenever $v>c$ the item should change hands. Myerson and Satterthwaite~\cite{MS83} showed that, in general, no mechanism that is individually rational, incentive compatible
and budget balanced achieves this. A large literature therefore asks how close \emph{simple} mechanisms come to the first best, for two
objectives: \emph{social welfare}, the value of whoever ends up with the item, and \emph{gains from trade}, the increase in welfare that is due to trade.

\paragraph{Two simple mechanisms, and why each falls short.} Two mechanisms have served as benchmarks for welfare.
\begin{itemize}
\item \emph{A fixed price.} The designer posts a price, and trade takes place if both parties agree to it. The designer can tune the price to the two distributions, but the mechanism learns nothing from the traders except a yes or a no. The best fixed price guarantees exactly a $0.73802\ldots$ fraction of the optimal welfare~\cite{JGC26,LDYSLZ26}; this value was approached in a series of papers~\cite{BD21,KPV22,LRW23,CW23,GdK26}.
\item \emph{The buyer's offer.} The buyer names a take-it-or-leave-it price, and the seller accepts if it covers his cost. Now the price reacts to the buyer's value. But the buyer maximizes her own profit and shades her offer, so some efficient trades are lost. The guarantee is $1-1/e\approx0.632$, even for correlated values, and no more~\cite{DS24}.
\end{itemize}
The two mechanisms fail for opposite reasons: a fixed price ignores what the traders know, and an offer lets the informed party exploit what she knows.

\paragraph{Buyer-offering with a reserve.} Dobzinski and Shaulker~\cite{DS26} combined the two. The designer announces a \emph{reserve} $r$; the buyer may offer any price $p\ge r$; the seller accepts if the price covers his cost. The seller keeps a dominant strategy. With $r=0$ this is the buyer's offer, and a buyer who offers exactly $r$ behaves as under the fixed price $r$. They proved that for every pair of distributions some reserve obtains a $0.746$ fraction of the optimal welfare. This made it the first mechanism shown to beat every fixed price.

\begin{figure}[ht]
\centering
\begin{tikzpicture}[x=50cm,y=1cm,font=\small]
\draw[thick,-{Stealth[length=2.5mm]}] (0,0)--(0.292,0);
\fill[black!12] (0.126,-0.12) rectangle (0.2683,0.12);
\fill[blue!45] (0.164,-0.12) rectangle (0.1816,0.12);
\draw[thick] (0,0)--(0.292,0);
\foreach \x/\lab in {0.012/0.632,0.118/0.738,0.126/0.746,0.164/0.784,0.1816/0.8016,0.2683/0.8883}
  \draw[thick] (\x,-0.16)--(\x,0.16);
\node[below,align=center] at (0.012,-0.2) {$0.632$\\[-1pt]\footnotesize buyer's offer~\cite{DS24}};
\node[above,align=center] at (0.088,0.2) {\footnotesize best fixed price~\cite{JGC26,LDYSLZ26}\\[-1pt]$0.738$};
\draw[thin] (0.100,0.45)--(0.118,0.18);
\node[below,align=center] at (0.134,-0.2) {$0.746$\\[-1pt]\footnotesize \cite{DS26}};
\node[above,align=center,blue!50!black] at (0.1728,0.2) {\textbf{this paper}\\[-1pt]$0.784$\quad$0.8016$};
\node[below,align=center] at (0.2683,-0.2) {$0.8883$\\[-1pt]\footnotesize second best~\cite{LQW26}};
\end{tikzpicture}
\caption{Welfare guarantees in bilateral trade, as fractions of the optimal welfare. The guarantee of buyer-offering with a reserve was known to lie in $[0.746,\,0.8883]$ (grey); Theorems~\ref{thm:lb} and~\ref{thm:ub} place it in $[0.784,\,0.8016]$ (blue).}
\label{fig:line}
\end{figure}
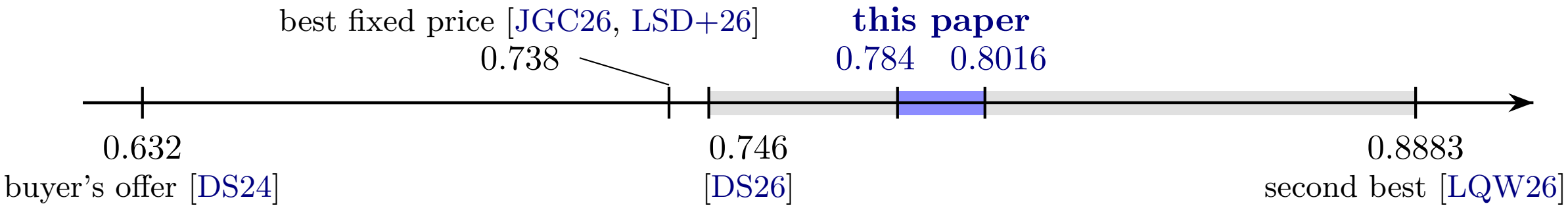

\paragraph{The question.} \emph{How much of the optimal welfare can buyer-offering with a reserve guarantee?} Before this paper the answer was known to lie between $0.746$~\cite{DS26} and $0.8883$, the guarantee of the second best~\cite{LQW26}, which bounds every mechanism of this kind. We show that it lies between $0.784$ and $0.8016$ (Figure~\ref{fig:line}), we determine it exactly in several special cases, and we show that gains from trade behave differently.

\subsection{What a reserve does: an example}\label{sec:example}

The whole paper is about one trade-off, and it is visible in the smallest example. Let the seller's cost be $0$ or $1$, each with probability $\frac12$.

\emph{Without a reserve, a buyer with a high value shades her offer.} A buyer with value $v=1.5$ can offer the price $1$, which both sellers accept, for a profit of $0.5$; or she can offer the price $0$, which only the seller with cost $0$ accepts, for a profit of $1.5\cdot\frac12=0.75$. She makes the low offer, and the trade with the seller of cost $1$, which would have gained $0.5$, is lost.

\emph{A reserve stops the shading.} Under the reserve $r=0.6$ her cheapest offer is $0.6$, with profit $(1.5-0.6)\cdot\frac12=0.45$. Now the price $1$ is better for her, she trades with both sellers, and the outcome is efficient.

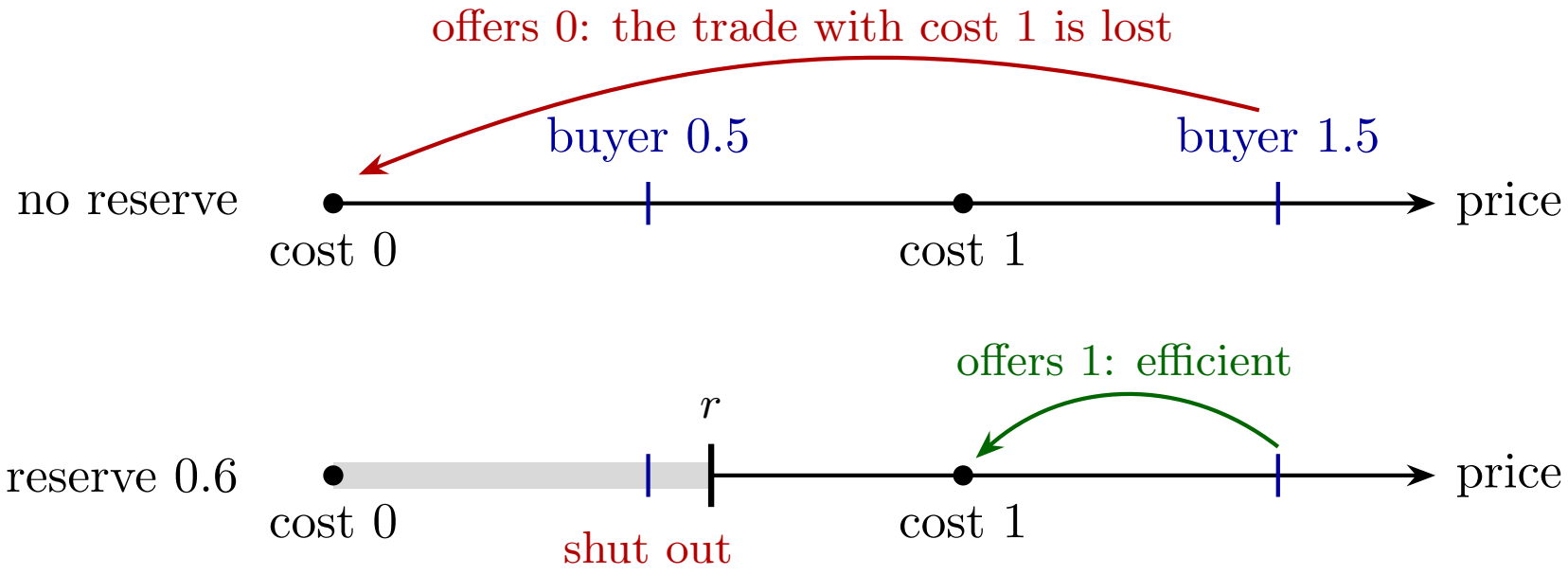
\begin{figure}[ht]
\centering
\begin{tikzpicture}[x=4.4cm,y=1cm,font=\small]
\node[anchor=east] at (-0.12,1.9) {no reserve};
\draw[thick,-{Stealth[length=2mm]}] (0,1.9)--(1.75,1.9) node[right] {price};
\fill (0,1.9) circle (2pt) node[below=2pt] {cost $0$};
\fill (1,1.9) circle (2pt) node[below=2pt] {cost $1$};
\draw[thick,blue!60!black] (1.5,1.75)--(1.5,2.05) node[above] {buyer $1.5$};
\draw[thick,blue!60!black] (0.5,1.75)--(0.5,2.05) node[above] {buyer $0.5$};
\draw[-{Stealth[length=2mm]},red!70!black,thick] (1.47,2.55) to[bend right=18] node[midway,above,font=\footnotesize] {offers $0$: the trade with cost $1$ is lost} (0.04,2.1);
\node[anchor=east] at (-0.12,0) {reserve $0.6$};
\draw[thick,-{Stealth[length=2mm]}] (0,0)--(1.75,0) node[right] {price};
\fill[black!15] (0,-0.09) rectangle (0.6,0.09);
\draw[very thick] (0.6,-0.22)--(0.6,0.22) node[above=1pt,font=\footnotesize] {$r$};
\fill (0,0) circle (2pt) node[below=2pt] {cost $0$};
\fill (1,0) circle (2pt) node[below=2pt] {cost $1$};
\draw[thick,blue!60!black] (1.5,-0.15)--(1.5,0.15);
\draw[thick,blue!60!black] (0.5,-0.15)--(0.5,0.15);
\node[below=3pt,font=\footnotesize,red!70!black] at (0.5,-0.15) {shut out};
\draw[-{Stealth[length=2mm]},green!40!black,thick] (1.5,0.2) to[bend right=40] node[midway,above,font=\footnotesize] {offers $1$: efficient} (1.02,0.12);
\end{tikzpicture}
\caption{The two losses. Without a reserve, a buyer with a high value makes a low offer and misses the sellers with intermediate costs. A reserve forces a better offer, and shuts out the buyers below it. A good reserve balances the two.}
\label{fig:twolosses}
\end{figure}

\emph{But a reserve shuts out buyers with low values.} A buyer with value $0.5$ would have traded with the seller of cost $0$. Under the reserve $0.6$ every allowed offer exceeds her value, and that trade is lost (Figure~\ref{fig:twolosses}).

So a reserve trades off two losses. A \emph{high} reserve shuts out the buyers whose values lie below it. A \emph{low} reserve lets a buyer with a high value make a low offer, which the sellers with intermediate costs reject. Which loss matters more depends on the buyer's distribution, and the designer picks the reserve after seeing it.

\paragraph{One random reserve against every buyer value.} A single observation turns this into a problem that can be attacked. For a fixed seller, the welfare lost under a given reserve and the first-best welfare are both \emph{linear} in the buyer's distribution. Suppose we find one \emph{random} reserve whose expected loss is at most a $\lambda$ fraction of the first-best welfare \emph{for every single buyer value}. Averaging over the buyer's distribution, the random reserve loses at most a $\lambda$ fraction overall, so some reserve in its support does too. The designer never has to randomize; the random reserve is a device for the proof. (It also shows that the seller's distribution alone is enough to choose a good reserve, if the reserve may be random.)

For a seller with two costs this program can be carried out completely. The best random reserve can be written down, and the guarantee is exactly $\rho_2=0.8706\ldots$ (Theorem~\ref{thm:two}), against exactly $\frac34$ without a reserve (Theorem~\ref{thm:m1}). Section~\ref{sec:twocost} does this as a warm-up. The rest of the paper asks what remains of this picture when the seller's cost has an arbitrary distribution.

\subsection{Results}

\paragraph{The main result: the guarantee lies in $[0.784,\,0.8016]$.}
\begin{itemize}
\item \textbf{A lower bound for all distributions (Theorem~\ref{thm:lb}).} For every pair of distributions some reserve obtains at least $0.784$ of the optimal welfare,
which improves the bound $0.746$ of~\cite{DS26}. The margin over the best fixed price grows from $0.008$ to $0.046$.
\item \textbf{An upper bound (Theorem~\ref{thm:ub}).} There are distributions for which every reserve obtains at most $\rho^\ast=0.80150\ldots$ of the optimal
welfare, a constant with a closed form in terms of the exponential integral. The only earlier upper bound we are aware of for reserves that may depend on both distributions is the value $0.8883$ inherited from the second best~\cite{LQW26}; the bound $0.7159$ of~\cite{DS26} concerns reserves that depend on the seller's distribution only and must work for every buyer value. In particular the guarantee is strictly smaller than that of the second best. For the seller of our instance the bound is exact: no other buyer distribution does better (Proposition~\ref{prop:exact}; its three explicit conditions are verified in ball arithmetic).
\end{itemize}
The range of the guarantee thus shrinks from a width of $0.142$ to a width of $0.018$.
\begin{itemize}
\item \textbf{One distribution is enough (Proposition~\ref{prop:oneside}).} The bound $0.784$ is achieved by a randomized reserve that depends on the seller's distribution only, for every single buyer value. For a buyer with finitely many values it is also achieved, up to an arbitrarily
small loss, by a randomized reserve that depends on the buyer's distribution only, against every seller; this second part is an existence statement. The second statement uses that the welfare bound behind Theorem~\ref{thm:lb} is convex in the seller's distribution. In~\cite{DS26} a single reserve chosen from the seller's distribution is shown to obtain $0.71$, and at most $0.7159$, for every buyer value. For fixed prices, the analogous statement, that one distribution suffices for the full guarantee, is known~\cite{CW23}; see also~\cite{LRW23} for the buyer's distribution.
\end{itemize}

\paragraph{Exact answers when one side is simple.}
\begin{itemize}
\item \textbf{Two-cost sellers, welfare (Theorem~\ref{thm:two}).} If the cost takes two values, the low one with probability $f$, the guarantee is exactly
$R(\sqrt{1-f})$ with $R(q)=\frac{1+2q^3+q^4}{1+q^2+2q^3}$; the worst case over $f$ is $\rho_2=0.870617\ldots$.
\item \textbf{What the reserve is worth (Theorem~\ref{thm:m1}).} Without a reserve the guarantee is determined exactly for every number of costs: against a seller with $k$ costs plain buyer-offering obtains $1-(1-1/k)^k$ of the optimal welfare, and no more. These constants, $1,\frac34,\frac{19}{27},\dots$, decrease to $1-1/e$, so the theorem interpolates between the efficient case of a single cost and the bound of~\cite{DS24}, including its tightness. Set against the results above, it measures the effect of the reserve: against two-cost sellers the guarantee rises from $0.75$ to $0.8706$, and for all sellers from $0.632$ to at least $0.784$.
\item \textbf{Seller-offering with a price cap (Theorem~\ref{thm:so}, Corollary~\ref{cor:sogft}).} In the mirror-image mechanism the seller makes the offer and the designer caps the price.
The same method gives its exact welfare guarantee against a buyer with two values. The worst case is again $\rho_2$, on the same instance as for two-cost sellers,
although welfare is not symmetric between the two sides. The gains-from-trade results transfer by symmetry.
\item \textbf{A canonical randomized reserve and a conjecture (Lemma~\ref{lem:greedy}, Proposition~\ref{prop:k3}, Conjecture~\ref{conj:k}).} For a seller with finitely many costs we describe one
randomized reserve with the following property: if any randomized reserve has an expected loss of at most a $\lambda$ fraction of the first-best welfare for every
buyer value, then this one does. It reduces the three-cost case of Conjecture~\ref{conj:k}, which states the exact guarantee for every number of costs, to an explicit
inequality in four real variables.
\end{itemize}

\paragraph{Gains from trade behave differently.}
\begin{itemize}
\item \textbf{Two costs: exactly $2/3$; in general: nothing (Theorems~\ref{thm:twothirds} and~\ref{thm:gft}).} With a two-cost seller the mechanism obtains at least $2/3$ of the
first-best gains from trade, and this is tight; with $Tn$ costs and $T$ buyer values it can obtain as little as about $\frac1T+\frac{T-1}{nT}$, so there is no
constant guarantee. For plain buyer-offering this is known~\cite{BDK21}; the theorem shows that no reserve helps.
\item \textbf{Price menus (Theorem~\ref{thm:menus}).} A reserve and a cap are two ways of restricting the offers of one party. Suppose the designer may choose which party makes the offer and \emph{any} set of allowed prices. With two types on one side the gains-from-trade guarantee is still exactly $2/3$: the lower bound is that of the reserve and of the cap, and we give instances with two costs and two values on which every such mechanism obtains at most $2/(3-\delta)$ of the first best. The statement is about deterministic mechanisms; on the same instances a lottery over whether a low offer is transmitted obtains almost all of the first best (Remark~\ref{rem:lottery}).
\end{itemize}

Table~\ref{tab:results} summarizes the results.

\begin{table}[ht]
\centering\small
\begin{tabular}{llllc}
\toprule
Seller & Objective & Lower bound & Upper bound & Result\\
\midrule
general & welfare & $0.784$ & $\rho^\ast=0.8015\ldots$ & Thms.~\ref{thm:lb}, \ref{thm:ub}\\
general, one-sided reserve & welfare & $0.784$ & $\rho^\ast$ & Prop.~\ref{prop:oneside}\\
general & gains from trade & --- & no constant & Thm.~\ref{thm:gft}\\
two costs & welfare & $\rho_2=0.8706\ldots$ & $\rho_2$ & Thm.~\ref{thm:two}\\
two costs & gains from trade & $2/3$ & $2/3$ & Thm.~\ref{thm:twothirds}\\
$k\ge3$ costs & welfare & $0.784$ & $\rho_k$ (conjectured tight) & Conj.~\ref{conj:k}\\
$k$ costs, no reserve & welfare & $1-(1-1/k)^k$ & $1-(1-1/k)^k$ & Thm.~\ref{thm:m1}\\
general, no reserve & welfare & $1-1/e$ & $1-1/e$ & \cite{DS24}\\
\midrule
two types, any price menu & gains from trade & $2/3$ & $2/3$ & Thm.~\ref{thm:menus}\\
\midrule
two buyer values (price cap) & welfare & $\rho_2$ & $\rho_2$ & Thm.~\ref{thm:so}\\
two buyer values (price cap) & gains from trade & $2/3$ & $2/3$ & Cor.~\ref{cor:sogft}\\
\bottomrule
\end{tabular}
\caption{Guarantees of buyer-offering with a reserve. A lower bound holds for every instance in the class; an upper bound is witnessed by an instance. The two rows ``no reserve'' concern plain buyer-offering and are there for comparison; all other rows allow the best reserve. The previous lower bound for general distributions was $0.746$~\cite{DS26}. In the second row (``one-sided reserve'') the reserve is random and depends on the seller's distribution only or, with $0.784-\varepsilon$ in place of $0.784$ and for buyers with finitely many values, on the buyer's distribution only. In the row ``$k\ge3$ costs'' the value of the instance is computed in Appendix~\ref{sec:conj} for $k=3$ (it gives $\rho_3<0.849634$); for $k\ge4$ the constant $\rho_k$ is a numerical value. The last two rows concern seller-offering with a price cap (Appendix~\ref{sec:so}). The row ``any price menu'' concerns the wider class of Appendix~\ref{sec:menus}, in which either party may make the offer, from an arbitrary set of allowed prices, and instances in which one side has two types.}
\label{tab:results}
\end{table}

\subsection{The ideas behind the proofs}

\paragraph{The lower bound: why $0.746$ was hard to beat, and what beats it.} By the observation of Section~\ref{sec:example}, it is enough to find one random reserve that does well against every single buyer value. The proof has four ideas, and each answers a specific obstacle.

\emph{(1) Why bounding one reserve at a time is not enough.} The analysis of~\cite{DS26}, and part (b) of our Lemma~\ref{lem:pair}, bound the welfare of a value $v$ under each reserve of the mixture separately, by the worst seller that is consistent with two
numbers: the \emph{level} of the reserve and the level of $v$ (the level of a price is the fraction of its first-best welfare that is obtained without trade). The worst seller for a reserve $r$ has no costs just below $r$ and makes the buyer indifferent among all prices above $r$. But this seller is harmless for the other reserves of the mixture: a
slightly higher reserve already forces a much better offer. So the separate bounds charge the designer for a different adversary at every reserve, and no single seller is that bad for all of them. We show that this route has a ceiling: even with the best possible bound in terms of the two levels (Lemma~\ref{lem:pair}(b), which is attained) and with any number of reserves, it gives at most about $0.7634$ (a numerical value; Remark~\ref{rem:limits}).

\emph{(2) All reserves face the same seller.} Part (c) of Lemma~\ref{lem:pair} keeps one seller for all reserves. If the buyer's profit under the reserve $r_i$ is $\pi_i$, then the seller's distribution function at a price $c\in[r_i,v)$ is at most $\pi_i/(v-c)$, because
otherwise the price $c$ would be more profitable (Figure~\ref{fig:hyperbola} in Section~\ref{sec:lb}). This caps how much of the seller's mass can lie between two consecutive reserves, and so it ties the outcome under $r_i$ to the outcome under $r_{i+1}$. With these links the adversary can no longer be
worst at every reserve, and the guarantee rises from $0.76$ to $0.775$.

\emph{(3) Logarithms make the links convex.} The link between two reserves reads $E(r_{i+1})-E(r_i)\le\pi_i\,\ln\frac{v-r_i}{v-r_{i+1}}$, where $E(x)=\E[(x-c)^+]$. It contains a product of two unknowns, and the set of solutions is not convex. Writing $\pi_i=e^{\zeta_i}$ and $v-r_i=e^{\ell_i}$ and taking
logarithms of both sides gives $\ln\bigl(E(r_{i+1})-E(r_i)\bigr)\le\zeta_i+\ln(\ell_i-\ell_{i+1})$, whose right-hand side is concave. All the constraints become convex in $(\ell,\zeta)$, and so does the objective. For a convex program a lower bound on the
minimum can be proved by exhibiting multipliers; this is why the last step of the proof is a list of certificates that can be checked, and not a search.

\emph{(4) The mixture should depend on the seller.} A mixture that is the same for every seller still faces a different seller at every buyer value: in the worst cases of the joint bound, the seller that hurts a buyer with a high value has much more mass at low costs than the seller that hurts a buyer with a low value. The designer knows the seller. We let the weights depend on one number, the probability that the seller accepts the reserve whose level is $\frac45$. Sellers with different values of this number are bad for different buyers, so within each class of sellers the mixture can concentrate on the buyers who are at risk. The two facts that tie this number to the joint bound are linear in the same logarithmic variables, so the certificates are of the same kind, one list for each of fourteen classes of sellers. The guarantee rises to $0.784$ (\thmadp). Numerically, rules of this kind stop near $0.785$ (see Remarks~\ref{rem:limits} and~\ref{rem:howfar}), so closing the gap to $\rho^\ast$ calls for reserves that use more of the seller's distribution than its levels.

In numbers: an explicit mixture of $71$ reserves gives $0.775$ against every buyer value, and fourteen mixtures of $39$ reserves, one for each class of sellers, give $0.784$.

\paragraph{The upper bound: an instance on which every reserve is equally bad.} To defeat every reserve, both losses of Section~\ref{sec:example} must be present at every price. The seller's costs follow an ``equal-revenue'' law, so that one high buyer type is indifferent between all
prices in a range; whatever reserve is chosen in that range, she offers exactly the reserve and misses all the costs above it. Below her there is a density of low buyer types, chosen so that raising the reserve shuts out new buyers at exactly the rate at which it repairs the high buyer's offer. Then \emph{every} reserve loses the same welfare. The equal-loss condition is a linear
differential equation that can be solved with the exponential integral, and optimizing two parameters gives $\rho^\ast$.

\paragraph{The exact results: one inequality each.} The lower bound for two-cost sellers follows the program of Section~\ref{sec:example}. Requiring the pointwise condition
with equality for low values determines the randomization, and the remaining constraints reduce to one inequality whose slack is an explicit
perfect square. The same linear program bounds the guarantee from below for every seller distribution, and on a finite grid of reserves and buyer values it gives the exact value by linear programming duality; we solve it in closed form
only for two costs. For sellers with finitely many costs we show that the program always has a canonical solution, in which the reserve is as high
as the buyers inside the range of costs allow (Lemma~\ref{lem:greedy}); only the buyers above the top cost then remain to be checked. Without a reserve, the buyer's optimality bounds the loss by a product of ratios of cumulative probabilities, and the AM--GM inequality gives $1-(1-1/k)^k$. For gains from trade, the instance without a constant guarantee repeats the bad pattern of the buyer's offer at $T$ different scales, so that a reserve can repair it at one scale only.

\subsection{Relation to earlier work}

\paragraph{Background.} For welfare, the benchmark is the fixed-price mechanism. Blumrosen and Dobzinski~\cite{BD21} showed that a suitably randomized price guarantees a
$1-1/e$ fraction of the optimal welfare; Kang, Pernice and Vondr\'ak~\cite{KPV22} improved this slightly, and Liu, Ren and Wang~\cite{LRW23} and Cai and
Wu~\cite{CW23} showed that the best fixed-price guarantee is at least $0.71$ and $0.72$, respectively, and at most $0.7381$, an interval that Giambartolomei and de Keijzer~\cite{GdK26} narrowed to $[0.7292,0.73805]$. Its exact value, $0.73802\ldots$, was recently determined by
Jiang, Gao and Cai~\cite{JGC26} and by Lin, Shi, Dong, Li, Yu and Zhang~\cite{LDYSLZ26}. Letting the buyer make a take-it-or-leave-it offer also guarantees $1-1/e$, even for correlated values, and no more than that~\cite{DS24}.

For buyer-offering with a reserve, \cite{DS26} proved the guarantee $0.746$. They also showed that a reserve chosen from
the seller's distribution alone guarantees $0.71$ for every buyer value, and at most $0.7159$ in that pointwise sense. The exact guarantee when the reserve
may depend on both distributions is not determined in~\cite{DS26}. One upper bound is inherited from the class of all mechanisms that are Bayesian incentive compatible and interim individually rational and run no expected deficit: Liu, Qin and Wang~\cite{LQW26} show that the second-best welfare is at least a $0.8882\ldots$ fraction of the first best and that this constant is sharp, so no mechanism in that class, and in particular no buyer-offering mechanism with a reserve, can guarantee more than $0.8883$.

For gains from trade, no fixed price guarantees a constant fraction of the first best~\cite{BD14,BD21}. Blumrosen and Mizrahi~\cite{BM16} showed that the seller-offering mechanism obtains a $1/e$ fraction when the buyer's distribution has a monotone hazard rate; without such an assumption neither the seller-offering nor, by symmetry, the buyer-offering mechanism guarantees a constant fraction (see~\cite[footnote~2]{BDK21}). The random-offerer mechanism, which runs the seller-offering and
buyer-offering mechanisms with equal probability, obtains half of the second best~\cite{BCWZ17} and a constant fraction of the first best~\cite{DMSW22},
a constant that was improved in~\cite{Fei22} (see also~\cite{HW25}), to $1/\pi$ by Jo~\cite{Jo26} and, more recently, to $1/e$ by Bei, Wu and Zhou~\cite{BWZ26}. Liu, Qin, Ren and Wang~\cite{LQRW26} show that the second best itself always obtains at least half of the first-best gains from trade, and that this constant is sharp.

\paragraph{Comparison with Dobzinski and Shaulker~\cite{DS26}.} We keep their mechanism, their indexing of reserves and buyer values by levels, and their outline: a bound for a single buyer value, a finite family of reserves, and a program over the buyer's distribution.
Their bound for a single value is the Tradeoff Lemma: for a reserve $r$ and a value $v>r$ it bounds the welfare ratio from below in terms of the level of $r$ and of the ratio $r/v$, and their Neighborhood Lemma bounds $r/v$ in terms of the two levels. A matrix with one entry for each of $19$ reserves and each of $20$ intervals of buyer values, and a linear program over the weights of the intervals, give $0.746$.
Every entry is a bound over all sellers for one reserve, so the entries that meet one buyer value need not be attained by the same seller. Three steps lead from $0.746$ to $0.784$, and only the first is available to an analysis of that kind.
\begin{enumerate}[label=(\roman*)]
\item \emph{Exact entries.} Lemma~\ref{lem:pair}(b) is the best possible bound in terms of the two levels: it is attained (Remark~\ref{rem:pair}). With $40$ reserves it gives $0.76$. With any number of reserves it gives at most about $0.7634$ (Remark~\ref{rem:limits}; a numerical value), and since the entries are exact, no bound of one reserve against one value in terms of levels gives more.
\item \emph{Joint inequalities.} (J1)--(J4) of Lemma~\ref{lem:pair}(c) hold for one seller, one value $v$ and all the reserves below $v$ at once. Of these, (J3) and (J4) concern one reserve each and imply the bound of part~(b). The other two connect different reserves: (J1) orders the buyer's profits, $\pi_1\ge\dots\ge\pi_n$, and (J2), the link stated above, limits the seller's mass between two consecutive reserves by the buyer's profit under the lower one.
They exclude the adversary of step~(i), who answers every reserve with a different seller. A mixture of $71$ reserves then gives $0.775$, and numerically this argument stops near $0.778$.
\item \emph{Weights that depend on the seller.} In the linear program of~\cite{DS26}, and in the two steps above, the levels and their weights are the same for every seller. In \thmadp{} the weights depend on the probability that the seller accepts the reserve of level $\frac45$, and two further inequalities, (K1) and (K2) in its proof, connect this number with (J1)--(J4). This gives $0.784$.
\end{enumerate}
Two further differences concern the statements. The bounds $0.71$ and $0.7159$ of~\cite{DS26} for reserves chosen from the seller's distribution are about a single deterministic reserve, and the authors point out that a distribution over reserves might do better; Proposition~\ref{prop:oneside}(a) shows that it obtains $0.784$. And for reserves that may depend on both distributions we know of no upper bound before Theorem~\ref{thm:ub} other than the one inherited from the second best.

\paragraph{Comparison with Jiang, Gao and Cai~\cite{JGC26}.} Their paper determines the guarantee of the best fixed price. They write the gain of a posted price in terms of two integral transforms, one of each distribution, remove the seller by passing to the worst-case seller of~\cite{LRW23}, and obtain a one-dimensional control problem for the buyer. This problem is not convex, but it becomes strictly convex when the control is replaced by its logarithm, and its first-order conditions then yield the optimum in closed form.
Their result cannot bound our mechanism, for two reasons. First, it is a statement about fixed prices, whose guarantee, $0.7380\ldots$, is below the bound of~\cite{DS26}. Second, the reduction rests on the fact that the welfare of a posted price is a bilinear expression in the two distributions. Under buyer-offering the price is the buyer's best response to the seller's distribution, and it changes with her value and with the reserve; the welfare of a reserve is not such an expression, and the worst seller depends on the buyer's value, which is the difficulty that the joint inequalities deal with.
What we take from~\cite{JGC26} is the idea that constraints with products of unknowns can become convex in logarithmic variables. The variables are different (the logarithms of the profits $\pi_i$ and of the distances $v-r_i$, for one buyer value and several reserves), the program is finite-dimensional, and convexity is used to certify a lower bound by multipliers on finitely many intervals, not to solve the problem: unlike~\cite{JGC26} we do not obtain the exact constant.

\subsection{What is proved by hand, by computer, and in Lean}

The results rest on three kinds of argument, and we keep them apart.
\begin{itemize}
\item \emph{Proofs in the text.} Every theorem has a proof in the text. In two places the last step of a proof is a finite computation: the certificates of Theorem~\ref{thm:lb}, and the numerical value of the closed forms in Theorem~\ref{thm:ub} and Proposition~\ref{prop:exact}.
\item \emph{Certified computations.} The computational steps of both parts of Theorem~\ref{thm:lb} are checked by short programs in interval arithmetic, and the constants of Theorem~\ref{thm:ub} and the conditions of Proposition~\ref{prop:exact} are enclosed in ball arithmetic. The programs perform no optimization: they check certificates that are supplied with the paper, or evaluate closed forms.
\item \emph{Formal proofs.} The following have been formalized in the Lean proof assistant: the lower bounds of Theorems~\ref{thm:twothirds} and~\ref{thm:m1}; the lower bound of Theorem~\ref{thm:two} for buyers with finitely many values; Theorem~\ref{thm:gft} for a variant of its instance, with slightly different constants and the same conclusion; and two explicit instances. The bounds for general distributions, Theorems~\ref{thm:lb} and~\ref{thm:ub}, have \emph{not} been formalized; for Theorem~\ref{thm:lb}, the inequalities of Lemma~\ref{lem:pair}(b) and~(c) are formalized for sellers with finite support, and the reduction to levels and the final computation are not.
\end{itemize}
Appendix~\ref{sec:status} gives the details. The conjecture for sellers with three or more
costs remains open.

\subsection{How to read this paper}

Section~\ref{sec:model} defines the model. Section~\ref{sec:twocost} is a warm-up: it determines both guarantees exactly for two-cost sellers, and it shows in closed form the ideas that the general results use.
\begin{itemize}
\item Section~\ref{sec:lb} proves the lower bound for all distributions, and Section~\ref{sec:ub} the upper bound.
\item Section~\ref{sec:gft} shows that there is no constant guarantee for gains from trade, and Section~\ref{sec:open} lists open questions.
\item The appendices contain the further results: buyer-offering without a reserve (Appendix~\ref{sec:m1}); the conjecture for sellers with more costs and the canonical randomized reserve (Appendix~\ref{sec:conj}); seller-offering with a price cap (Appendix~\ref{sec:so}); the exactness of the upper bound for its seller (Appendix~\ref{sec:exact}); the Lean formalization and the computations (Appendix~\ref{sec:status}); randomized reserves that depend on one of the two distributions only (Appendix~\ref{sec:oneside}); and the extension of the gains-from-trade bound for two types to arbitrary sets of allowed offers (Appendix~\ref{sec:menus}).
\end{itemize}
Sections~\ref{sec:lb}, \ref{sec:ub} and~\ref{sec:gft} can be read independently of one another.

\section{Model}\label{sec:model}

This section fixes the model, the benchmark and the notation, and ends with two observations that organize the rest of the paper.

\paragraph{Setting.} A seller owns one item and has a private cost $c\ge0$ with distribution function $F$, so that $F(p)=\Pr[c\le p]$. A buyer has a private value $v\ge0$ with distribution $G$.
The two are independent, both have finite mean, and both distributions are known to the designer and to the buyer. An \emph{instance} is a pair $(F,G)$.

The \emph{welfare} of an outcome is $v$ if trade occurs and $c$ otherwise. Its \emph{gains from trade} are $v-c$ if trade occurs and $0$ otherwise. The first-best benchmarks are
\[W^\ast(F,G)=\E[\max(v,c)]\qquad\text{and}\qquad\FB(F,G)=\E[(v-c)^+],\]
and $W^\ast=\E[c]+\FB$.

\begin{definition}[Buyer-offering with a reserve]
The designer announces a reserve $r\ge0$. The buyer, knowing her value $v$, either stays out or offers a price $p\ge r$. The seller accepts if and only if $c\le p$, and then
trade takes place at price $p$. The buyer's expected profit from offering $p$ is $(v-p)F(p)$, and from staying out it is $0$; she chooses an offer that maximizes her
profit. \emph{Plain buyer-offering} is the case $r=0$.
\end{definition}

A profit-maximizing offer exists. A price above $v$ never gives a positive profit, so the buyer may restrict attention to staying out and to the prices in $[r,v]$; and $F$ is nondecreasing and right-continuous, hence upper semicontinuous, so the profit $(v-p)F(p)$ attains its maximum on $[r,v]$.

We write $W_r(F,G)$ and $\mathrm{GFT}_r(F,G)$ for the expected welfare and the expected gains from trade of buyer-offering with reserve $r$, for a given rule by which the buyer breaks ties (see the next paragraph); thus $W_r=\E[c]+\mathrm{GFT}_r$.

\paragraph{Ties.} When several offers maximize the buyer's profit, the outcome depends on how she breaks the tie. All our lower bounds hold for every tie-breaking rule.
Our upper bounds also hold for every rule: where an instance relies on an indifferent buyer, we perturb it so that her preference becomes strict.

\begin{definition}[Guarantee]
Let $\mathcal C$ be a class of instances. The \emph{welfare guarantee} of buyer-offering with a reserve on $\mathcal C$ is
\[\inf_{(F,G)\in\mathcal C}\ \sup_{r}\ \frac{W_r(F,G)}{W^\ast(F,G)},\]
and its \emph{gains-from-trade guarantee} is defined in the same way with $\mathrm{GFT}_r$ and $\FB$. When no class is mentioned, $\mathcal C$ consists of all instances. To make the two quantities well defined, $W_r$ and $\mathrm{GFT}_r$ are evaluated here with ties broken against the objective; by the preceding paragraph, the bounds of this paper hold for every other tie-breaking rule as well.
\end{definition}

In the literature the guarantee is called the approximation ratio. In the notation of~\cite{DS26}, $c=v_s$, $v=v_b$, $F=F_s$, $G=F_b$ and $W^\ast$ is the optimal welfare
$\mathrm{OPT}$; their main theorem states that the welfare guarantee is at least $0.746$.

\paragraph{Sellers with finitely many costs.} Suppose $F$ has finite support. A price that is not one of the seller's costs is accepted by exactly the same seller types as
the largest cost below it, at a higher price. Such a price is never better for the buyer, and it produces the same trades. So we may assume that the buyer chooses among
staying out, the reserve itself, and the costs above the reserve.

\paragraph{Notation.} A few symbols keep their meaning throughout. The mean cost is $m=\E[c]$. For a value $x$, $E(x)=\E[(x-c)^+]$ is its first-best gain and $w^\ast(x)=m+E(x)=\E[\max(x,c)]$ its first-best welfare, so that $W^\ast=\int w^\ast\,dG$.
The letter $\rho$, with various decorations, denotes a guarantee, that is, a fraction of the first-best welfare, and $\lambda=1-\rho$ the corresponding loss fraction. Losses are written $L$: $L(r,v)$ is the welfare lost by the value $v$ under the reserve $r$ (in Appendix~\ref{sec:so}, $L(r,c)$ is the welfare lost by the cost $c$ under the cap $r$), $L(r)$ is its
expectation over $v\sim G$, and $L$ alone is a loss that does not depend on the reserve. A randomized reserve is a probability measure $\mu$ on reserves. In the instances with a buyer value above all costs, that value is called $H$. The lower-case $\ell_i$, together with $\zeta_i$, is reserved for the logarithmic
variables of Lemma~\ref{lem:pair}(c).

\paragraph{What can go wrong: two kinds of missed trades.} A profit-maximizing buyer never trades at a price above her value, and the seller accepts only prices that cover his cost. So every trade that takes place has $c\le p\le v$ and a nonnegative gain: the mechanism never trades when it should not. Its only inefficiency is that some pairs with $v>c$ fail to trade, and the welfare lost by a value $v$ is the sum of the gains of those missed trades. There are two ways to miss a trade.
\begin{itemize}
\item \emph{The buyer is shut out.} Her value is below the reserve, so she cannot offer a price that she is willing to pay. She misses every seller whose cost is below her value.
\item \emph{The buyer shades her offer.} She offers a price $p<v$, and the sellers whose costs lie in $(p,v)$ reject it.
\end{itemize}
A higher reserve shuts out more buyers and leaves less room for shading. Every result of this paper is a statement about how well the two losses can be balanced.

\paragraph{One random reserve for all buyer values.} The designer chooses the reserve after seeing the buyer's distribution $G$, and a different $G$ may call for a different reserve. The following observation removes $G$ from the problem. It is elementary, and it is the starting point of the lower bounds in Theorems~\ref{thm:two}, \ref{thm:lb} and~\ref{thm:so} and of Lemma~\ref{lem:greedy}; each of those proofs repeats the short argument in its own notation. The proof of Theorem~\ref{thm:twothirds} uses the same averaging for gains from trade.

\begin{observation}
Fix the seller's distribution $F$. Let $L(r,v)\ge0$ be a measurable function that is at least the welfare lost by the value $v$ under the reserve $r$, for every tie-breaking rule, and let $0<\lambda<1$. Suppose that some probability measure $\mu$ on reserves satisfies
\[\int L(r,v)\,d\mu(r)\ \le\ \lambda\,w^\ast(v)\qquad\text{for every value }v.\]
Then for every buyer distribution $G$ some reserve obtains at least $(1-\lambda)\,W^\ast(F,G)$.
\end{observation}
\begin{proof}
Integrate the inequality over $v\sim G$ and exchange the order of integration:
\[\int\Bigl[\int L(r,v)\,dG(v)\Bigr]d\mu(r)\ \le\ \lambda\,W^\ast .\]
So for some reserve $r$ the inner integral, which is at least the welfare lost under $r$, is at most $\lambda\,W^\ast$.
\end{proof}
The reason is that, for a fixed seller, both the loss under a given reserve and the first-best welfare are \emph{linear} in the buyer's distribution. The measure $\mu$ is a \emph{randomized reserve}. The designer does not have to randomize: the proof picks one reserve from the support of $\mu$, using $G$. Read the other way, the observation says that a randomized reserve that satisfies the pointwise condition is good for every buyer distribution at once, and it depends on the seller's distribution only.

\section{Warm-up: two-cost sellers}\label{sec:twocost}

Before the general bounds we carry out the whole program for the simplest sellers, those with two possible costs. This is the setting of the example in Section~\ref{sec:example}, and here everything can be computed: we determine the guarantee exactly for both objectives. The section is a warm-up in a precise sense. Each idea that the general results need appears here in closed form.
\begin{itemize}
\item \emph{The two losses.} The buyer has only two prices worth offering, $c_1$ and $c_2$. A buyer with a value above $c_2$ may shade her offer down to $c_1$ and miss the seller with cost $c_2$, and a reserve above $c_1$ may shut out a buyer whose value lies between the costs.
\item \emph{A randomized reserve that is good against every buyer value.} For gains from trade a randomized reserve on two points suffices, and the answer is $2/3$ (Theorem~\ref{thm:twothirds}). For welfare the best randomized reserve is spread over the whole interval $(c_1,c_2]$, and the answer is an explicit function of $f$ whose worst case is $0.8706\ldots$ (Theorem~\ref{thm:two}).
\item \emph{A worst instance that makes the two losses equal.} In both tightness proofs the buyer has one low value, which a high reserve shuts out, and one high value, at which she is indifferent between a low offer and a high one. The instance of Section~\ref{sec:ub} is the continuous version of this pair.
\end{itemize}
What does not carry over is the closed form. For a general seller we cannot solve for the best randomized reserve, and Section~\ref{sec:lb} replaces the exact solution by a mixture of reserves whose quality is certified by computer.

Throughout this section the cost is $c_1$ with probability $f$ and $c_2$ with probability $1-f$, where $0\le c_1<c_2$ and $0<f<1$.

\subsection{Gains from trade}
\begin{theorem}\label{thm:twothirds}
Let the seller have two costs $c_1<c_2$. Then for every buyer distribution $G$ and every tie-breaking rule,
\[\max\bigl(\mathrm{GFT}_{c_1}(F,G),\ \mathrm{GFT}_{c_2}(F,G)\bigr)\ \ge\ \tfrac23\,\FB(F,G).\]
The constant $2/3$ cannot be improved, even when every reserve is allowed.
\end{theorem}
\idea{The idea.} Only two reserves are needed. The reserve $c_1$ restricts nothing; it loses only when a buyer with a value above $c_2$ shades her offer, and then the trade with the cost $c_2$, worth $\Delta_2$ below, is missed. The reserve $c_2$ forbids shading; it loses only the trades of the buyers between the two costs, worth $\Delta_1$. The key point is that a buyer who shades does so because it pays: her profit from the low offer is at least her profit from the high one, and this forces $\Delta_1\ge\Delta_2$. So the trade she keeps is worth at least as much as the trade she gives up, and the reserve $c_1$ never loses more than half of a buyer's first-best gains. Giving the reserve $c_1$ twice the weight of the reserve $c_2$ balances the two losses: this is the observation of Section~\ref{sec:model} with a randomized reserve on two points.

\begin{proof}
Write $f_1=f$ and $f_2=1-f$. Fix a buyer value $v$ and put
\[\Delta_1=(v-c_1)f_1,\qquad \Delta_2=(v-c_2)f_2.\]
By Section~\ref{sec:model} the buyer chooses among three offers:
\begin{center}
\begin{tabular}{lll}
\toprule
Offer & Buyer's profit & Gains from trade\\
\midrule
stay out & $0$ & $0$\\
price $c_1$ (accepted by cost $c_1$) & $\Delta_1$ & $\Delta_1$\\
price $c_2$ (accepted by both costs) & $(v-c_2)(f_1+f_2)$ & $\Delta_1+\Delta_2$\\
\bottomrule
\end{tabular}
\end{center}
Under reserve $c_1$ all three offers are allowed; under reserve $c_2$ the price $c_1$ is not. Let $\mathrm{GFT}_1(v)$ and $\mathrm{GFT}_2(v)$ be the gains
under reserves $c_1$ and $c_2$, and let $\FB(v)=(v-c_1)^+f_1+(v-c_2)^+f_2$ be the first best for this value.

\medskip\noindent\textbf{Claim.} $2\,\mathrm{GFT}_1(v)+\mathrm{GFT}_2(v)\ \ge\ 2\,\FB(v)$ for every $v$.
\begin{itemize}
\item \emph{Case $v\le c_1$.} Here $\FB(v)=0$. A profit-maximizing offer has nonnegative profit, and in this range that forces nonnegative gains.
\item \emph{Case $c_1\le v\le c_2$.} Here $\FB(v)=\Delta_1$. Under reserve $c_1$ the price $c_1$ gives profit $\Delta_1\ge0$ and the price $c_2$ gives a profit of at most $0$,
so the buyer posts $c_1$ (or $\Delta_1=0$); thus $\mathrm{GFT}_1=\Delta_1$. Also $\mathrm{GFT}_2\ge0$.
\item \emph{Case $v>c_2$.} Here $\FB(v)=\Delta_1+\Delta_2$. Under reserve $c_2$ the price $c_2$ gives a positive profit, so $\mathrm{GFT}_2=\Delta_1+\Delta_2$. Under reserve $c_1$ the buyer
posts $c_2$, giving $\mathrm{GFT}_1=\Delta_1+\Delta_2$, or $c_1$, giving $\mathrm{GFT}_1=\Delta_1$. In the second case optimality says $\Delta_1\ge(v-c_2)(f_1+f_2)\ge \Delta_2$, so
$2\Delta_1+(\Delta_1+\Delta_2)\ge2(\Delta_1+\Delta_2)$.
\end{itemize}
Taking the expectation over $v$ gives
\[2\,\E\,\mathrm{GFT}_1+\E\,\mathrm{GFT}_2\ \ge\ 2\,\FB,\qquad\text{and therefore}\qquad 3\max\bigl(\E\,\mathrm{GFT}_1,\ \E\,\mathrm{GFT}_2\bigr)\ \ge\ 2\,\FB.\]

\medskip\noindent\textbf{Tightness.} The instance has one buyer of each kind: a low buyer who is shut out by a high reserve, and a high buyer who shades under a low one. Its parameters are chosen so that the two losses are equal and the trade that every reserve keeps is small. Let $0<f<1$ and $0<x<1$, let the costs be $c_1=0$ and $c_2=1$, and let the buyer's value be $x$ with probability $1-x$ and
$H=\frac{1-fx}{1-f}>1$ with probability $x$ (the number $x$ serves on purpose both as the low value and as the probability of the high value; with this probability the two losses below coincide). The first-best gains split into three parts:
\begin{align*}
A&=(1-x)\,fx &&\text{(low buyer with cost $0$)},\\
B&=x\,fH &&\text{(high buyer with cost $0$)},\\
C&=x(1-f)(H-1) &&\text{(high buyer with cost $1$)},
\end{align*}
and the choice of $H$ gives $(H-x)f=H-1$, hence $C=fx(1-x)=A$. Under a reserve $r\le x$ the high buyer's profit from the price $r$ is at least $(H-x)f=H-1$, her
profit from the price $1$; in the worst case she posts a price below $1$ and the part $C$ is lost. Under a reserve $r>x$ the low buyer cannot trade and the part $A$ is lost.
Hence
\[\frac{\sup_r\mathrm{GFT}_r}{\FB}=\frac{A+B}{2A+B}=\frac{H+1-x}{H+2-2x},\]
which tends to $2/3$ as $f\to0$ and $x\to0$, because then $H\to1$. Decreasing $H$ slightly makes the high buyer's preference strict for every $r\le x$, so the same limit
holds under every tie-breaking rule.
\end{proof}

\subsection{Welfare}

For welfare the benchmark contains the seller's mean cost as well as the gains from trade, so a missed trade weighs less and the guarantee is higher. The price is that two reserves no longer suffice: the best randomized reserve has a density on the interval between the costs and an atom at the upper cost.

\begin{theorem}\label{thm:two}
Let the seller have two costs, and put $q=\sqrt{1-f}$. Then for every buyer distribution $G$ and every tie-breaking rule,
\[\sup_r W_r(F,G)\ \ge\ R(q)\,W^\ast(F,G),\qquad\text{where}\qquad R(q)=\frac{1+2q^3+q^4}{1+q^2+2q^3},\]
and for every $q\in(0,1)$ the constant $R(q)$ cannot be improved. The inequality already holds with the supremum restricted to the reserves in $(c_1,c_2]$. Consequently the welfare guarantee on the class of two-cost sellers is
\[\rho_2=\min_{q\in(0,1)}R(q)=0.870617\ldots,\]
attained at the root $q_0=0.56984\ldots$ of $q^3-q^2+2q-1$; $\rho_2$ is the real root of $7x^3-18x^2+23x-11$.
\end{theorem}
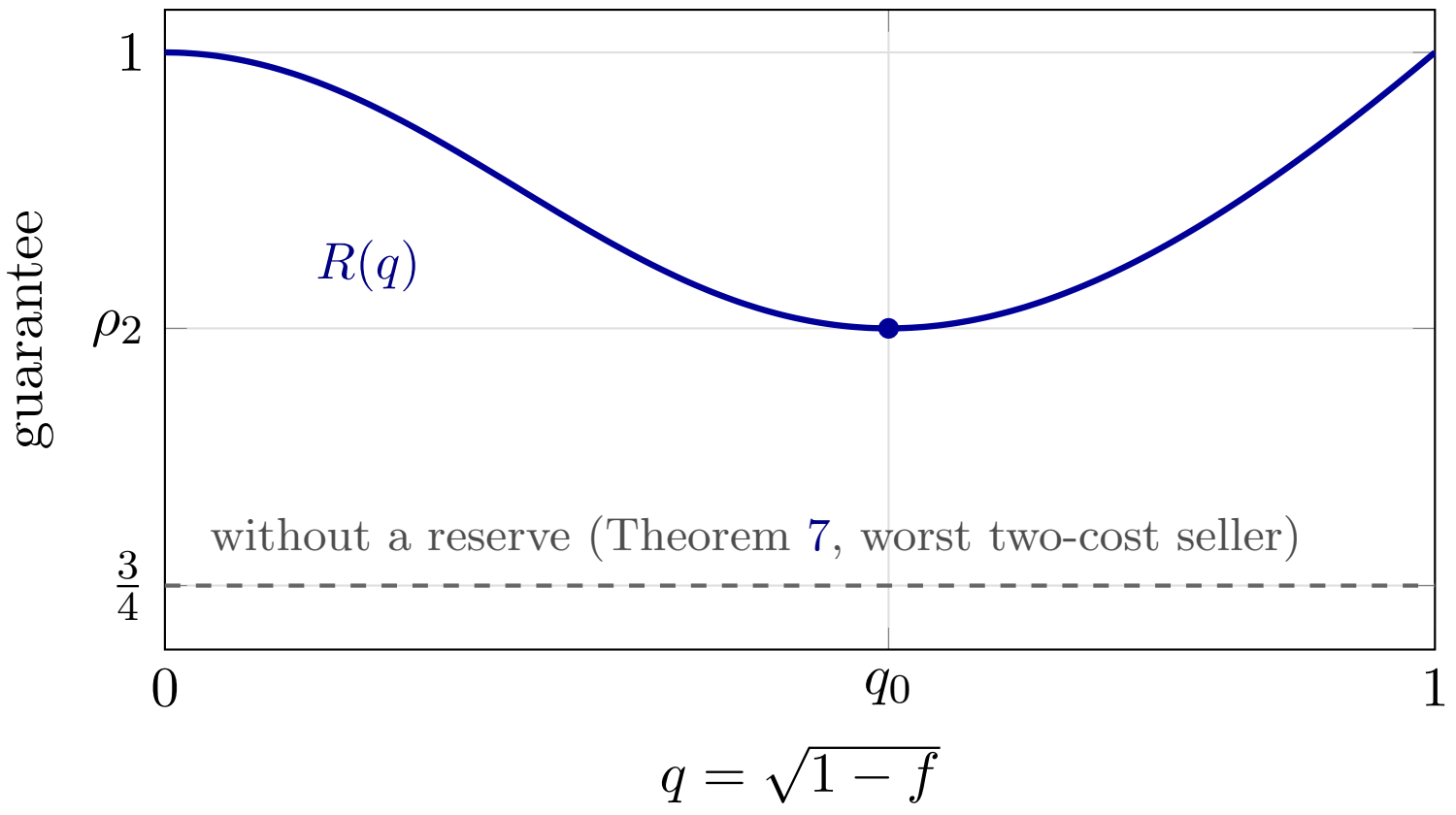
\begin{figure}[ht]
\centering
\begin{tikzpicture}
\begin{axis}[width=0.62\textwidth,height=0.36\textwidth,xmin=0,xmax=1,ymin=0.72,ymax=1.02,
 xlabel={$q=\sqrt{1-f}$},ylabel={guarantee},grid=major,grid style={gray!25},
 ytick={0.75,0.8706,1},yticklabels={$\frac34$,$\rho_2$,$1$},xtick={0,0.5698,1},xticklabels={$0$,$q_0$,$1$}]
\addplot[domain=0:1,samples=200,very thick,blue!60!black] {(1+2*x^3+x^4)/(1+x^2+2*x^3)};
\addplot[only marks,mark=*,mark size=1.8pt,blue!60!black] coordinates {(0.5698,0.8706)};
\addplot[dashed,thick,black!60] coordinates {(0,0.75) (1,0.75)};
\node[font=\small,blue!50!black] at (axis cs:0.16,0.90) {$R(q)$};
\node[font=\footnotesize,black!70,anchor=south west] at (axis cs:0.02,0.752) {without a reserve (Theorem~\ref{thm:m1}, worst two-cost seller)};
\end{axis}
\end{tikzpicture}
\caption{The welfare guarantee $R(q)$ against a two-cost seller whose low cost has probability $f=1-q^2$ (Theorem~\ref{thm:two}). The guarantee is $1$ when either cost is certain and is smallest, $\rho_2=0.8706\ldots$, at $q_0=0.5698\ldots$, that is, $f\approx0.675$. Without a reserve the guarantee on the class of two-cost sellers is $\frac34$.}
\label{fig:Rq}
\end{figure}

\begin{proof}
The idea is to find one \emph{randomized} reserve that is good against every buyer value at once, and then to average. The steps are as follows. Step~0 normalizes the costs to $0$ and $1$. Step~1 computes the loss of each buyer value under each reserve; its two terms are the two losses of Section~\ref{sec:model}. Step~2 is the averaging argument. Step~3 constructs the randomized reserve: the buyers with values below $1$, who can only be shut out, determine its distribution function completely, and the buyers with values above $1$, who can only shade, impose an upper bound on it. Step~4 shows that the two requirements are compatible exactly when $\rho\le R(q)$, because the slack is a perfect square. Step~5 finds the worst seller.

\step{0}{Normalization} A buyer with value below $c_1$ never trades and may be replaced by one with value $c_1$. Subtracting $c_1$ and dividing by $c_2-c_1$
maps welfare $W$ to $c_1+(c_2-c_1)W'$ and likewise the first best. As $W'\le W'^\ast$ and $c_1\ge0$, the ratio can only decrease when $c_1$ is replaced by $0$.
So let the costs be $0$ (probability $f$) and $1$ (probability $1-f$).

\step{1}{The loss of one buyer value under a reserve $r\in(0,1]$} A price in $[r,1)$ is accepted only by cost $0$, so the best such price is $r$; the price $1$
is accepted by both costs.
\begin{itemize}
\item If $0<v\le r$, the buyer cannot make a positive profit and may not trade. The loss is at most $fv$.
\item If $r<v\le1$, she posts $r$ and trades with cost $0$. This is efficient: no loss.
\item If $v>1$, she posts $r$ whenever $(v-r)f\ge v-1$, that is, whenever $v\le h(r):=\frac{1-rf}{1-f}$, and then misses the cost-$1$ seller: the loss is
$(1-f)(v-1)$. Otherwise she posts $1$ and nothing is lost.
\end{itemize}
Thus the loss of value $v$ under reserve $r$ is at most $L(r,v)$, and the first-best welfare of value $v$ is $w^\ast(v)$, where
\[L(r,v)=fv\,[v\le r]+(1-f)(v-1)\,[1<v\le h(r)],\qquad w^\ast(v)=fv+(1-f)\max(v,1),\]
and $[\cdot]$ equals $1$ if the condition inside holds and $0$ otherwise.

\step{2}{A randomized reserve suffices} Let $\lambda\in(0,1)$ and suppose a probability measure $\mu$ on $(0,1]$ satisfies
\begin{equation}\label{eq:star}\int L(r,v)\,d\mu(r)\ \le\ \lambda\,w^\ast(v)\qquad\text{for all }v\ge0.\end{equation}
Write $L(r)$ for the expected loss under reserve $r$ when $v\sim G$; by Step~1, $L(r)\le\E_{v\sim G}[L(r,v)]$. Integrating~\eqref{eq:star} over $v\sim G$ and exchanging the order of integration gives $\int L(r)\,d\mu(r)\le\lambda W^\ast$,
so some reserve loses at most $\lambda W^\ast$, that is, obtains at least $(1-\lambda)W^\ast$.

\step{3}{Constructing $\mu$} Put $\rho=1-\lambda$ and, for $x\in(0,1)$,
\[\mathrm{lo}(x)=\rho-\frac{\lambda(1-f)}{fx},\qquad\mathrm{up}(x)=\frac{\lambda(1-fx)}{f(1-f)(1-x)}.\]
Let $\mu$ have distribution function $M(x)=\max(0,\mathrm{lo}(x))$ on $(0,1)$ and an atom of mass $1-\mathrm{lo}(1)=\lambda/f$ at $r=1$. Since $M$ is continuous, $\mu$ has no other atom. We check~\eqref{eq:star}.
\begin{itemize}
\item For $v\in(0,1)$ it reads $fv(1-M(v))\le\lambda(fv+1-f)$. This is an equality when $\mathrm{lo}(v)\ge0$, by the definition of $\mathrm{lo}$, and it is
equivalent to $\mathrm{lo}(v)\le0$ otherwise.
\item For $v=1$ it reads $f\cdot\lambda/f\le\lambda$, an equality.
\item For $v>1$, the reserves with $v\le h(r)$ are those with $r\le x:=\frac{1-(1-f)v}{f}<1$. If $x\le0$ there is nothing to prove. If $x>0$ then
$(1-f)(v-1)=f(1-x)$ and $v=\frac{1-fx}{1-f}$, and~\eqref{eq:star} becomes $M(x)\le\mathrm{up}(x)$.
\end{itemize}
Hence $\mu$ is a probability measure satisfying~\eqref{eq:star} provided $\lambda/f\le1$ and $\mathrm{lo}(x)\le\mathrm{up}(x)$ on $(0,1)$. The latter is equivalent to
\[\frac{\rho}{\lambda}\ \le\ \Phi(x):=\frac{1-f}{fx}+\frac{1-fx}{f(1-f)(1-x)}\qquad\text{for all }x\in(0,1).\]

\step{4}{The minimum of $\Phi$} Write $f=1-q^2$ and $\Phi^\ast=\frac{1+2q^3+q^4}{q^2(1-q^2)}$. A direct computation gives
\[\Phi(x)-\Phi^\ast=\frac{(qx-q+x)^2}{x(1-x)(1-q^2)}\ \ge0,\]
with equality at $x=q/(1+q)$. Choose $\rho/\lambda=\Phi^\ast$. Then
\[\rho=\frac{\Phi^\ast}{1+\Phi^\ast}=R(q),\qquad\lambda=\frac{q^2(1-q^2)}{1+q^2+2q^3},\qquad\frac{\lambda}{f}=\frac{q^2}{1+q^2+2q^3}<1,\]
so the conditions of Step~3 hold, and by Step~2 some reserve obtains at least $R(q)\,W^\ast$.

\step{5}{The worst seller} $R'(q)$ has the sign of $q^3-q^2+2q-1$, an increasing cubic with a single root $q_0\in(0,1)$, and $R(0)=R(1)=1$. So $\min R=R(q_0)$.

\medskip\noindent\textbf{Tightness.} The point $x=q/(1+q)$ at which the square of Step~4 vanishes is the value of the low buyer in the worst instance. Let the buyer's value be $x=q/(1+q)$ with probability $1-x$ and $H=\frac{1-fx}{1-f}$ (approached from below) with probability $x$.
A reserve at most $x$ loses the trade between the high buyer and the cost-$1$ seller; a reserve above $x$ shuts out the low buyer. The two losses are equal,
and the resulting ratio is $R(q)$.
\end{proof}

\section{A lower bound for all distributions}\label{sec:lb}

Section~\ref{sec:twocost} found the best randomized reserve for a two-cost seller in closed form. For an arbitrary seller no closed form is available, and the proof changes character: we choose a randomized reserve from a restricted family, and we prove, with the help of a computer, that it is good against every buyer value.

This section proves in this way that for every pair of distributions some reserve obtains at least $0.784$ of the optimal welfare (Theorem~\ref{thm:lb}). The argument has three stages.
\begin{enumerate}[label=\arabic*.]
\item \emph{A common scale for prices} (Section~\ref{sec:levels}). We name every price by its \emph{level}, a number in $(0,1]$ that says how much of the first-best welfare is at stake at that price. Levels make it possible to describe a family of reserves, and a mixture over them, without knowing the seller.
\item \emph{The key lemma} (Section~\ref{sec:keylemma}). Lemma~\ref{lem:pair} bounds the welfare of one buyer value under one reserve, and then under many reserves at once \emph{for the same seller}. The second bound is the new ingredient.
\item \emph{A mixture of reserves and its certificate} (Sections~\ref{sec:fixedmix} and~\ref{sec:adapt}). By the observation of Section~\ref{sec:model} it suffices to find a mixture of reserves that is good against every single buyer value. In logarithmic variables the bounds of the lemma form a convex program, and the statement that a given mixture is good becomes a finite list of inequalities that a short program checks. One mixture for all sellers gives $0.775$; mixtures that depend on the seller through one number give $0.784$.
\end{enumerate}

\subsection{Levels: a common scale for prices}\label{sec:levels}

In this section $F$ and $G$ are arbitrary and the cost has a finite mean $m=\E[c]$. If $m=0$ the cost is $0$ almost surely and buyer-offering without a reserve is efficient, so let
$m>0$. For $x\ge0$ put
\[E(x)=\E\bigl[(x-c)^+\bigr]=\int_0^xF(t)\,dt,\qquad w^\ast(x)=m+E(x),\qquad \alpha(x)=\frac{m}{w^\ast(x)}.\]
The function $\alpha$ is continuous and nonincreasing, $\alpha(0)=1$, and $\alpha(x)\to0$ as $x\to\infty$. We call $\alpha(x)$ the \emph{level} of $x$: it is the fraction of the first-best
welfare of the value $x$ that is obtained when there is no trade. Dobzinski and Shaulker~\cite{DS26} index their candidate reserves by the same ratio, and the proof below follows their
framework: a pointwise bound in terms of levels, and then a finite choice of reserves.

Two examples show how to read a level. A value with level close to $1$ has little to gain from trade: even without trade it obtains almost all of its first-best welfare. A value with level close to $0$ lies far above most costs, and almost all of its first-best welfare comes from trade. The same holds for reserves: the reserve of level $0.8$ is a low price for this seller, and the reserve of level $0.1$ a high one. A buyer value $v$ can be shut out only by the reserves whose level is at most its own.

\begin{definition}[Pointwise ratio; reserve of a level]\label{def:levels}
For a reserve $r$ and a value $v$ let $\varrho_r(v)$ be the expected welfare of the value $v$ under the
reserve $r$, divided by $w^\ast(v)$, for the worst tie-breaking (the infimum over the buyer's best responses). For a level $s\in(0,1)$ we write $r(s)$ for the reserve with $\alpha(r(s))=s$; it exists because $\alpha$ is continuous, and it is unique because $E$ is strictly increasing where it is positive.
\end{definition}

\subsection{The key lemma: one buyer value against one reserve, and against many}\label{sec:keylemma}

Lemma~\ref{lem:pair} has three parts, in increasing strength.
\begin{itemize}
\item Part (a) says that trade never hurts: a value with level $a$ obtains at least the fraction $a$ of its first-best welfare under every reserve. This is all we use for the reserves that shut the value out.
\item Part (b) bounds the welfare of a value under \emph{one} reserve below it, in terms of the two levels. It is the best bound of this kind.
\item Part (c) treats \emph{all} the reserves below a value at once, for a single seller. It is stated in logarithmic variables, in which its inequalities are convex.
\end{itemize}

\begin{figure}[ht]
\centering
\begin{tikzpicture}
\begin{axis}[width=0.72\textwidth,height=0.40\textwidth,xmin=0,xmax=1.04,ymin=0,ymax=1.12,
 axis lines=left,xlabel={price $c$},ylabel={probability of acceptance},
 xtick={0.15,0.3,0.5,1},xticklabels={$r_i$,$p_i$,$r_{i+1}$,$v$},ytick={0,1},
 every axis x label/.style={at={(axis description cs:0.5,-0.12)},anchor=north},clip=false]
\addplot[domain=0.15:0.5,samples=60,draw=none,fill=blue!15] {0.2/(1-x)} \closedcycle;
\addplot[domain=0.15:0.8,samples=120,very thick,blue!60!black] {0.2/(1-x)};
\addplot[very thick,blue!60!black] coordinates {(0.8,1) (1,1)};
\addplot[thick,black,const plot] coordinates {(0,0.1) (0.15,0.22) (0.3,0.2857) (0.5,0.38) (0.65,0.55) (0.8,0.85) (1,0.85)};
\addplot[only marks,mark=*,mark size=1.8pt] coordinates {(0.3,0.2857)};
\node[blue!50!black,anchor=south east,font=\small] at (axis cs:0.74,0.78) {$\pi_i/(v-c)$};
\node[anchor=west,font=\small] at (axis cs:0.82,0.80) {$F$};
\node[font=\footnotesize,align=center] at (axis cs:0.33,0.12) {area $=\pi_i\ln\frac{v-r_i}{v-r_{i+1}}$};
\draw[dashed] (axis cs:0.15,0)--(axis cs:0.15,0.235);
\draw[dashed] (axis cs:0.5,0)--(axis cs:0.5,0.4);
\end{axis}
\end{tikzpicture}
\caption{The buyer's choice constrains the seller. If the value $v$ makes the profit $\pi_i$ under the reserve $r_i$, by offering $p_i$, then no other price in $[r_i,v)$ is more profitable, so the seller's distribution function $F$ (black) lies below the hyperbola $\pi_i/(v-c)$ and below $1$ (blue). The first-best gains between $r_i$ and the next reserve are the area under $F$, which is at most the shaded area. This is inequality (J2) of Lemma~\ref{lem:pair}.}
\label{fig:hyperbola}
\end{figure}
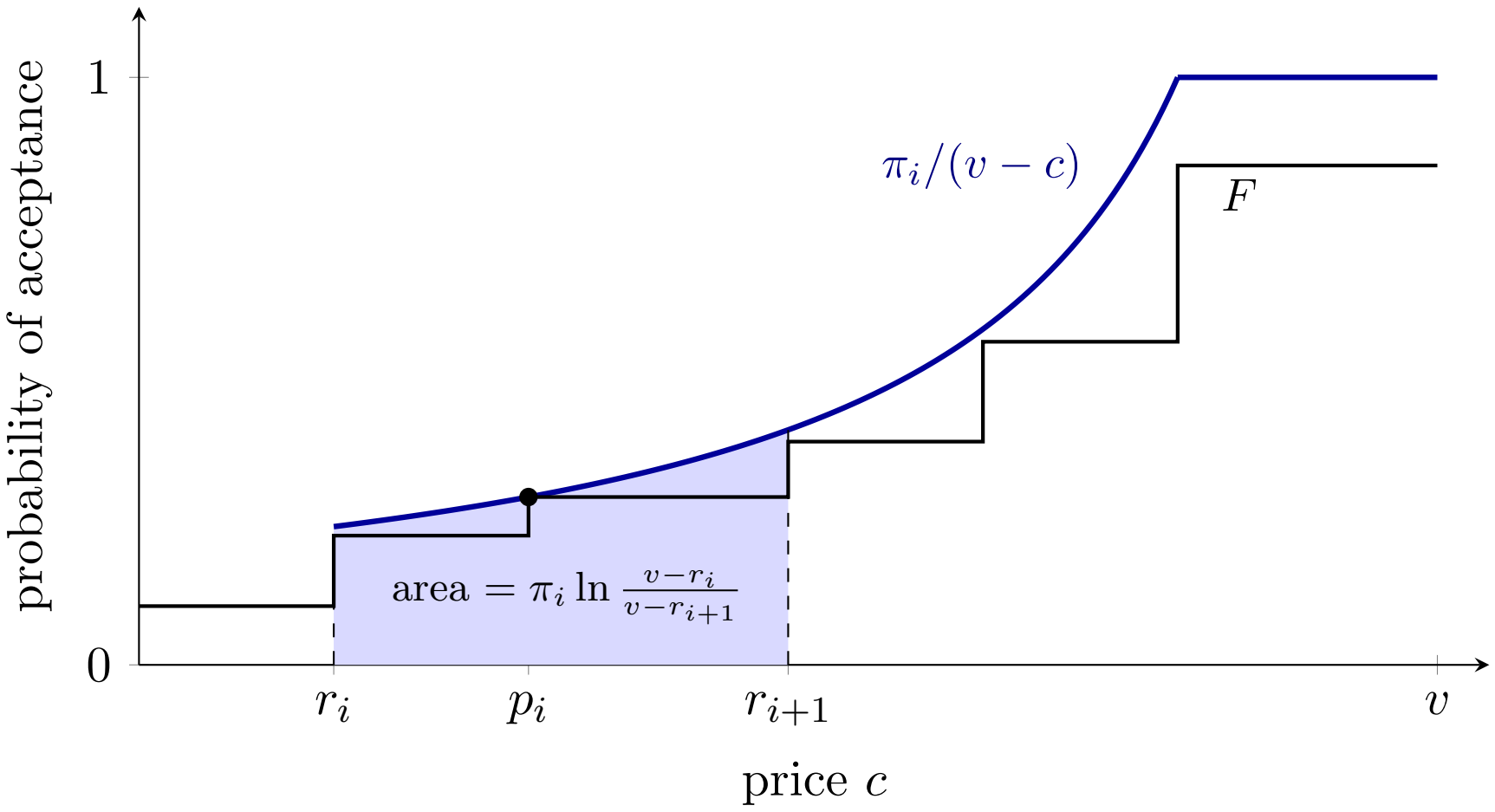

\idea{The idea behind (b) and (c): the buyer's choice tells us about the seller.} Suppose that the value $v$, under the reserve $r$, makes the profit $\pi$. Every other allowed price $c\in[r,v)$ would have given her at most as much: $(v-c)F(c)\le\pi$. Read as a statement about the seller, this says
\[F(c)\ \le\ \frac{\pi}{v-c}\qquad\text{for all }c\in[r,v):\]
the seller's distribution function lies below a hyperbola that is determined by the buyer's profit (Figure~\ref{fig:hyperbola}). So there are two cases, and both are good for welfare. If the buyer's profit is small, the hyperbola is low: unless a price $c$ is very close to $v$, few sellers have costs of at most $c$, and little first-best gain can be missed. If her profit is large, the welfare is large, because her profit is part of the realized gains. Part (b) turns this into a bound for one reserve.

Part (c) applies the same hyperbola to several reserves $r_1<\dots<r_n<v$. The first-best gains that lie between two consecutive reserves, $E(r_{i+1})-E(r_i)=\int_{r_i}^{r_{i+1}}F$, are an area under $F$, and this area is at most the area under the hyperbola of the lower reserve, $\pi_i\ln\frac{v-r_i}{v-r_{i+1}}$. This is the inequality (J2) below. It ties the profit under one reserve to the position of the next, and it is what prevents an adversary from being worst at every reserve.

\begin{lemma}[Pointwise and joint bounds]\label{lem:pair}
\begin{enumerate}[label=(\alph*)]
\item $\varrho_r(v)\ge\alpha(v)$ for all $r$ and $v$.
\item Let $a=\alpha(v)$ and $s=\alpha(r)$ with $a<s$, and put $\kappa=a(1-s)/s$ and
\[\tau(y)=\kappa+\frac{1-a-\kappa}{1-\ln y}\qquad(0<y\le1).\]
Then $\varrho_r(v)\ge a+y_0(s,a)$, where $y_0(s,a)$ is the smallest $y\in(0,1]$ with $\tau(y)\le y$.
\item Let $r_1<\dots<r_n<v$ be reserves with levels $s_1>\dots>s_n>a=\alpha(v)$. Put $e_i=1/s_i-1$ and $e_v=1/a-1$, let $\pi_i=\max_{p\ge r_i}(v-p)F(p)$ be the profit of the value $v$ under the reserve $r_i$, which is positive because $s_i>a$, and put
$\ell_i=\ln\frac{v-r_i}{m}$ and $\zeta_i=\ln\frac{\pi_i}{m}$. Then $\varrho_{r_i}(v)\ge a\,\bigl(1+e_i+e^{\zeta_i}\bigr)$ for every $i$, and
\begin{align*}
&\text{(J1)}\quad \zeta_1\ge\dots\ge\zeta_n\quad\text{and}\quad\zeta_i\le\ell_i\le\ln(1+e_v),\\
&\text{(J2)}\quad \ln(e_{i+1}-e_i)\ \le\ \zeta_i+\ln(\ell_i-\ell_{i+1})\qquad(1\le i<n),\\
&\text{(J3)}\quad \ln(e_v-e_i)\ \le\ \zeta_i+\ln(1+\ell_i-\zeta_i),\\
&\text{(J4)}\quad \ell_i+\ln\bigl(1+e_i\,e^{-\zeta_i}\bigr)\ \le\ \ln(1+e_v).
\end{align*}
Each of (J1)--(J4) defines a convex set of vectors $(\ell,\zeta)\in\mathbb{R}^{2n}$.
\end{enumerate}
\end{lemma}
\begin{proof}
(a) Trade takes place only at a price $p\le v$ and with a cost $c\le p$, so every trade has a nonnegative gain and the welfare is at least $m$.

(b) The proof follows the idea above. Step~1 records the buyer's optimality as the inequality~\eqref{eq:ic}. Step~2 collects three elementary facts about a distribution function. Steps~3 and~4 use them twice: once to bound the realized gains from below in terms of the acceptance probability $y$ of her offer, and once to show that $y$ cannot be small. Step~5 combines the two.

\step{1}{The buyer's offer} Since $a<s$ we have $E(v)>E(r)$. So $v>r$ and $F$ is positive somewhere on $[r,v)$, and the buyer can make a positive profit. She posts a price $p\in[r,v)$ with
profit $\pi=(v-p)F(p)>0$, and
\begin{equation}\label{eq:ic}(v-c)\,F(c)\ \le\ \pi\qquad\text{for all }c\in[r,v).\end{equation}
Put $y=F(p)\in(0,1]$ and $D=v-p$, so that $\pi=Dy$. The realized gains are
\[\Gamma=\E\bigl[(v-c)\mathbf 1\{c\le p\}\bigr]=(v-p)F(p)+\E\bigl[(p-c)^+\bigr]=\pi+E(p),\]
and $\varrho_r(v)=(m+\Gamma)/w^\ast(v)$.

\step{2}{Three facts} (i) By~\eqref{eq:ic} and $F\le1$,
\[E(v)-E(p)=\int_p^vF(t)\,dt\ \le\ \int_0^D\min\Bigl\{1,\frac{\pi}{u}\Bigr\}du=\pi\Bigl(1+\ln\frac{D}{\pi}\Bigr)=\pi\,(1-\ln y).\]
(ii) Since $F$ is nondecreasing, $E(p)\le pF(p)=py$ and $E(r)\le rF(r)\le ry$. (iii) $v-E(v)=\int_0^v(1-F)\le\int_0^\infty(1-F)=m$, that is, $v\le w^\ast(v)$.

\step{3}{A lower bound for $\Gamma$} By (i), $E(p)\ge E(v)-\pi(1-\ln y)$, and $E(p)\ge E(r)$ because $p\ge r$. Hence
\[\Gamma=\pi+E(p)\ \ge\ \max\bigl\{\pi+E(r),\ E(v)+\pi\ln y\bigr\}.\]
The first expression increases with $\pi$ and the second decreases, and they are equal at $\pi=\frac{E(v)-E(r)}{1-\ln y}$. Therefore
\begin{equation}\label{eq:Tlow}\Gamma\ \ge\ \widetilde\tau(y):=E(r)+\frac{E(v)-E(r)}{1-\ln y}.\end{equation}

\step{4}{A lower bound for $y$} By (iii), (ii) and (i),
\[w^\ast(v)\ \ge\ v=p+D\ \ge\ \frac{E(p)}{y}+D\ \ge\ \frac{E(v)-Dy(1-\ln y)}{y}+D=\frac{E(v)}{y}+D\ln y,\]
which gives $\pi(-\ln y)\ge E(v)-y\,w^\ast(v)$. Also, by (iii) and (ii), $D=v-p\le w^\ast(v)-r\le w^\ast(v)-E(r)/y$, which gives $\pi\le y\,w^\ast(v)-E(r)$. Combining the two,
\[E(v)-y\,w^\ast(v)\ \le\ \bigl(y\,w^\ast(v)-E(r)\bigr)(-\ln y),\qquad\text{that is,}\qquad \widetilde\tau(y)\ \le\ y\,w^\ast(v).\]

\step{5}{Conclusion} \emph{The inequality in normalized form.} Divide by $w^\ast(v)$. Since $E(v)/w^\ast(v)=1-a$ and $E(r)/w^\ast(v)=\frac{E(r)}{m}\,a=\kappa$, we have $\widetilde\tau(y)/w^\ast(v)=\tau(y)$. So Step~4 says $\tau(y)\le y$.

\smallskip\noindent\emph{The smallest solution.} The function $\tau$ is continuous and increasing on $(0,1]$, because $1-a-\kappa=1-a/s>0$. The set of all $y'\in(0,1]$ with $\tau(y')\le y'$ is closed in $(0,1]$ and bounded away from $0$: if $\kappa>0$ because $\tau\ge\kappa$, and if $\kappa=0$ because $y'(1-\ln y')\to0$ as $y'\to0$. It contains $y$, so it has a smallest element $y_0:=y_0(s,a)$, and $y\ge y_0$. Moreover $\tau(y')>y'$ for $y'<y_0$ and $\tau(y_0)\le y_0$; hence $\tau(y_0)=y_0$.

\smallskip\noindent\emph{The bound.} By~\eqref{eq:Tlow},
$\Gamma/w^\ast(v)\ge\tau(y)\ge\tau(y_0)=y_0$, and $\varrho_r(v)=a+\Gamma/w^\ast(v)\ge a+y_0$.

(c) Each of (J1)--(J4) is one of the facts used in part~(b), written for the reserve $r_i$ and then for a pair of consecutive reserves. Dividing all costs, values and prices by $m$ changes neither the levels nor the ratios, so let $m=1$. Then $E(r_i)=e_i$, $E(v)=e_v$ and $w^\ast(v)=1+e_v$. Let $p_i\ge r_i$ be the price posted under the reserve $r_i$, so that
$\pi_i=(v-p_i)F(p_i)>0$ (as in Step~1 of part~(b), because $s_i>a$), and put $d_i=v-r_i$. As in Step~1 the realized gains are $\pi_i+E(p_i)\ge\pi_i+e_i$, which gives $\varrho_{r_i}(v)\ge(1+e_i+\pi_i)/(1+e_v)$.

\emph{(J1): a higher reserve leaves fewer options.} A price that is allowed under $r_{i+1}$ is allowed under $r_i$, so $\pi_{i+1}\le\pi_i$. Also $\pi_i\le v-p_i\le d_i$, and $d_i\le v\le1+e_v$ by fact (iii).

\emph{(J2): the link between consecutive reserves} (the shaded area of Figure~\ref{fig:hyperbola}). By~\eqref{eq:ic} for the reserve $r_i$, $F(c)\le\pi_i/(v-c)$ on $[r_i,v)$. Hence $e_{i+1}-e_i=\int_{r_i}^{r_{i+1}}F\le\pi_i\ln\frac{d_i}{d_{i+1}}=\pi_i(\ell_i-\ell_{i+1})$.

\emph{(J3): the gains above a reserve are bounded by the profit under it.} In the same way, and with $F\le1$, $e_v-e_i=\int_{r_i}^{v}F\le\int_0^{d_i}\min\{1,\pi_i/u\}\,du=\pi_i\bigl(1+\ln\frac{d_i}{\pi_i}\bigr)$.

\emph{(J4): the reserve itself is an allowed offer.} Since $F$ is nondecreasing and the price $r_i$ is allowed, $e_i=E(r_i)\le r_iF(r_i)\le r_i\pi_i/d_i$. With $r_i=v-d_i\le1+e_v-d_i$ this gives $d_i\,(1+e_i/\pi_i)\le1+e_v$.

\emph{Convexity.} Taking logarithms gives (J2)--(J4) as stated. The right-hand sides of (J2) and (J3) are concave in $(\ell,\zeta)$, being a linear function plus the logarithm of a positive linear function, and the left-hand side of (J4) is convex
because $\zeta\mapsto\ln(1+e_ie^{-\zeta})$ is convex.
\end{proof}
\begin{remark}\label{rem:pair}
For $s=1$ (no reserve) part (b) reads $\varrho_0(v)\ge a+y_0$ with $y_0(1-\ln y_0)=1-a$, whose minimum over $a$ is $1-1/e$: this is the bound of~\cite{DS24}. One can check that (b) is attained in
the limit by a seller with an atom at cost $0$, no cost in $(0,r)$, and above $r$ the equal-revenue law for the value $v$. For $n=1$, the inequalities (J3) and (J4) of part (c) imply the bound of part (b); see the proof of Lemma~\ref{lem:relaxed}(c).
Part (c) is stronger for $n>1$ because it uses one seller for all the reserves. In the variables $v-r_i$ and $\pi_i$ the constraints are not convex; the logarithmic change of variables that makes them convex is in the
spirit of~\cite{JGC26}.
\end{remark}

\subsection{The theorem, and one mixture for all sellers}\label{sec:fixedmix}

We can now state the lower bound. It comes in two versions. In the first the mixture of reserves is described by levels alone, so it is the same recipe for every seller. In the second the weights also depend on one number that is read off the seller's distribution.

\begin{theorem}\label{thm:lb}
For every seller distribution $F$ with finite mean, every buyer distribution $G$ and every tie-breaking rule,
\[\sup_r W_r(F,G)\ \ge\ 0.784\;W^\ast(F,G).\]
More precisely, let $\E[c]>0$.
\begin{enumerate}[label=(\alph*)]
\item \emph{A fixed mixture.} For the $71$ levels $s_i$ and weights $\theta_i$ of Table~\ref{tab:cert}, $\sum_i\theta_i\,\varrho_{r(s_i)}(v)\ge0.775$ for every buyer value $v$. Consequently $\sup_rW_r(F,G)\ge0.775\,W^\ast(F,G)$.
\item \emph{A mixture that adapts to the seller.} Let $s_1,\dots,s_{39}$ be the levels $0.10,0.12,\dots,0.80$ and $0.85,0.90,0.95$, and let $x(F)=F\bigl(r(\frac45)\bigr)$ be the probability that the seller accepts the reserve whose level is $\frac45$. For each of the fourteen classes
$[\underline x_h,\overline x_h]$ of Table~\ref{tab:adapt} there are weights $\theta^h_1,\dots,\theta^h_{39}\ge0$ with sum one (listed in Table~\ref{tab:adaptweights}) such that, for every seller with $\underline x_h\le x(F)\le\overline x_h$ and every buyer value $v$, $\sum_i\theta^h_i\,\varrho_{r(s_i)}(v)\ge0.784$.
\end{enumerate}
\end{theorem}
The first statement follows from part (b) by averaging over the buyer's value, which is Step~1 of the proof below. Part (a) is weaker, but its mixture is the same for all sellers and its proof contains the whole method; we prove it first. Part (b) is proved in Section~\ref{sec:adapt}.

\idea{Outline of the proof of part (a).} The proof has four steps.
\begin{itemize}
\item \emph{Step~1} reduces the theorem to a function of one variable. By the observation of Section~\ref{sec:model} only one buyer value matters at a time, and by Lemma~\ref{lem:pair} the weighted welfare ratio of a value with level $a$ is at least $Q(a)$, the value of a convex program whose only data are the levels, the weights and $a$. The seller has disappeared: he is represented by the unknowns $(\ell,\zeta)$ of the program, and the inequalities (J1)--(J4) are all that we remember about him.
\item \emph{Step~2} fixes the mixture.
\item \emph{Step~3} shows how one vector of multipliers proves a lower bound for $Q$ on a whole interval of levels $a$. This is weak duality for a linear relaxation of the convex program. It is the reason why the final computation is a verification and not an optimization: any multipliers give a true bound, and good multipliers give a good one.
\item \emph{Step~4} covers the levels in $[\frac1{1000},\frac45)$ by $1{,}152$ such intervals, checks the bound on each in interval arithmetic, and treats the two ends by hand.
\end{itemize}

\begin{proof}[Proof of part (a)]
\step{1}{Reduction to levels} Let $\nu$ be the probability measure on buyer values with $d\nu=\frac{w^\ast}{W^\ast}\,dG$. For every reserve $r$ and every tie-breaking rule, $W_r/W^\ast$ is the integral against $\nu$ of the welfare of the value $v$ under $r$, divided by $w^\ast(v)$, and this ratio is at least $\varrho_r(v)$. Fix distinct levels $s_1,\dots,s_N$ and weights $\theta_1,\dots,\theta_N\ge0$ with sum $1$. Let $v$ be a value with level $a$. For the
levels $s_i\le a$, Lemma~\ref{lem:pair}(a) gives $\varrho_{r(s_i)}(v)\ge a$. To the reserves $r(s_i)$ with $s_i>a$, listed in decreasing order of their levels, we apply Lemma~\ref{lem:pair}(c), recalling $1+e_i=1/s_i$. This gives
$\sum_i\theta_i\,\varrho_{r(s_i)}(v)\ge Q(a)$, where
\[Q(a)=a\Bigl[\sum_{i:\,s_i\le a}\theta_i+\sum_{i:\,s_i>a}\frac{\theta_i}{s_i}+P(a)\Bigr],\qquad P(a)=\inf\Bigl\{\sum_{i:\,s_i>a}\theta_i\,e^{\zeta_i}\ :\ (\ell,\zeta)\text{ satisfies (J1)--(J4)}\Bigr\}.\]
The three terms in the bracket have a meaning. A reserve whose level is at most $a$ may shut the value out, and then the value still obtains the fraction $a$. A reserve whose level $s_i$ exceeds $a$ obtains at least the welfare without trade and the first-best gains below the reserve, which together are the fraction $a/s_i$, and in addition the buyer's profit, the fraction $a\,e^{\zeta_i}$. The number $P(a)$ is the least weighted profit that any seller can leave the buyer, given what (J1)--(J4) say about sellers.

Therefore
\begin{equation}\label{eq:levelgame}\sup_r\frac{W_r}{W^\ast}\ \ge\ \sum_i\theta_i\,\frac{W_{r(s_i)}}{W^\ast}\ \ge\ \inf_{v}\ \sum_i\theta_i\,\varrho_{r(s_i)}(v)\ \ge\ \inf_{0<a\le1}\ Q(a).\end{equation}

\step{2}{The mixture} We take the $71$ levels $0.10,0.11,\dots,0.80$ with the weights of Table~\ref{tab:cert}.

\step{3}{A lower bound for $Q$ on an interval} Let $0<a_1<a_2$ be such that no level lies in $(a_1,a_2)$, let $a\in[a_1,a_2)$, and put $e^-=1/a_2-1$ and $e^+=1/a_1-1$, so that $e^-<e_v\le e^+$.

\smallskip\noindent\emph{First, constraints that do not depend on $a$, and a box.} We apply (J1)--(J4) to the reserves with
$s_i>a_2$ only (a reserve with $s_i=a_2$ keeps its term $\theta_i/s_i$ in the bound below, and its nonnegative term $\theta_ie^{\zeta_i}$ is dropped), and weaken them so that they no longer depend on $a$: (J3) holds with $e^-$ in place of $e_v$, and (J4) and $\ell_i\le\ln(1+e_v)$ hold with $e^+$ in place of $e_v$. Moreover
$\ell_i\ge\ln(e^--e_i)$, because $v-r_i\ge E(v)-E(r_i)$ when $m=1$; and $\zeta_i\ge\ln q_i$ for any number $q_i\in(0,1+e^+]$ with $q_i\bigl(1+\ln\frac{1+e^+}{q_i}\bigr)\le e^--e_i$, because (J3) gives
$\pi_i\bigl(1+\ln\frac{1+e^+}{\pi_i}\bigr)\ge e^--e_i$ and $q\mapsto q\bigl(1+\ln\frac{1+e^+}{q}\bigr)$ is increasing on $(0,1+e^+]$. So $u=(\ell,\zeta)$ lies in an explicit box $[\mathrm{lo},\mathrm{hi}]$.

\smallskip\noindent\emph{Second, a linear relaxation.} Next we replace every logarithm on a right-hand side by a tangent, $\ln t\le\ln t_0+t/t_0-1$, the convex function in (J4) by a tangent from below, and $e^{\zeta_i}$ by $e^{\zeta_i^0}(1+\zeta_i-\zeta_i^0)$. Each replacement is implied by the
inequality it replaces, whatever the tangent points are. The result is a system of linear inequalities $Au\le b$ satisfied by every $u$ that satisfies (J1)--(J4), and a linear function $\gamma\cdot u+\gamma_0\le\sum_i\theta_ie^{\zeta_i}$.

\smallskip\noindent\emph{Third, weak duality.} For every vector $\eta\ge0$ of multipliers, with $\tilde\gamma=\gamma+A^{\!\top}\eta$,
\[\gamma\cdot u=\tilde\gamma\cdot u-\eta\cdot Au\ \ge\ -\,b\cdot\eta+\sum_j\min\{\tilde\gamma_j\,\mathrm{lo}_j,\ \tilde\gamma_j\,\mathrm{hi}_j\}.\]
Let $P^-=\max\bigl\{0,\ \gamma_0-b\cdot\eta+\sum_j\min\{\tilde\gamma_j\,\mathrm{lo}_j,\ \tilde\gamma_j\,\mathrm{hi}_j\}\bigr\}$, that is, the larger of $0$ and $\gamma_0$ plus the right-hand side above. Then, for all $a\in[a_1,a_2)$,
\[Q(a)\ \ge\ a_1\Bigl[\sum_{i:\,s_i\le a_1}\theta_i+\sum_{i:\,s_i\ge a_2}\frac{\theta_i}{s_i}+P^-\Bigr].\]

\step{4}{The certificate and its verification} The ancillary file \texttt{certificate.json.gz} contains a partition of $[\frac1{1000},\frac45)$ into $1{,}152$ consecutive intervals $[a_1,a_2)$, none of which has a level in its
interior, and for each interval a list of tangent points and a vector of multipliers $\eta\ge0$. The program \texttt{verify\_certificate.py}, about $150$ lines of Python that use only the standard library and the interval arithmetic of \texttt{mpmath} (\texttt{mpmath.iv}, $25$ digits, outward rounding), checks that the intervals are
consecutive and cover $[\frac1{1000},\frac45)$, and evaluates the bound of Step~3 on each of them with outward rounding. Every value is at least $0.775$; the smallest is $0.775108$, on $[0.1271875,0.1275)$. The program performs no optimization. The weights, the endpoints of the intervals, the tangent points and the multipliers enter it as exact rationals, so every linear inequality that it uses is an exact tangent or supporting line of the inequality it replaces. Appendix~\ref{sec:status} lists the SHA-256 digests of the files.

The tangent points and multipliers were found by solving the convex program of Step~1 numerically at the midpoint of an interval, then the linear program of Step~3, and by bisecting an interval whenever the resulting bound was below $0.7751$.
By Step~3 this search plays no role in the validity of the bound: any tangent points and any nonnegative multipliers give a true inequality.

\smallskip\noindent\emph{The two ends.} For $a\ge\frac45$ no level exceeds $a$, so $Q(a)=a\ge0.8$. For $a<\frac1{1000}$ we use Lemma~\ref{lem:pair}(b): for every level $s_i\ge\frac1{10}$ we have $\kappa\ge0$ and $1-a-\kappa=1-a/s_i\ge0.99$, so $\tau(y)\ge \omega(y):=\frac{0.99}{1-\ln y}$.
The function $\omega(y)-y$ is concave on $(0,1/e]$, tends to $0$ as $y\to0$, and is positive at $1/e$; on $[1/e,0.85]$ it is convex, with value $\omega(0.85)-0.85>0.0015$ and derivative $\omega'(0.85)-1<0$ at the right end. Hence $\omega(y)>y$ on $(0,0.85]$,
so $y_0(s_i,a)\ge0.85$ and $\sum_i\theta_i\varrho_{r(s_i)}(v)\ge0.85$. So $\sum_i\theta_i\varrho_{r(s_i)}(v)\ge0.775$ for every value $v$, and the last statement of part (a) follows from~\eqref{eq:levelgame}.
\end{proof}

\begin{table}[ht]
\centering\footnotesize
\setlength{\tabcolsep}{3.5pt}
\begin{tabular}{cc@{\quad}cc@{\quad}cc@{\quad}cc@{\quad}cc@{\quad}cc}
\toprule
$s_i$ & $\theta_i$ & $s_i$ & $\theta_i$ & $s_i$ & $\theta_i$ & $s_i$ & $\theta_i$ & $s_i$ & $\theta_i$ & $s_i$ & $\theta_i$\\
\midrule
0.10 & 0.000022 & 0.22 & 0.000044 & 0.34 & 0.008848 & 0.46 & 0.012493 & 0.58 & 0.017994 & 0.70 & 0.028915\\
0.11 & 0.000024 & 0.23 & 0.000387 & 0.35 & 0.009130 & 0.47 & 0.012842 & 0.59 & 0.018646 & 0.71 & 0.030391\\
0.12 & 0.000108 & 0.24 & 0.013294 & 0.36 & 0.009400 & 0.48 & 0.013188 & 0.60 & 0.019263 & 0.72 & 0.031860\\
0.13 & 0.000028 & 0.25 & 0.030716 & 0.37 & 0.009661 & 0.49 & 0.013601 & 0.61 & 0.019961 & 0.73 & 0.033545\\
0.14 & 0.000029 & 0.26 & 0.014622 & 0.38 & 0.009955 & 0.50 & 0.014014 & 0.62 & 0.020739 & 0.74 & 0.035456\\
0.15 & 0.000031 & 0.27 & 0.006911 & 0.39 & 0.010259 & 0.51 & 0.014398 & 0.63 & 0.021492 & 0.75 & 0.037416\\
0.16 & 0.000033 & 0.28 & 0.007198 & 0.40 & 0.010543 & 0.52 & 0.014844 & 0.64 & 0.022342 & 0.76 & 0.039551\\
0.17 & 0.000035 & 0.29 & 0.007483 & 0.41 & 0.010827 & 0.53 & 0.015334 & 0.65 & 0.023309 & 0.77 & 0.042112\\
0.18 & 0.000037 & 0.30 & 0.007763 & 0.42 & 0.011152 & 0.54 & 0.015781 & 0.66 & 0.024238 & 0.78 & 0.037222\\
0.19 & 0.000038 & 0.31 & 0.008039 & 0.43 & 0.011484 & 0.55 & 0.016283 & 0.67 & 0.025272 & 0.79 & 0.000146\\
0.20 & 0.000040 & 0.32 & 0.008300 & 0.44 & 0.011784 & 0.56 & 0.016861 & 0.68 & 0.026417 & 0.80 & 0.000148\\
0.21 & 0.000042 & 0.33 & 0.008571 & 0.45 & 0.012117 & 0.57 & 0.017385 & 0.69 & 0.027586 &  & \\
\bottomrule
\end{tabular}
\caption{The levels $s_i$ and weights $\theta_i$ of Theorem~\ref{thm:lb}(a). The reserve with level $s$ is the price $r$ with $\E[c]/\E[\max(r,c)]=s$.}\label{tab:cert}
\end{table}

\begin{remark}\label{rem:limits}
If each reserve is bounded separately, by part (b) of Lemma~\ref{lem:pair} in place of part (c), the best constant that a mixture of levels can give is about $0.7634$; an explicit mixture of $40$ reserves gives $0.76$, and its certificate, with a
verification in interval arithmetic, is in the ancillary files. With the joint bound of part (c) the supremum of $\inf_aQ(a)$ over all mixtures is about $0.778$ numerically, so the constant $0.775$ of part (a) is close to what this argument can give.

There is also a limit on every mixture of levels that is the same for all sellers: in a numerical experiment with $160$ candidate levels, the best mixture of levels against a small explicit set of instances (a single buyer value facing a
seller of the extremal shape described in Remark~\ref{rem:pair}) had value below $0.787$. This is a numerical finding, not a theorem; it indicates that such mixtures do not reach $\rho^\ast$, and that a matching lower bound has to use a randomized reserve that depends on features of $F$, as the mixtures of Section~\ref{sec:adapt} and the canonical measure of
Lemma~\ref{lem:greedy} do.
\end{remark}

\subsection{A mixture that adapts to the seller}\label{sec:adapt}

The proof of part (a) can be read as a game: the designer commits to a mixture, and then, for each buyer level $a$, an adversary picks the seller, that is, the point $(\ell,\zeta)$, that minimizes the designer's welfare at that level. The mixture of Theorem~\ref{thm:lb}(a) is the same for every seller, but in the proof the adversary may use a different seller against each buyer level. One number read off the seller's distribution removes part of this freedom: the number
\[x(F)=F\bigl(r(s^\ast)\bigr),\qquad s^\ast=\tfrac45,\]
of Theorem~\ref{thm:lb}(b), the probability that the seller accepts the reserve whose level is $\frac45$. In the minimizers of the convex program of the previous proof this number varies widely with the buyer's level: for the mixture of Table~\ref{tab:cert} it is about $0.25$ at $a=0.7$, about $0.43$ at $a=0.3$ and about $0.72$ at
$a=0.05$ (numerical values). So a seller with a given $x(F)$ is dangerous for some buyer levels only, and the designer, who knows $F$, can choose the weights accordingly.

\begin{proof}[Proof of Theorem~\ref{thm:lb}(b)]
We follow the proof of part (a) and say what changes. Scale costs so that $m=1$, fix a class $[\underline x,\overline x]$ and a seller with $\underline x\le x(F)\le\overline x$, and write $r^\ast=r(s^\ast)$. Let $v$ be a value with level $a$ and let $r_i=r(s_i)$ be a reserve
with $s_i>a$; we use the notation of Lemma~\ref{lem:pair}(c).

\emph{(K1) If $s_i\ge s^\ast$, then $\ell_i\le\ln\bigl(1+e_v-e_i/\overline x\bigr)$.} Indeed $r_i\le r^\ast$, so $F(r_i)\le\overline x$. Fact (ii) of the proof of Lemma~\ref{lem:pair}(b) gives $e_i=E(r_i)\le r_iF(r_i)\le r_i\,\overline x$, and fact (iii) gives $v\le1+e_v$. Hence
$v-r_i\le1+e_v-e_i/\overline x$.

\emph{(K2) If $s_i\le s^\ast$ and $\underline x>0$, then $\ell_i-\zeta_i\le-\ln\underline x$.} Indeed $r_i\ge r^\ast$, so $F(r_i)\ge\underline x$, and the price $r_i$ is allowed under the reserve $r_i$ and gives the profit $(v-r_i)F(r_i)$. Hence $\pi_i\ge\underline x\,(v-r_i)$.

Both inequalities are linear in $(\ell,\zeta)$. So Steps~1 to~3 of the proof of part (a) apply to the sellers of the class with (K1) and (K2) added to (J1)--(J4). In Step~3, for $a\in[a_1,a_2)$, the inequality (K1) is used in the weaker form
$\ell_i\le\ln(1+e^+-e_i/\overline x)$, and it becomes one more row of the linear program, as does (K2); the weak-duality bound is otherwise unchanged.

\begin{sloppypar}
\medskip\noindent\textbf{The certificate and its verification.} Table~\ref{tab:adaptweights} in Appendix~\ref{sec:status} lists the fourteen weight vectors, decimal fractions with six digits whose sum is exactly one; they are also in the ancillary file \texttt{adaptive\_mixtures.json}. The file \texttt{adaptive\_certificate.json.gz} contains, for each class, a list of consecutive intervals $[a_1,a_2)$
that cover $[\frac1{1000},\frac{19}{20})$, none with a level in its interior, each with tangent points and multipliers. The program \texttt{verify\_adaptive.py}, which is built like \texttt{verify\_certificate.py}, checks the partition of $[0,1]$ into classes, the weights, the partitions into
intervals, and on every interval that the bound of Step~3 is at least $0.784$. It performs no optimization. There are 19{,}668 intervals in all; the smallest bound exceeds $0.78401$ (Table~\ref{tab:adapt}).
\end{sloppypar}

For $a\ge\frac{19}{20}$ no level exceeds $a$, so the ratio is at least $a\ge0.95$. For $a<\frac1{1000}$ the argument at the end of the proof of part (a) applies to every mixture whose levels are at least $\frac1{10}$, and gives $0.85$. This proves part (b). The first statement of the theorem follows by Step~1 of the proof of part (a), applied with the weights of a class that contains $x(F)$; if $\E[c]=0$ it is trivial.
\end{proof}

\begin{table}[ht]
\centering\small
\begin{tabular}{ccccc}
\toprule
class & $x(F)$ & value (floating point) & intervals & smallest certified bound\\
\midrule
1 & $[0,\,0.36]$ & 0.7956 & 701 & 0.784190\\
2 & $[0.36,\,0.40]$ & 0.7906 & 866 & 0.784020\\
3 & $[0.40,\,0.44]$ & 0.7872 & 1163 & 0.784049\\
4 & $[0.44,\,0.46]$ & 0.7868 & 1270 & 0.784015\\
5 & $[0.46,\,0.48]$ & 0.7860 & 1424 & 0.784010\\
6 & $[0.48,\,0.50]$ & 0.7855 & 1676 & 0.784010\\
7 & $[0.50,\,0.52]$ & 0.7850 & 1916 & 0.784019\\
8 & $[0.52,\,0.54]$ & 0.7847 & 2347 & 0.784066\\
9 & $[0.54,\,0.56]$ & 0.7847 & 2561 & 0.784064\\
10 & $[0.56,\,0.58]$ & 0.7846 & 1991 & 0.784077\\
11 & $[0.58,\,0.60]$ & 0.7855 & 1395 & 0.784066\\
12 & $[0.60,\,0.64]$ & 0.7862 & 1147 & 0.784029\\
13 & $[0.64,\,0.70]$ & 0.7900 & 731 & 0.784135\\
14 & $[0.70,\,1]$ & 0.8022 & 480 & 0.784053\\
\bottomrule
\end{tabular}
\caption{The fourteen classes of sellers in Theorem~\ref{thm:lb}(b). The third column is the value of the convex program of Step~1, with (K1) and (K2), for the mixture of the class, evaluated in floating point on a grid of $517$ buyer levels; it is not used in the proof. The last column is the smallest bound verified in interval arithmetic, rounded down.}\label{tab:adapt}
\end{table}

\begin{remark}\label{rem:howfar}
The programs that produced the weights and the certificates are in the ancillary files. The verification of all fourteen classes takes about nine times as long as that of part (a). A direct simulation of the fourteen mixtures on $892$ sellers, with the buyer's actual offers, found no value of the weighted ratio below $0.7848$ (Appendix~\ref{sec:status}); this is a consistency check and not part of the proof.

How far does this go? The following numbers are floating-point evaluations of the convex program on a grid.
\begin{itemize}
\item \emph{Wider classes lose a little.} The width of the classes matters between $0.44$ and $0.60$: with the four classes $[0.44,0.48]$, $[0.48,0.52]$, $[0.52,0.56]$ and $[0.56,0.60]$ of width $0.04$ in place of the eight classes of width $0.02$, the values are $0.7832$, $0.7837$, $0.7837$ and $0.7845$, against $0.7846$ or more in Table~\ref{tab:adapt}.
\item \emph{Narrower classes gain almost nothing.} Narrower classes add little: the classes $[0.56,0.57]$ and $[0.57,0.58]$ have the values $0.7852$ and $0.7851$, and classes of width zero at $x=0.53$, $0.55$ and $0.57$ have the values $0.7858$, $0.7855$ and $0.7857$.
\item \emph{A second number does not help.} Adding a second number of the same kind, the acceptance probability of the reserve at level $0.6$ or at level $0.4$, in four classes, does not raise the value of the class $[0.52,0.56]$ of width $0.04$.
\item \emph{Finer levels gain a little.} The $39$ levels used here are coarser than the $71$ levels of Table~\ref{tab:cert}: without classes they give $0.7759$, against $0.7781$.
\end{itemize}
So we expect this argument to stop near $0.785$, short of $\rho^\ast$. For the seller of Theorem~\ref{thm:ub} one has $x(F)=\frac{H-1}{H-w}=0.564$, which lies in the class $[0.56,0.58]$: the level of $w$ is $0.788<\frac45$, so $r(\frac45)<w$ and this reserve is accepted by the cost-$0$ seller only.

Two sharper forms of the links between reserves, which use that $F$ is nondecreasing, are recorded in Remark~\ref{rem:three} of Appendix~\ref{sec:oneside}, together with a criterion that is checked one seller cost at a time. They change the numbers above by about $0.001$.
\end{remark}

\subsection{One distribution is enough}\label{sec:onedist}

In Theorem~\ref{thm:lb} the designer may look at both distributions. If the reserve may be random, one of them suffices, and it can be either one. The randomized reserves of parts (a) and (b) depend on the seller's
distribution only, and their guarantees hold for every single buyer value. For a buyer with finitely many values, some randomized reserve that depends on the buyer's distribution only achieves $0.784-\varepsilon$ against every seller, for every $\varepsilon>0$. The reason is that the bound on the welfare
that the proof uses is convex in the seller's distribution, although the welfare itself is not. Appendix~\ref{sec:oneside} has the statements and proofs (Lemma~\ref{lem:relaxed} and Proposition~\ref{prop:oneside}).

\section{An upper bound on the welfare guarantee}\label{sec:ub}

Theorem~\ref{thm:lb} says that some reserve is always good. This section constructs an instance on which no reserve obtains more than $\rho^\ast=0.8015\ldots$ of the optimal welfare. It is the continuous version of the tightness instances of Section~\ref{sec:twocost}, in which one low buyer and one indifferent high buyer made the reserves below and above the low value equally bad.

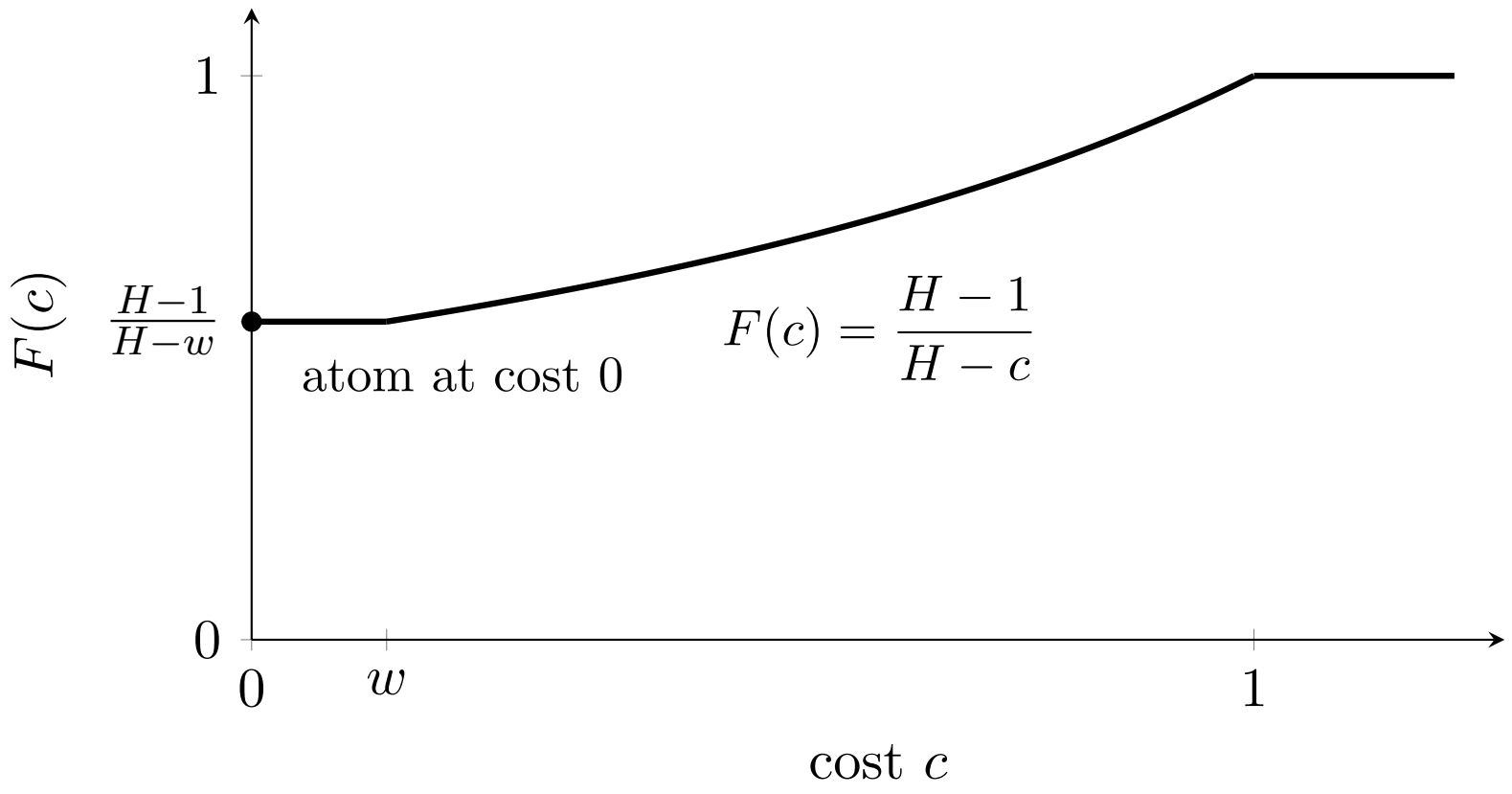
\begin{figure}[ht]
\centering
\begin{tikzpicture}
\begin{axis}[width=0.62\textwidth,height=0.36\textwidth,xmin=0,xmax=1.25,ymin=0,ymax=1.12,
 axis lines=left,xlabel={cost $c$},ylabel={$F(c)$},
 xtick={0,0.1347,1},xticklabels={$0$,$w$,$1$},ytick={0,0.564,1},yticklabels={$0$,$\frac{H-1}{H-w}$,$1$},clip=false]
\addplot[very thick,black] coordinates {(0,0.564) (0.1347,0.564)};
\addplot[domain=0.1347:1,samples=80,very thick,black] {1.1198/(2.1198-x)};
\addplot[very thick,black] coordinates {(1,1) (1.2,1)};
\addplot[only marks,mark=*,mark size=1.8pt] coordinates {(0,0.564)};
\node[font=\small,anchor=west] at (axis cs:0.03,0.47) {atom at cost $0$};
\node[font=\small,anchor=north west] at (axis cs:0.45,0.68) {$F(c)=\dfrac{H-1}{H-c}$};
\end{axis}
\end{tikzpicture}
\caption{The seller of Theorem~\ref{thm:ub}, drawn for the parameters $H_0$ and $w_0$ of the theorem. On $[w,1]$ the costs follow the equal-revenue law of the value $H$, so the buyer with value $H$ is indifferent between all prices in that range.}
\label{fig:ubseller}
\end{figure}

\idea{The idea: make every reserve equally bad.} A reserve fails if one of the two losses of Section~\ref{sec:model} is large. To defeat all reserves at once the instance needs both losses at every price, in the right proportion.
\begin{itemize}
\item \emph{A buyer who always offers the reserve.} Take a buyer with a high value $H$ and a seller whose costs on $[w,1]$ follow the law $F(c)=\frac{H-1}{H-c}$ (Figure~\ref{fig:ubseller}). Then her profit $(H-p)F(p)=H-1$ is the same at every price in $[w,1]$. Whatever reserve $r$ the designer picks in this range she may offer exactly $r$, and she misses every seller whose cost lies above it. For this buyer a \emph{lower} reserve is worse. This is the hyperbola of Figure~\ref{fig:hyperbola} with equality everywhere: the seller is as bad for her as her own optimality allows.
\item \emph{Buyers who are shut out.} Add low buyers, with values spread over $[w,1]$ according to a density $\beta$. A reserve $r$ shuts out those below $r$. For these buyers a \emph{higher} reserve is worse.
\item \emph{Balance.} Choose $\beta$ so that, as the reserve rises, the welfare lost by shutting out low buyers grows at exactly the rate at which the high buyer's loss shrinks. Then every reserve in $[w,1]$ loses the same welfare $L$, the designer has no good choice, and the instance has the value $1-L/W^\ast$.
\end{itemize}
The balance condition is a linear differential equation for $\beta$, which the exponential integral solves. Two parameters remain, the high value $H$ and the lowest positive cost $w$, and the best choice gives $\rho^\ast$.

\begin{theorem}\label{thm:ub}
For every $\delta>0$ there is an instance $(F,G)$ such that, for every tie-breaking rule,
\[\sup_r W_r(F,G)\ \le\ (\rho^\ast+\delta)\,W^\ast(F,G),\]
where $\rho^\ast=0.80150373513\ldots$ is the value of the explicit instance defined in Step~6 of the proof. In particular, the welfare guarantee of buyer-offering with a reserve is at most $0.8016$.
\end{theorem}
\begin{proof}
We describe a family of instances with parameters $H>1$ and $0<w<1$, show that every reserve loses the same welfare on it, compute that loss, and optimize the parameters. Steps~1 and~2 compute the loss $L(r)$ of a reserve; Steps~3 to~5 choose the buyer so that $L$ is constant and check that the choice is a probability distribution; Step~6 evaluates the instance; Step~7 removes the reliance on the high buyer's indifference.

\medskip\noindent\textbf{The instance.}
\begin{itemize}
\item \emph{Seller.} The cost is $0$ with probability $\frac{H-1}{H-w}$ and otherwise lies in $[w,1]$, with distribution function $F(c)=\frac{H-1}{H-c}$ on $[w,1]$.
\item \emph{Buyer.} The value is $H$ with probability $b_H$ (the \emph{high} buyer) and otherwise has a density $\beta$ on $[w,1]$ (the \emph{low} buyers). Both
$b_H$ and $\beta$ are chosen below.
\end{itemize}

\step{1}{Behavior under a reserve $r\in[w,1]$}
\begin{enumerate}[label=(\roman*)]
\item The high buyer's profit from a price $p\in[w,1]$ is $(H-p)F(p)=H-1$, the same for every $p$, and it is smaller for $p>1$. In the worst case she posts $r$.
\item A low buyer with value $x\ge r$ has profit $(x-p)\frac{H-1}{H-p}$ from a price $p\in[r,x]$. This is strictly decreasing in $p$, so she posts $r$.
\item A low buyer with value $x<r$ cannot trade.
\item Other reserves do no better. A reserve $r<w$ leads to the same trades as $w$: the cost has no atom at $w$; a low buyer's profit from a price $p<w$ is $(x-p)\frac{H-1}{H-w}$, which is decreasing in $p$ and continues the profit in (ii) at $p=w$; and the high buyer's profit $(H-p)\frac{H-1}{H-w}$ from such a price exceeds $H-1$. So every buyer posts $r$ and trades with the cost-$0$ seller only, as under the reserve $w$. A reserve in $(1,H]$ leads to the same trades as $1$, and a reserve above $H$ to no trade.
\end{enumerate}

\step{2}{The loss} A low buyer with value $x$ has first-best gain $g(x)$; this is the function $E(x)$ of Section~\ref{sec:model} for the present seller, and we write $g$ for it here and in Appendix~\ref{sec:exact}:
\[g(x)=\int_{c\le x}(x-c)\,dF(c)=(H-1)\Bigl[\frac{w}{H-w}+\ln\frac{H-w}{H-x}\Bigr].\]
By Step~1, under reserve $r$ the welfare lost relative to the first best is
\[L(r)=\underbrace{\int_w^r\beta(x)g(x)\,dx}_{\text{low buyers shut out}}+\underbrace{\int_r^1\beta(x)\!\int_r^x(x-c)\,dF(c)\,dx}_{\text{low buyers who post }r}
+\underbrace{b_H(H-1)\ln\frac{H-r}{H-1}}_{\text{the high buyer, who posts }r}.\]

\step{3}{Choosing $\beta$ so that every reserve loses the same} In $L(r)$ the first term increases with $r$ and the other two decrease. We look for a density $\beta$ for which the three changes cancel. Write $\int_r^1\beta(x)(x-r)\,dx=b_H\phi(r)$, so that $\phi''=\beta/b_H$ and $\phi(1)=\phi'(1)=0$.
Differentiating $L$, with $F'(r)=\frac{H-1}{(H-r)^2}$, shows that $L'\equiv0$ is equivalent to
\begin{equation}\label{eq:ode}\phi''(r)\,g(r)=\frac{H-1}{H-r}\Bigl(1+\frac{\phi(r)}{H-r}\Bigr).\end{equation}

\step{4}{Solving the equation} Put $t=\frac{w}{H-w}+\ln\frac{H-w}{H-r}$, so that $g=(H-1)t$ and $dt/dr=1/(H-r)$. Then~\eqref{eq:ode} becomes
\[t\,\phi_{tt}+t\,\phi_t-\phi=H-r.\]
The homogeneous equation has the solutions $t$ and $tE_1(t)-e^{-t}$, where $E_1$ is the exponential integral (use $E_1'(t)=-e^{-t}/t$), and $-(H-r)$ is a
particular solution. Therefore
\[\phi(r)=-(H-r)+C_1t+C_2\bigl(tE_1(t)-e^{-t}\bigr),\]
and the conditions $\phi(1)=\phi'(1)=0$ give, with $t_1=t(1)$,
\[C_2=-(H-1)(1+t_1)e^{t_1},\qquad C_1=-(H-1)-C_2E_1(t_1).\]

\step{5}{The instance is legitimate} Let $\psi=(H-r)+\phi=C_1t+C_2(tE_1(t)-e^{-t})$; then~\eqref{eq:ode} reads $\phi''=(H-1)\psi/((H-r)^2g)$. As a function of $t$,
\[\psi''=-C_2e^{-t}/t>0\qquad\text{and}\qquad\psi'(t_1)=C_1+C_2E_1(t_1)=-(H-1)<0,\]
so $\psi$ is convex and decreasing on $t\le t_1$, and $\psi\ge\psi(t_1)=H-1>0$. Hence $\beta=b_H\phi''>0$ on $[w,1]$ and $\phi'(w)<0$, and the choice
$b_H=1/(1-\phi'(w))\in(0,1)$ makes the total probability equal to one.

\step{6}{The value} The common loss is
\[L=L(1)=b_H(H-1)\int_w^1\Bigl[\frac1{H-r}+\frac{\phi(r)}{(H-r)^2}\Bigr]dr,\]
which has a closed form: with $t_0=t(w)$, the substitution $dt=dr/(H-r)$, $H-r=(H-w)e^{t_0-t}$ turns the integrand into a multiple of $e^{t}\bigl(C_1t+C_2(tE_1(t)-e^{-t})\bigr)$, and
\[L=\frac{b_H(H-1)}{(H-w)\,e^{t_0}}\Bigl[C_1(t-1)e^{t}+C_2\bigl((t-1)e^{t}E_1(t)-\ln t\bigr)\Bigr]_{t=t_0}^{t=t_1}.\]
The first-best welfare is
\[W^\ast=b_HH+(1-b_H)\E[c]+L,\qquad\E[c]=(H-1)\Bigl[\frac{H}{H-1}-\frac{H}{H-w}-\ln\frac{H-w}{H-1}\Bigr],\]
and the best reserve obtains $W^\ast-L$. Write $\rho(H,w)=1-L/W^\ast$ for the value of the instance. We put $\rho^\ast=\rho(H_0,w_0)$ with $H_0=2.1198357$ and $w_0=0.1347338$. All the quantities above are explicit in terms of $\ln$, $\exp$ and $E_1$, and a rigorous evaluation in ball arithmetic (Appendix~\ref{sec:status}) gives
\[0.8015037351<\rho^\ast<0.8015037352.\]
Numerically, $(H_0,w_0)$ is the minimizer of $\rho(H,w)$ to the digits shown: the minimum is at $H=2.11983574\ldots$, $w=0.13473384\ldots$, and it agrees with $\rho^\ast$ to $14$ decimal places.

\step{7}{Removing the reliance on ties} In (i) the high buyer is indifferent. Replace $F$ on $[w,1]$ by $F_\xi(c)=(1-\xi(c-w))\frac{H-1}{H-c}$ and place the
remaining mass $\xi(1-w)$ at cost $H$. For small $\xi>0$ this is a distribution function, the high buyer's profit $(H-1)(1-\xi(p-w))$ is strictly
decreasing on $[w,1]$ and smaller on $(1,H)$, and the low buyers' profits remain strictly decreasing. So (i)--(iii) hold with strict preferences, (iv) is unaffected, and the
welfare and the loss change by $O(\xi)$. Taking $\xi$ small gives the bound $\rho^\ast+\delta$ for every tie-breaking.
\end{proof}

\paragraph{Is the instance optimal?} The proof optimizes over two parameters only, so a different kind of instance might do better. One half of the answer is known. The buyer in this proof is the worst one for this seller: Proposition~\ref{prop:exact} in Appendix~\ref{sec:exact} shows that the welfare guarantee against the seller of Theorem~\ref{thm:ub} is exactly $\rho^\ast$ (its three explicit conditions on the parameters are verified in ball arithmetic).
So a better upper bound would need a different seller.

\section{Gains from trade: no constant guarantee}\label{sec:gft}

For welfare a missed trade costs only its gain $v-c$, while the benchmark also contains the seller's mean cost. That cushion is what makes guarantees such as $0.784$ possible. Gains from trade have no cushion, and against a two-cost seller the guarantee already drops from $0.8706$ to $2/3$ (Section~\ref{sec:twocost}). This section shows that with many costs there is no guarantee at all.

\idea{The idea: the same trap at many scales.} The buyer's offer loses almost everything when the buyer faces many costs just below her value and is nearly indifferent between them: she offers the lowest one and keeps one of $n$ comparable trades. With a single buyer value a reserve repairs this, by forcing her up to the highest of those costs. The instance below defeats the repair by repeating the trap. There are $T$ buyers, with values $1,\dots,T$, and each has her own \emph{block} of $n$ costs just below her value, in which her profit decreases slowly with the price. A reserve can sit in one block only. The buyers below it are shut out, the buyers above it are unaffected and keep one trade each, and only one buyer is forced up. So the mechanism obtains about $n+(T-1)$ of the roughly $Tn$ comparable trades. The weights of the costs grow geometrically, so that the sellers below a buyer's own block contribute almost nothing to her profit or to her gains.

\begin{theorem}\label{thm:gft}
Let $T,n\ge1$ be integers, $\sigma>1$, $0<\eta<1/n$ and $\varepsilon=1/(\sigma-1)$, with $2T\varepsilon<1-\eta n$. There is an instance $(F,G)$ in which the seller has $Tn$ costs
and the buyer has $T$ values such that, for every tie-breaking rule,
\[\sup_r\,\mathrm{GFT}_r(F,G)\ \le\ \frac{n+T-1+2T^2\varepsilon}{Tn(1-\eta n)(1-\varepsilon)}\ \FB(F,G).\]
As $\sigma\to\infty$ and $\eta\to0$ the right-hand side tends to $\bigl(\frac1T+\frac{T-1}{nT}\bigr)\FB(F,G)$.
Consequently, buyer-offering with a reserve has no constant gains-from-trade guarantee.
\end{theorem}
With $T=n$ the limiting factor is about $2/\sqrt{K}$ for $K=Tn$ costs; the theorem does not determine the best possible dependence on $K$.
\begin{proof}
\textbf{The instance.} The seller has $Tn$ costs, indexed by $i=1,\dots,Tn$ and grouped into $T$ \emph{blocks} of $n$: block $t\in\{1,\dots,T\}$ consists of the
indices $i=(t-1)n+j$ with $j=1,\dots,n$. The cost with index $i$ has weight $f_i=\sigma^i$ (weights need not be normalized, since the ratio is unchanged by scaling), and
$F_i=f_1+\dots+f_i$, $F_0=0$. Put
\[S_t=\frac{F_{(t-1)n+1}}{2(1-\eta)},\qquad c_i=t-\frac{S_t(1-\eta j)}{F_i}\quad\text{for the index $i$ of block $t$ with local index $j$.}\]
Buyer $t\in\{1,\dots,T\}$ has value $t$ and weight $1/S_t$.

\medskip\noindent\textbf{Six facts.} Facts (1) and (2) describe the instance. Facts (3) and (4) say what each buyer offers when she is free to choose: the lowest cost of her own block. Facts (5) and (6) measure the gains: each cost of her own block is worth about the same, and everything below the block is negligible.
\begin{enumerate}[label=(\arabic*)]
\item \emph{Thin tails.} $F_{i-1}/F_i<\varepsilon$ for every $i$, because $F_{i-1}<\sigma^i/(\sigma-1)$ and $F_i\ge \sigma^i$.
\item \emph{Where the costs are.} Within block $t$, the quantity $(1-\eta j)/F_i$ decreases in $j$ and equals $1/(2S_t)$ at $j=1$. So the costs of block $t$
increase with $j$ and lie in $[t-\frac12,t)$. Hence all costs increase with $i$, and buyer $t$'s value exceeds every cost in blocks $1,\dots,t$ and is below
every cost in later blocks.
\item \emph{Own-block profits.} Posting the $j$-th cost of her own block gives buyer $t$ the profit $(t-c_i)F_i=S_t(1-\eta j)$, which is positive and
strictly decreasing in $j$.
\item \emph{Lower prices are worse.} Any price below block $t$ is accepted only by sellers in blocks $1,\dots,t-1$, so it gives buyer $t$ a profit of at most
$tF_{(t-1)n}<t\varepsilon F_{(t-1)n+1}=2(1-\eta)t\varepsilon S_t<S_t(1-\eta n)$, using $2T\varepsilon<1-\eta n$. So she strictly prefers every cost of her
own block to every lower price.
\item \emph{Own-block gains.} For the index $i$ of block $t$, $f_i(t-c_i)=(1-F_{i-1}/F_i)S_t(1-\eta j)\in[S_t(1-\eta n)(1-\varepsilon),\,S_t]$. After weighting by
$1/S_t$, buyer $t$'s first-best gains within her own block are at least $n(1-\eta n)(1-\varepsilon)$, and each single cost contributes at most $1$.
\item \emph{Cross gains.} Buyer $t$'s gains with all sellers in lower blocks are at most $tF_{(t-1)n}<2t\varepsilon S_t$, that is, at most $2T\varepsilon$ after weighting.
\end{enumerate}

\medskip\noindent\textbf{The bound.} By (5), the first-best gains are at least $Tn(1-\eta n)(1-\varepsilon)$. Fix a reserve $r$ and let $t^\ast$ be the least $t$
with $t\ge r$; if there is none, nobody trades.
\begin{itemize}
\item \emph{Buyers $t<t^\ast$} have a value below the reserve and do not trade.
\item \emph{Buyer $t^\ast$} obtains at most her first-best gains, which by (5) and (6) are at most $n+2T\varepsilon$.
\item \emph{A buyer $t>t^\ast$} may post every cost of her block, since by (2) those costs are at least $t-\frac12>r$. By (3) and (4) her unique best offer is the
lowest cost of her own block. She then trades with that cost and with everything below it, so by (5) and (6) her gains are at most $1+2T\varepsilon$.
\end{itemize}
Summing, the mechanism obtains at most $n+2T\varepsilon+(T-t^\ast)(1+2T\varepsilon)\le n+T-1+2T^2\varepsilon$. All preferences used are strict, so tie-breaking plays no role.
\end{proof}
\begin{remark}
Without a reserve the conclusion is known. Babaioff, Dobzinski and Kupfer~\cite[footnote~2]{BDK21} describe instances, with a single cost and a buyer with an equal-revenue law, on which the gains from trade of seller-offering are an arbitrarily small fraction of the first best; the mirror image of such an instance (Appendix~\ref{sec:so}) does the same for plain buyer-offering. A constant fraction is obtained by running each of the two mechanisms with probability $\frac12$~\cite{DMSW22}, and no fixed price obtains one~\cite{BD14,BD21}. In the mirrored instance the buyer has a single value $v$, and there a reserve just below $v$ makes buyer-offering nearly efficient. Theorem~\ref{thm:gft} shows that this repair does not extend: when the buyer has many values, no reserve obtains a constant fraction.

The theorem concerns reserves. By~\cite[Proposition~2.6]{DS26}, every deterministic Bayesian incentive-compatible mechanism in which the seller has a dominant strategy can be implemented as a buyer-offering mechanism with some set of
allowed offers; a designer who may allow only the top cost of each block does much better on this instance. Appendix~\ref{sec:menus} studies such sets of allowed offers when one side has two types.
\end{remark}

\section{Open questions}\label{sec:open}

\begin{itemize}
\item \textbf{The exact guarantee.} By Theorems~\ref{thm:lb} and~\ref{thm:ub} the welfare guarantee of buyer-offering with a reserve lies in $[0.784,\rho^\ast]$ with $\rho^\ast=0.8015\ldots$. We believe that
$\rho^\ast$ is the answer; it is the exact guarantee against the seller of Theorem~\ref{thm:ub} (Proposition~\ref{prop:exact}). The question matters beyond the constant: buyer-offering with a reserve was the first mechanism shown to beat every fixed price~\cite{DS26}, and its exact guarantee would say how much is gained by letting one side react to the other's distribution. Our lower bounds do not settle it, and numerically they cannot: the argument of Theorem~\ref{thm:lb}(a) gives at most about $0.778$, and that of part (b) about $0.785$ (see Remarks~\ref{rem:limits} and~\ref{rem:howfar}). Conjecture~\ref{conj:k} in Appendix~\ref{sec:conj} makes this precise for sellers with $k$ costs, with constants $\rho_k$ that we expect to decrease to $\rho^\ast$; it is proved for $k=2$
(Theorem~\ref{thm:two}) and reduced to an explicit inequality for $k=3$ (Proposition~\ref{prop:k3}).
\item \textbf{Beyond levels.} The proof of Theorem~\ref{thm:lb} chooses the reserve from levels, with weights that depend on one further number, and numerically such rules do not reach $\rho^\ast$ (see Remarks~\ref{rem:limits} and~\ref{rem:howfar}). The canonical randomized reserve of
Lemma~\ref{lem:greedy} is optimal, for the pointwise criterion~\eqref{eq:stark}, for every seller with finitely many costs. Is there an analysis of it that works for all sellers?
\item \textbf{The relaxed welfare.} Is $\inf_{F,G}\sup_r\underline{W}_r(F,G)/W^\ast(F,G)=\rho^\ast$, where $\underline{W}_r$ is the relaxed welfare of Appendix~\ref{sec:oneside}? By Lemma~\ref{lem:relaxed} the left-hand side is between $0.784$ and $\rho^\ast$. Equality would
determine the guarantee and show that the designer needs only the buyer's distribution (Proposition~\ref{prop:oneside}). For a fixed buyer distribution the inner problem is a convex program in the seller, which makes this formulation more tractable than the original one.
\item \textbf{The seller's side.} For seller-offering with a price cap we know the welfare guarantee only against buyers with two values (Theorem~\ref{thm:so}). What is it in general, and is it equal to the guarantee of
buyer-offering with a reserve?
\item \textbf{Price menus and lotteries.} With two types on one side, no set of allowed offers obtains more gains from trade than a reserve or a cap guarantees (Theorem~\ref{thm:menus}). What do price menus guarantee when both sides have three or more types, and in general? For all instances the answer lies in $[1/e,1/2]$: the better of the two plain offers obtains at least the gains of the random offerer~\cite{BWZ26}, and no Bayesian mechanism guarantees more than half~\cite{LQRW26}. And what do randomized mechanisms in which one party has a dominant strategy guarantee (Remark~\ref{rem:lottery})?
\end{itemize}

\appendix

\section{Buyer-offering without a reserve against a seller with $k$ costs}\label{sec:m1}

How much is the reserve worth? This appendix answers by determining the guarantee of the mechanism \emph{without} a reserve, for every number of costs. The answer, $1-(1-1/k)^k$, interpolates between efficiency for a single cost and the bound $1-1/e$ of~\cite{DS24} for arbitrary sellers.

\idea{The idea.} Without a reserve the only loss is shading. Suppose that the buyer offers the cost $c_j$ and skips the higher costs $c_{j+1},\dots,c_t$ below her value. She skipped each of them because it was not more profitable, and this bounds the gain that is missed at each skipped cost by her profit times $1-x_i$, where $x_i=F_{i-1}/F_i$ is the ratio of consecutive cumulative probabilities. Her profit, in turn, is at most her value times the probability $F_j$ of the costs that she does trade with, and $F_j$ is $F_t$ times the product of the same ratios. So the lost fraction is at most a product times a sum,
\[\Bigl(\prod_i x_i\Bigr)\Bigl(\sum_i(1-x_i)\Bigr).\]
An adversary wants the ratios small, to make the sum large, and large, to keep the product from vanishing. The AM--GM inequality says that the best compromise is to make them all equal, and with at most $k-1$ skipped costs this gives $(1-1/k)^k$.

\begin{theorem}\label{thm:m1}
Let the seller's cost take at most $k$ values. Then for every buyer distribution $G$ and every tie-breaking rule,
\[W_0(F,G)\ \ge\ \Bigl(1-\bigl(1-\tfrac1k\bigr)^{k}\Bigr)\,W^\ast(F,G).\]
For every $k$ the constant cannot be improved. The constants are $1,\frac34,\frac{19}{27},\frac{175}{256},\dots$; they decrease to $1-1/e$ as $k\to\infty$.
\end{theorem}
\begin{proof}
Let the costs be $0\le c_1<\dots<c_{k'}$, where $k'\le k$, with probabilities $f_i>0$, and write $F_i=f_1+\dots+f_i$ and $F_0=0$.
It suffices to prove the inequality for each fixed buyer value $v$ and then take the expectation over $v$.
Fix $v$ and let $t$ be the number of costs that are at most $v$. If $t=0$ there is no trade under either benchmark, so assume $t\ge1$.

\step{1}{The buyer's options} By the paragraph on sellers with finitely many costs in Section~\ref{sec:model}, and because a price above $v$ never gives a positive profit, the buyer
either stays out or posts one of the costs $c_1,\dots,c_t$. Posting $c_i$ is accepted by the costs $c_1,\dots,c_i$, so her profit is
\[\pi_i=(v-c_i)F_i\ \ge0\quad(1\le i\le t),\qquad \pi_0=0\ \text{ for staying out.}\]
Let $j\in\{0,\dots,t\}$ be her choice. Optimality means $\pi_j\ge\pi_i$ for all $i\le t$.

\step{2}{The loss} Let $U=\sum_{i>t}f_ic_i$ be the contribution of the sellers whose cost exceeds $v$; they never trade. The first-best welfare of the value $v$ and the welfare that the mechanism obtains for it are
\[w^\ast(v)=vF_t+U\qquad\text{and}\qquad vF_j+\sum_{j<i\le t}f_ic_i+U.\]
The loss is their difference,
\[L:=\sum_{j<i\le t}f_i\,(v-c_i).\]
If $j=0$, optimality gives $\pi_i\le0$, hence $c_i=v$, for every $i\le t$, and $L=0$. Assume $j\ge1$ from now on.

\step{3}{Using optimality} For $j<i\le t$ we have $(v-c_i)F_i=\pi_i\le\pi_j$, that is, $v-c_i\le\pi_j/F_i$. Since $f_i=F_i-F_{i-1}$,
\[L\ \le\ \pi_j\sum_{j<i\le t}\frac{F_i-F_{i-1}}{F_i}\ =\ \pi_j\sum_{j<i\le t}(1-x_i),\qquad\text{where } x_i:=\frac{F_{i-1}}{F_i}\in[0,1].\]
Moreover $\pi_j\le vF_j$, and $F_j=F_t\prod_{j<i\le t}x_i$ because the product telescopes. Hence
\[L\ \le\ vF_t\Bigl(\prod_{j<i\le t}x_i\Bigr)\Bigl(\sum_{j<i\le t}(1-x_i)\Bigr).\]

\step{4}{The key inequality} Let $n=t-j\le k'-1\le k-1$ be the number of ratios. The $n+1$ nonnegative numbers $x_{j+1},\dots,x_t$ and $n-\sum_i x_i$ sum to $n$,
so by the AM--GM inequality their product is at most $\bigl(\frac{n}{n+1}\bigr)^{n+1}$. The product is exactly the product of the two brackets above, so
\[L\ \le\ vF_t\Bigl(\frac{n}{n+1}\Bigr)^{n+1}.\]

\step{5}{Conclusion} The sequence $\bigl(1-\frac1{n+1}\bigr)^{n+1}$ increases with $n$, and $n+1\le k$, so $L\le(1-1/k)^k\,vF_t\le(1-1/k)^k\,w^\ast(v)$.

\medskip\noindent\textbf{Tightness.} Take a single buyer value $1$ and $k$ costs with
\[F_i=\Bigl(\frac{k-1}{k}\Bigr)^{k-i},\qquad c_i=1-\frac{F_1}{F_i}\qquad(i=1,\dots,k).\]
Then $c_1=0<c_2<\dots<c_k<1$, the profit $(1-c_i)F_i=F_1$ is the same for every cost, and $F_{i-1}/F_i=(k-1)/k$. The buyer is indifferent between all costs.
If she posts the lowest one, then $j=1$, $n=k-1$, $U=0$, and every inequality in Steps~3--5 is an equality, so the welfare ratio is exactly $1-(1-1/k)^k$.
Raising each $c_i$ with $i\ge2$ slightly makes her preference for $c_1$ strict, so the constant is approached under every tie-breaking rule.
\end{proof}
\begin{remark}
The guarantee $1-1/e$ for plain buyer-offering and its tightness are due to~\cite{DS24}: the example in Section~3.3 there has a single buyer value and a seller with a continuous equal-revenue law, and the instances above are its counterparts with $k$ costs. Theorem~\ref{thm:m1} refines that bound according to the number of costs, and every one of its constants is attained. For $k=1$ it says that plain buyer-offering is efficient; for $k=2$ it gives $\frac34$, which Theorem~\ref{thm:two} raises to $\rho_2=0.8706\ldots$ once a reserve is allowed; and as $k\to\infty$ it recovers both the bound of~\cite{DS24} and the fact that it cannot be improved.
\end{remark}

\section{Sellers with more costs: a conjecture}\label{sec:conj}

Theorem~\ref{thm:two} gives the exact guarantee for two costs, and Theorems~\ref{thm:lb} and~\ref{thm:ub} leave a gap for general sellers. This appendix describes what we believe the truth to be in between, for sellers with $k$ costs, and proves a structural result that reduces the first open case, $k=3$, to an explicit inequality.

The instance of Theorem~\ref{thm:ub} has a discrete analog for each $k$: costs $0=c_1<\dots<c_k=1$; buyer values $w<c_2$, then $c_2,\dots,c_{k-1}$, and $H$;
seller probabilities $F(0)=\frac{H-1}{H-w}$, $F(c_j)=\frac{H-1}{H-c_j}$; buyer probabilities equalizing the designer's loss over the $k$ reserve regimes.
Minimizing over the parameters gives values $\rho_k$: $\rho_2$ as in Theorem~\ref{thm:two}, $\rho_3=0.849633\ldots$ and $\rho_4=0.838336\ldots$ (numerical values; for $k=3$ the value of the instance is computed after Proposition~\ref{prop:k3}). The instances are discretizations of the one of Theorem~\ref{thm:ub}; the three values above decrease, and we expect $\rho_k\to\rho^\ast$ as $k$ grows.
\begin{conjecture}\label{conj:k}
For every $k$ the guarantee of buyer-offering with a reserve against sellers with $k$ costs is exactly $\rho_k$.
\end{conjecture}
Theorem~\ref{thm:two} is the case $k=2$. The cases $k\ge3$ are open, and so is the question whether $\rho^\ast$ is the guarantee for general distributions.

\subsection{A canonical randomized reserve}\label{sec:canon}

The observation of Section~\ref{sec:model} asks for a randomized reserve that satisfies a pointwise condition for every buyer value. For a seller with finitely many costs there is a best candidate, and it can be built from left to right. The reason is a monotonicity. A buyer whose value lies inside the range of the costs is hurt by the reserves \emph{above} her value, which shut her out, so her condition demands enough mass \emph{below} her value. A buyer above the top cost is never shut out and is hurt only by low reserves, which let her shade. So one should put as little mass on low reserves as the first group of buyers permits, and then test the second group. Lemma~\ref{lem:greedy} makes this precise.

In this subsection the seller has costs $0=c_1<\dots<c_k$ with probabilities $f_i>0$; we write $F_i=f_1+\dots+f_i$ and $m=\E[c]$. As in Step~0 of the proof
of Theorem~\ref{thm:two}, taking the lowest cost to be $0$ does not change the guarantee of the class. For a buyer value $v$ put
\[E(v)=\sum_{i}f_i\,(v-c_i)^+\qquad\text{and}\qquad w^\ast(v)=m+E(v),\]
the first-best gains and the first-best welfare of value $v$. For a reserve $r\ge0$ let $L(r,v)$ be the welfare lost by value $v$ under reserve $r$ when ties are
broken in the way that is worst for welfare; by Section~\ref{sec:model} the buyer chooses among finitely many offers, so this is well defined.
Exactly as in Step~2 of the proof of Theorem~\ref{thm:two}, if a probability measure $\mu$ on reserves satisfies
\begin{equation}\label{eq:stark}\int L(r,v)\,d\mu(r)\ \le\ \lambda\,w^\ast(v)\qquad\text{for all }v>0,\end{equation}
then for every buyer distribution some reserve obtains at least $(1-\lambda)W^\ast$. A reserve above $c_k$ loses at least as much as the reserve $c_k$ for every
value, so we consider measures on $[0,c_k]$.

\begin{lemma}\label{lem:mono}
Fix $v>0$.
\begin{enumerate}[label=(\alph*)]
\item $L(r,v)=E(v)$ for every $r\ge v$.
\item $L(\cdot,v)$ is nonincreasing on $[0,v)$.
\item $L(r,v)=0$ if $r<v$ and no cost lies in the open interval $(r,v)$.
\item For fixed $r$, the function $v\mapsto L(r,v)$ is left-continuous on $(r,\infty)$.
\end{enumerate}
\end{lemma}
\begin{proof}
(a) No price $p\ge r\ge v$ gives a positive profit, so in the worst case the buyer stays out and all of $E(v)$ is lost.

(b) Let $r<r'<v$. A price $p$ is accepted with probability at least $f_1>0$, so under either reserve the buyer makes a positive profit and trades. Let $p(r)$ be
the lowest profit-maximizing price under reserve $r$. If $p(r)\ge r'$, then $p(r)$ is allowed and optimal under $r'$, and the optimal prices under $r'$ are
exactly the optimal prices under $r$ that are at least $r'$; hence $p(r')=p(r)$. Otherwise $p(r')\ge r'>p(r)$. In both cases $p(r')\ge p(r)$, and the loss
$\sum_{i:\,p<c_i\le v}f_i(v-c_i)$ of a buyer who posts $p$ is nonincreasing in $p$.

(c) The buyer trades at a price $p\ge r$, hence with every cost that is at most $r$, that is, with every cost below $v$.

(d) The buyer chooses among finitely many offers, whose profits are affine functions of $v$ with distinct slopes (the acceptance probabilities). Let $o$ be the
optimal offer at $v$ with the smallest slope; it is the worst-case choice at $v$. For $v'<v$ close to $v$ it is the unique optimal offer. So the worst-case offer
is the same on an interval $(v-\varepsilon,v]$, and the loss of a fixed offer is continuous in the value.
\end{proof}

\paragraph{The smallest admissible distribution function.} Fix $\lambda\in(0,1)$. We define the distribution function $N$ of the candidate. At each value $v$ inside the range of the costs, $N(v)$ is the least mass below $v$ that the condition~\eqref{eq:stark} at $v$ allows, given the mass already placed further left. Define a function $N$ on $[0,c_k]$ from left to right: $N(0)=0$ and, for $v\in(c_j,c_{j+1}]$ with $1\le j<k$,
\begin{equation}\label{eq:rec}
N(v)=\max\Bigl\{N(c_j),\ \sup_{c_j<u\le v}\Psi(u)\Bigr\},\qquad\text{where}\qquad
\Psi(u)=1-\frac{\lambda\,w^\ast(u)-\int_{[0,c_j)}L(r,u)\,dN(r)}{E(u)}.
\end{equation}
Here $dN$ denotes the measure on $[0,c_j)$ that gives mass $N(x)$ to each interval $[0,x)$; it is determined by the values of $N$ on $[0,c_j]$, which are already
defined when $\Psi$ is needed (for $j=1$ the integral is empty). By Lemma~\ref{lem:mono}(d) and dominated convergence $\Psi$ is left-continuous on
$(c_j,c_{j+1}]$. Hence $N$ is nonnegative, nondecreasing and left-continuous, and it defines a measure on $[0,c_k)$.

\begin{lemma}[The smallest reserve distribution]\label{lem:greedy}
Let $\lambda\in(0,1)$ and let $N$ be defined by~\eqref{eq:rec}.
\begin{enumerate}[label=(\roman*)]
\item If $N(c_k)\le1$, let $\mu_\lambda$ be the probability measure on $[0,c_k]$ with $\mu_\lambda[0,x)=N(x)$ for $x\le c_k$ and with the remaining mass $1-N(c_k)$
at the point $c_k$. Then $\mu_\lambda$ satisfies~\eqref{eq:stark} for every $v\le c_k$.
\item If a probability measure $\mu$ on $[0,c_k]$ satisfies~\eqref{eq:stark} for every $v\le c_k$, then $\mu[0,x)\ge N(x)$ for every $x\le c_k$. In particular $N(c_k)\le1$.
\item For such a measure $\mu$ and every $v>c_k$, $\int L(r,v)\,d\mu(r)\ \ge\ \int L(r,v)\,d\mu_\lambda(r)$.
\end{enumerate}
Consequently, some probability measure satisfies~\eqref{eq:stark} for all $v$ if and only if $N(c_k)\le1$ and $\mu_\lambda$ satisfies~\eqref{eq:stark} for all $v>c_k$.
\end{lemma}
\begin{proof}
Let $\mu$ be a probability measure on $[0,c_k]$ and let $v\in(c_j,c_{j+1}]$. By Lemma~\ref{lem:mono}(a) and~(c), $L(r,v)=E(v)$ for $r\ge v$ and $L(r,v)=0$ for
$c_j\le r<v$. Therefore
\[\int L(r,v)\,d\mu(r)=\int_{[0,c_j)}L(r,v)\,d\mu(r)+E(v)\bigl(1-\mu[0,v)\bigr),\]
and~\eqref{eq:stark} at $v$ is equivalent to
\begin{equation}\label{eq:low}\mu[0,v)\ \ge\ 1-\frac{\lambda\,w^\ast(v)-\int_{[0,c_j)}L(r,v)\,d\mu(r)}{E(v)}.\end{equation}

\step{1}{Proof of (i)} For $\mu=\mu_\lambda$ the right-hand side of~\eqref{eq:low} is $\Psi(v)$, and $\Psi(v)\le N(v)=\mu_\lambda[0,v)$ by~\eqref{eq:rec}.

\step{2}{A comparison} Let $a\le c_k$, let $\phi\ge0$ be nonincreasing on $[0,a)$, and suppose that $\mu[0,x)\ge N(x)$ for all $x\le a$. Then
$\int_{[0,a)}\phi\,d\mu\ge\int_{[0,a)}\phi\,dN$. Indeed, $\int_{[0,a)}\phi\,d\mu=\int_0^\infty\mu\{r<a:\phi(r)>s\}\,ds$; each set $\{r<a:\phi(r)>s\}$ is an interval
$[0,b)$ or $[0,b]$; and $\mu[0,b]=\lim_{x\downarrow b}\mu[0,x)\ge\lim_{x\downarrow b}N(x)$, which is the mass that $dN$ gives to $[0,b]$.

\step{3}{Proof of (ii)} We use induction on $j$. Suppose that $\mu[0,x)\ge N(x)$ for all $x\le c_j$ (for $j=1$ this is $N(0)=0$), and let $c_j<u\le v\le c_{j+1}$. By
Lemma~\ref{lem:mono}(b), Step~2 applies to $\phi=L(\cdot,u)$ with $a=c_j$, so the right-hand side of~\eqref{eq:low} at $u$ is at least $\Psi(u)$. Hence
$\mu[0,v)\ge\mu[0,u)\ge\Psi(u)$. Also $\mu[0,v)\ge\mu[0,c_j)\ge N(c_j)$. By~\eqref{eq:rec}, $\mu[0,v)\ge N(v)$.

\step{4}{Proof of (iii)} Let $v>c_k$. By Lemma~\ref{lem:mono}(b) and~(c), $L(\cdot,v)$ is nonincreasing on $[0,c_k)$ and $L(c_k,v)=0$. Apply Step~2 with $a=c_k$.

\step{5}{The last statement} If $N(c_k)\le1$ and $\mu_\lambda$ satisfies~\eqref{eq:stark} for $v>c_k$, then by (i) it satisfies it for all $v$. Conversely, if $\mu$
satisfies~\eqref{eq:stark} for all $v$, then $N(c_k)\le1$ by (ii), and by (iii) the measure $\mu_\lambda$ satisfies~\eqref{eq:stark} for every $v>c_k$.
\end{proof}
\begin{remark}
In words: place the reserve as high as the buyers \emph{inside} the range of costs allow, and then test only the buyers above the top cost. For two costs
$\mu_\lambda$ is the measure constructed in Step~3 of the proof of Theorem~\ref{thm:two}. For a seller $F$ write $\lambda(F)$ for the infimum of the $\lambda$ that pass the test;
by~\eqref{eq:stark} the guarantee against $F$ is at least $1-\lambda(F)$.
\end{remark}

\subsection{Three costs}

For three costs the recursion can be written out, and by Lemma~\ref{lem:greedy} the conjecture becomes a statement about the buyers above the top cost only.

Let the costs be $0$, $c$ and $1$, where $0<c<1$; let $A$ be the probability of cost $0$ and $B$ the probability that the cost is at most $c$; thus $0<A<B<1$ and $m=(B-A)c+1-B$. Put $\rho=1-\lambda$,
\[g(y)=y-\frac{(y-c)B}{A},\qquad g_2(v)=v-\frac{v-1}{B},\qquad h=\frac{1-cB}{1-B}.\]
(In this subsection $g$ and $g_2$ denote these thresholds, not the function $g$ of Section~\ref{sec:ub}.) A buyer with value $y\in(c,1]$ who faces a reserve $r<c$ posts $r$ in the worst case if and only if $r\le g(y)$, and then loses $(B-A)(y-c)$. So the
recursion~\eqref{eq:rec} reads, with $N(x)=0$ for $x\le0$,
\begin{align*}
N(x)&=\Bigl(\rho-\frac{\lambda m}{Ax}\Bigr)^{\!+}&&(0<x\le c),\\
N(y)&=\max\Bigl\{N(c),\ \sup_{c<u\le y}\Bigl[\rho-\frac{\lambda m-(B-A)(u-c)\,N(g(u))}{Bu-(B-A)c}\Bigr]\Bigr\}&&(c<y\le1).
\end{align*}
\begin{proposition}\label{prop:k3}
Let $\lambda=1-\rho_3$. Suppose that for all $0<A<B<1$ and $0<c<1$ the function $N$ above satisfies $N(1)\le1$ and
\begin{align}
(B-A)(v-c)\,N(g(v))+(1-B)(v-1)\,N(g_2(v))&\ \le\ \lambda\,v&&(1<v\le h),\label{eq:k3a}\\
\bigl[(B-A)(v-c)+(1-B)(v-1)\bigr]\,N\Bigl(v-\frac{v-1}{A}\Bigr)&\ \le\ \lambda\,v&&(v>h).\label{eq:k3b}
\end{align}
Then Conjecture~\ref{conj:k} holds for $k=3$.
\end{proposition}
\begin{proof}
The instance described at the beginning of this section shows that the guarantee is at most $\rho_3$; its value is computed after this proof. For the lower bound we may scale the top cost to $1$, and by
Lemma~\ref{lem:greedy} it suffices to verify~\eqref{eq:stark} for $\mu_\lambda$ and $v>1$, where $w^\ast(v)=v$.
\begin{itemize}
\item \emph{Reserve $r<c$.} The buyer posts $r$ in the worst case if and only if $(v-r)A\ge\max\{(v-c)B,\ v-1\}$, and then she loses $(B-A)(v-c)+(1-B)(v-1)$.
Otherwise she posts $c$ and loses $(1-B)(v-1)$ if $v\le h$, and she posts $1$ and loses nothing if $v>h$.
\item \emph{Reserve $r\in[c,1)$.} She posts $r$ and loses $(1-B)(v-1)$ if and only if $(v-r)B\ge v-1$, that is, $r\le g_2(v)$. Otherwise she posts $1$.
\item \emph{Reserve $1$.} Nothing is lost.
\end{itemize}
If $v\le h$ then $(v-c)B\ge v-1$, the condition in the first case is $r\le g(v)$, and $c\le g_2(v)<1$. If $v>h$, the condition is $r\le v-(v-1)/A$, a number below $c$, and
$g_2(v)<c$. The function $N$ is continuous on $(0,1]$, so intervals with and without their right endpoint have the same mass. Integrating the losses against
$\mu_\lambda$ gives the left-hand sides of~\eqref{eq:k3a} and~\eqref{eq:k3b}.
\end{proof}
At $v=h$ the inequality~\eqref{eq:k3a} is the constraint of the buyer $H$ in the instance for $k=3$ described at the beginning of this appendix, with $H=h$ and $w=g(h)$. When $N(w)>0$ it holds with equality for
$\lambda=\lambda_h(F)$, where
\[\frac1{\lambda_h(F)}=\frac{H+U_1\bigl(1+\frac{m}{Aw}\bigr)+U_2\bigl(1+\frac{m}{Ac}\bigr)}{U_1+U_2},\qquad U_1=(B-A)(H-c),\quad U_2=(1-B)(H-1).\]

\paragraph{The value of the three-cost instance.} The number $1-\lambda_h(F)$ is the value of the instance for $k=3$. In that instance $A=\frac{H-1}{H-w}$ and $B=\frac{H-1}{H-c}$, that is, $H=h$ and $w=g(h)$; we assume $w>0$ (then $0<w<c$). The buyer has the values $w$, $c$ and $H$ with probabilities proportional to $b_w$, $b_c$ and $1$. Since $(H-w)A=(H-c)B=H-1$, the buyer $H$ is indifferent between the prices $w$, $c$ and $1$, and she strictly prefers a price below $w$ to all three. With ties broken against welfare there are three regimes.
\begin{itemize}
\item \emph{Reserve $r\le w$.} The buyer $H$ posts $r$, trades with the cost-$0$ seller only, and loses $U_1+U_2$.
\item \emph{Reserve $w<r\le c$.} The buyer $w$ is shut out and loses $Aw$. The buyer $H$ prefers the prices $c$ and $1$ to $r$, posts $c$ and loses $U_2$.
\item \emph{Reserve $r>c$.} The buyers $w$ and $c$ are shut out and lose $Aw$ and $Ac$.
\end{itemize}
So every reserve loses at least the smallest of $U_1+U_2$, $b_wAw+U_2$ and $b_wAw+b_cAc$ (before the common normalization of the buyer's probabilities), and these three numbers are equal for $b_w=U_1/(Aw)$ and $b_c=U_2/(Ac)$. With the same normalization the first-best welfare is $b_w(m+Aw)+b_c(m+Ac)+H$, and the ratio of the common loss $U_1+U_2$ to it is $\lambda_h(F)$. Decreasing $H$ slightly makes the preferences of the buyer $H$ strict, as in the tightness part of Theorem~\ref{thm:two}. Hence the guarantee against three-cost sellers is at most $1-\lambda_h(F)$ for every seller of this form.

At $A=0.636958$, $B=0.773884$, $c=0.632928$ (so $H=2.256307\ldots$ and $w=0.283952\ldots$) the formula, evaluated in exact rational arithmetic, gives $1-\lambda_h(F)=0.8496333061\ldots<0.849634$. Numerically this seller maximizes $\lambda_h$, so that $\rho_3=0.8496333061\ldots$.

\paragraph{Evidence.} As in the proof of Theorem~\ref{thm:two}, for a fixed seller the guarantee is bounded below by the value of a linear program (randomized reserve against buyer value), and on a finite grid of reserves and values the two are equal by duality.
The following numerical checks are reproduced by the ancillary scripts. For the worst two-cost seller the linear program on a grid gives $0.87052$, against the exact value $\rho_2=0.870617\ldots$; the difference is the grid error.
On eight random sellers with three and four costs, the canonical measure of Lemma~\ref{lem:greedy}, computed on the same grid, and the linear program agree to within $2.3\cdot10^{-4}$.
At the three-cost seller above, the grid computation gives $0.84943$, $0.84954$ and $0.84958$ with $200$, $400$ and $800$ reserves between consecutive costs, approaching $\rho_3=0.849633\ldots$ from below.
For four costs, the best seller inside the family has the value $0.83776$ on a grid with $250$ reserves between consecutive costs (the value without a grid is $\rho_4=0.838336\ldots$), and three unrestricted local minimizations over four-cost sellers from random starting points ended at $0.84972$, $0.85220$ and $0.83967$ on the same grid, none of them below the family's value.
These searches are local, and the grid error is about $6\cdot10^{-4}$, so the comparison is consistent with the conjecture but does not test it beyond that accuracy. We do not report searches for five or more costs.

The inequalities of Proposition~\ref{prop:k3} were also tested directly from the formulas above, with no discretization of the reserve and with $\lambda$ replaced by
$\lambda+10^{-7}$. They hold for $30{,}000$ sellers drawn uniformly in $(A,B,c)$, where the left-hand side minus the right-hand side is at most $-1.3\cdot10^{-3}$, and for $19{,}083$
Gaussian perturbations of the seller above (standard deviations $0.003$ to $0.1$). Maximizing $\lambda(F)$ over three-cost sellers from six starting points, five of them
random, returned the seller above five times, with $1-\lambda(F)=0.8496333$, and stopped at the boundary of the parameter box, with $1-\lambda(F)=0.8715$, once. The value of $v$ at which the
test is tightest is $h$ for that seller, but for most sellers it lies strictly inside $(1,h)$, so a proof has to treat several cases. The scripts are
included as ancillary files.

\section{Seller-offering with a price cap}\label{sec:so}

The methods of the previous sections are not tied to the buyer's side. In \emph{seller-offering with a price cap} the designer announces a cap $r$. The seller, knowing his
cost $c$, either stays out or offers a price $p\le r$. The buyer accepts if and only if $v\ge p$, and then trade takes place at price $p$. The seller's expected profit from
the price $p$ is $(p-c)\Pr[v\ge p]$, and he chooses an offer that maximizes it. Here the buyer has a dominant strategy. Without a cap the seller-offering mechanism has no
constant welfare guarantee~\cite{DS24,DS26}. We write $W^{r}$ and $\mathrm{GFT}^{r}$ for the expected welfare and gains from trade under the cap $r$, and we define the guarantees as in
Section~\ref{sec:model}, with $\sup_r$ taken over caps.

\paragraph{The mirror map.} Let $M$ be an upper bound on the buyer's value. Replace each buyer value $v$ by a seller cost $c'=M-v$, each seller cost $c\le M$ by a buyer value
$v'=M-c$, each price $p$ by $M-p$ and the cap $r$ by the reserve $M-r$. A seller whose cost exceeds $M$ never trades and has no gains under the first best, so he may be
ignored. The offers that are allowed, the acceptance rule, the profit of the party who makes the offer and the gains $v-c$ of each pair are the same before and after. So
seller-offering with the cap $r$ on $(F,G)$ and buyer-offering with the reserve $M-r$ on the mirrored instance have the same gains from trade and the same first-best gains.
Welfare is \emph{not} preserved: it equals $\E[c]+\mathrm{GFT}$, and the mean cost of the mirrored instance is $M-\E[v]$.

\begin{corollary}\label{cor:sogft}
\begin{enumerate}[label=(\alph*)]
\item If the buyer's value takes two values $v_1<v_2$, then for every seller distribution and every tie-breaking rule
$\max\bigl(\mathrm{GFT}^{v_1},\mathrm{GFT}^{v_2}\bigr)\ge\frac23\,\FB$, and the constant $2/3$ cannot be improved, even when every cap is allowed.
\item For $T,n,\sigma,\eta,\varepsilon$ as in Theorem~\ref{thm:gft} there is an instance in which the buyer has $Tn$ values and the seller has $T$ costs such that, for every tie-breaking rule,
$\sup_r\mathrm{GFT}^{r}$ is at most the bound of Theorem~\ref{thm:gft}. So seller-offering with a price cap has no constant gains-from-trade guarantee.
\end{enumerate}
\end{corollary}
\begin{proof}
For (a) apply the mirror map with $M=v_2$ and use Theorem~\ref{thm:twothirds}. For (b) apply it, with $M=T$, to the instance of Theorem~\ref{thm:gft}: the result is an instance with the $Tn$ buyer values $T-c_i$ and the $T$ seller costs $T-t$, and since the mirror map is its own inverse, seller-offering with a cap on this instance has the gains from trade of buyer-offering with the corresponding reserve on the instance of Theorem~\ref{thm:gft}. In (a) the mirrored seller has the two costs
$0$ and $v_2-v_1$, and the reserves $0$ and $v_2-v_1$ correspond to the caps $v_2$ and $v_1$.
\end{proof}

\begin{remark}
Lemma~\ref{lem:mono} concerns losses only, so it holds for the mirrored mechanism. The proof of Lemma~\ref{lem:greedy} uses the function $w^\ast$ only through the left-continuity
of $\Psi$. Hence both lemmas hold for seller-offering with a price cap against a buyer with finitely many values, with $w^\ast(c)=c+\E[(v-c)^+]$ and with the order reversed:
the canonical randomized cap is as \emph{low} as the sellers whose costs lie in the range of the buyer's values allow, and only the sellers with a cost below the lowest buyer value
remain to be tested. The next theorem carries this out for two values.
\end{remark}

Gains from trade transfer through the mirror map, but welfare does not, so the welfare guarantee of the cap needs its own proof. It follows the proof of Theorem~\ref{thm:two} step by step, with the roles exchanged: a cap that is too \emph{low} shuts out the sellers whose costs lie above it, and a cap that is too \emph{high} lets a seller with a low cost ask a high price, which only the buyer with the high value accepts.

\begin{theorem}\label{thm:so}
Let the buyer's value be $v_2$ with probability $b\in(0,1)$ and $v_1\in(0,v_2)$ otherwise. Put $u=v_1/v_2$ and $\bar v=b+(1-b)u$ (the buyer's mean value in units of $v_2$), and
\[\Theta(r)=\frac{b+(1-b)r}{1-r}+\frac{\bar v}{r-u},\qquad \Theta_{\min}=\min\bigl\{\Theta(r):\ u<r<1,\ br\le u\bigr\}.\]
Then for every seller distribution $F$ and every tie-breaking rule,
\[\sup_r W^{r}(F,G)\ \ge\ \Bigl(1-\frac{b}{\Theta_{\min}}\Bigr)W^\ast(F,G),\]
and the constant cannot be improved. Explicitly, with $r^\ast=\frac{u+\sqrt{\bar v}}{1+\sqrt{\bar v}}$,
\[\Theta_{\min}=\frac{(1+\sqrt{\bar v})^2}{1-u}-(1-b)\quad\text{if } br^\ast\le u,\qquad\qquad \Theta_{\min}=\Theta(u/b)\quad\text{otherwise.}\]
Consequently the welfare guarantee of seller-offering with a price cap on the class of two-value buyers is
\[\min_{b,u}\Bigl(1-\frac{b}{\Theta_{\min}}\Bigr)=\frac{2+4z_0+3z_0^2}{3+4z_0+3z_0^2}=\rho_2=0.870617\ldots,\]
where $z_0=0.75487\ldots$ is the root of $z^3+z^2-1$; it is attained at $b=\frac{z_0^2}{1+z_0^2}$ and $u=\frac{bz_0}{1+z_0}$.
\end{theorem}
\begin{proof}
\step{0}{Normalization} Dividing all values, costs and prices by $v_2$ we may assume $v_2=1$ and $v_1=u$. A seller with cost $c\ge1$ never trades and loses nothing, so for him the inequality~\eqref{eq:starso} below is trivial, and only
costs $c<1$ matter. The first-best welfare of cost $c<1$ is $w^\ast(c)=b+(1-b)\max(u,c)$; in particular $w^\ast(c)=\bar v$ for $c\le u$.

\step{1}{The loss of one cost under a cap $r\in[u,1]$} A price in $(u,r]$ is accepted only by the high buyer, so the best such price is $r$; the price $u$ is accepted by
both buyers.
\begin{itemize}
\item If $c\ge r$, the seller cannot make a positive profit and may not trade. The loss is at most $b(1-c)$.
\item If $u\le c<r$, he posts $r$ and trades with the high buyer. This is efficient: no loss.
\item If $c<u$, he posts $r$ whenever $(r-c)b\ge u-c$, that is, whenever $c\ge\chi(r):=\frac{u-rb}{1-b}$, and then misses the low buyer: the loss is $(1-b)(u-c)$.
Otherwise he posts $u$ and nothing is lost.
\end{itemize}
Thus the loss of cost $c$ under cap $r$ is at most
\[L(r,c)=b(1-c)\,[c\ge r]+(1-b)(u-c)\,[\chi(r)\le c<u].\]
For $c<u$ the condition $\chi(r)\le c$ reads $r\ge r_c:=\frac{u-(1-b)c}{b}$, and $r_c>u$.

\step{2}{A randomized cap suffices} For a fixed buyer distribution, the loss under a given cap and the first-best welfare are linear in the seller's distribution. So, as in
Step~2 of the proof of Theorem~\ref{thm:two}, it suffices to find a probability measure $\mu$ on $[u,1]$ with
\begin{equation}\label{eq:starso}\int L(r,c)\,d\mu(r)\ \le\ \lambda\,w^\ast(c)\qquad\text{for all }c\in[0,1),\end{equation}
where $\lambda=b/\Theta_{\min}$.

\step{3}{Constructing $\mu$} Let $\mu$ be the measure with
\[M(x):=\mu[u,x]=\min\Bigl\{1,\ \frac{\lambda\,(b+(1-b)x)}{b\,(1-x)}\Bigr\}\qquad(u\le x<1).\]
$M$ is positive, nondecreasing and continuous on $[u,1)$, and it equals $1$ near $1$; so $\mu$ is a probability measure with an atom $M(u)$ at the cap $u$ and no other atom.
We check~\eqref{eq:starso}.
\begin{itemize}
\item For $c\in[u,1)$ the caps that cause a loss are those with $r\le c$, so~\eqref{eq:starso} reads $b(1-c)M(c)\le\lambda(b+(1-b)c)$, which holds by the definition of $M$.
\item For $c<u$ the caps that cause a loss are those with $r\ge r_c$. If $r_c\ge1$ they have mass zero. Otherwise their mass is $1-M(r_c)$, because $\mu$ has no atom at $r_c>u$, and $(1-b)(u-c)=b(r_c-u)$, so~\eqref{eq:starso} reads
$b(r_c-u)(1-M(r_c))\le\lambda\bar v$. This is clear if $M(r_c)=1$. If $M(r_c)<1$, inserting the formula for $M$ shows that it is equivalent to $\Theta(r_c)\ge b/\lambda=\Theta_{\min}$,
which holds because $u<r_c<1$ and $br_c=u-(1-b)c\le u$.
\end{itemize}

\step{4}{The minimum of $\Theta$} Write $\Theta(r)=\frac1{1-r}+\frac{\bar v}{r-u}-(1-b)$. On $(u,1)$ it is convex and tends to infinity at both ends, and its derivative vanishes where
$r-u=\sqrt{\bar v}\,(1-r)$, that is, at $r^\ast$, where $\Theta(r^\ast)=\frac{(1+\sqrt{\bar v})^2}{1-u}-(1-b)$. If $br^\ast\le u$ this is $\Theta_{\min}$. Otherwise $\Theta$ is decreasing
on the admissible interval $(u,u/b]$ and $\Theta_{\min}=\Theta(u/b)$.

\step{5}{The worst buyer} The largest loss fraction is the supremum of $b/\Theta(r)$ over $0<b<1$ and $0<u<r<1$ with $br\le u$. For fixed $b$ and $r$ the term
$\frac{b+(1-b)u}{r-u}$ increases with $u$, so $\Theta(r)$ is smallest at $u=br$, the least value allowed, where
\[\frac{\Theta(r)}{b}=J(b,r):=1+\frac1{b(1-r)}+\frac1{(1-b)r}-\frac{1-b}{b}.\]
For fixed $b$, $J$ is convex in $r$ and is minimized where $\frac{r}{1-r}=\sqrt{b/(1-b)}=:z$. Substituting $b=\frac{z^2}{1+z^2}$ and $r=\frac{z}{1+z}$ gives
\[J=3+\frac2z+2z+z^2,\qquad \frac{dJ}{dz}=\frac{2\,(z^3+z^2-1)}{z^2}.\]
This function of $z>0$ is convex, with its minimum at the root $z_0$ of $z^3+z^2-1$. There $1/z_0=z_0^2+z_0$, so $J(z_0)=3+4z_0+3z_0^2$ and the guarantee is $1-1/J(z_0)$.
Finally put $q_0=z_0^2$. Using $z_0^3=1-z_0^2$ one checks that $q_0^3-q_0^2+2q_0-1=0$ and that $\frac{1+q_0^2+2q_0^3}{q_0^2(1-q_0^2)}=J(z_0)$. The left-hand side is $1/(1-R(q_0))$
in the notation of Theorem~\ref{thm:two}, so the guarantee equals $R(q_0)=\rho_2$.

\medskip\noindent\textbf{Tightness.} Let $\hat r$ be a minimizer of $\Theta$ in the definition of $\Theta_{\min}$. Let the seller's cost be $c_0=\chi(\hat r)\in[0,u)$ or $\hat r$, with probabilities proportional to $\frac1{\hat r-u}$ and
$\frac1{1-\hat r}$. A cap $r\le\hat r$ shuts out the seller with cost $\hat r$, and the trade with the high buyer is lost: a loss of $b(1-\hat r)$ times his probability. Under a cap $r\ge\hat r$ the seller with cost $c_0$ weakly prefers
the price $\min(r,1)$ to the price $u$, because $(\hat r-c_0)b=u-c_0$, and in the worst case misses the low buyer: a loss of $(1-b)(u-c_0)=b(\hat r-u)$ times his probability. Before the probabilities are normalized, each of the two losses equals $b$, and the first-best welfare is
\[\frac{b+(1-b)\hat r}{1-\hat r}+\frac{\bar v}{\hat r-u}=\Theta(\hat r)=\Theta_{\min}.\]
So every cap loses, in the worst case, at least the fraction $b/\Theta_{\min}$ of $W^\ast$, that is, obtains at most $1-b/\Theta_{\min}$ of it. Raising $c_0$ slightly makes the low-cost seller's preference strict for every cap $r\ge\hat r$, and a seller with cost
$\hat r$ cannot trade under a cap below $\hat r$; so the same bound is approached under every tie-breaking rule. At the worst buyer of Step~5 we have $c_0=0$, and a direct computation
shows that the instance is the one in the tightness part of Theorem~\ref{thm:two} with all values and costs divided by $H$.
\end{proof}
\begin{remark}
If $v_1=0$, every seller who can trade posts $v_2$ when there is no cap, which is efficient. Theorem~\ref{thm:so} shows that the welfare guarantee of seller-offering with a price cap
on all instances is at most $\rho_2$. In the other direction, if the seller's distribution has no atoms, the cap $r$ obtains at least the welfare of the fixed price $r$: a seller
with cost below $r$ posts a price of at most $r$ and so trades with every buyer whose value is at least $r$, and costs equal to $r$ have probability zero. Hence on such instances the guarantee is at least the fixed-price
guarantee $0.7380$~\cite{JGC26}.
\end{remark}

\section{The seller of the upper bound admits no worse buyer}\label{sec:exact}

Theorem~\ref{thm:ub} uses a particular seller and a particular buyer. Here we show that, for that seller, no other buyer distribution does better: $\rho^\ast$ is the exact guarantee against it.

\idea{The idea.} By the observation of Section~\ref{sec:model}, a lower bound for this seller needs a randomized reserve $\mu$ whose expected loss is at most $\lambda\,w^\ast(v)$ for every value $v$. If the buyer of Theorem~\ref{thm:ub} is really the worst one, then $\mu$ must lose \emph{exactly} $\lambda\,w^\ast(v)$ at every value in her support; otherwise averaging over her distribution would give a strict inequality and contradict the value of the instance. This requirement determines $\mu$. On the low values of her support it is an integral equation, which becomes a second-order differential equation and has the explicit solution $N$ below (Step~2 of the proof); below $w$ we take the smallest function that the condition allows (Step~1); and at the high value $H$ equality then holds automatically (Step~3). What remains is to check that $N$ is a distribution function and that the values above $H$, which are outside the support of the buyer, satisfy the inequality (Step~4). These are the three conditions of the proposition.

Fix $H>1$ and $0<w<1$, and let $F$ be the seller of the proof of Theorem~\ref{thm:ub}: the cost is $0$ with probability $F_0=\frac{H-1}{H-w}$, and $F(c)=\frac{H-1}{H-c}$ on $[w,1]$. Let $G$, $b_H$, $L$, $W^\ast$ and
$m=\E[c]$ be as in that proof, and put $\lambda=L/W^\ast$ and $\rho=1-\lambda$; thus $\rho=\rho(H,w)$ is the value of the instance. As there, let
\[t(x)=\frac{w}{H-w}+\ln\frac{H-w}{H-x},\qquad t_0=t(w)=\frac{w}{H-w},\qquad t_1=t(1),\]
so that the first-best gain of a value $x$ is $g(x)=xF_0$ for $x\le w$ and $g(x)=(H-1)\,t(x)$ for $w\le x\le1$. Put $\Lambda=\frac{\lambda m}{H-1}$, $x_0=\frac{\Lambda(H-w)}{\rho}$ and $C=(H-1)(t_1-t_0)$, and define
\begin{align*}
N(x)&=\Bigl(\rho-\frac{\Lambda(H-w)}{x}\Bigr)^{\!+}&&(0<x\le w),\\
N(x)&=N(w)+\int_{t_0}^{t(x)}y(s)\,ds&&(w\le x\le1),
\end{align*}
where
\[y(s)=\frac{\rho\,(s-1)+\bigl(\Lambda+\rho(1-t_0)\bigr)e^{-(s-t_0)}}{s^2}.\]

\begin{proposition}\label{prop:exact}
Suppose that
\begin{enumerate}[label=(\alph*)]
\item $x_0\le w$,
\item $N(1)\le1$, and
\item $\bigl[(w-r)F_0+C\bigr]\,N(r)\ \le\ \lambda\,\dfrac{H-w-r(H-1)}{1-w}$ for all $r\in(x_0,w)$.
\end{enumerate}
Then for every buyer distribution $G'$ and every tie-breaking rule, $\sup_rW_r(F,G')\ge\rho\,W^\ast(F,G')$. By Steps~1--6 of the proof of Theorem~\ref{thm:ub} this is attained by the buyer $G$ when ties are broken against
welfare, and by Step~7 it is approached under every tie-breaking rule by sellers arbitrarily close to $F$. In this sense the welfare guarantee against the seller $F$ is exactly
$\rho(H,w)$.
\end{proposition}
\begin{proof}
Let $\mu$ be the measure on $(0,1]$ with $\mu(0,x)=N(x)$ for $x\le1$ and with the remaining mass $1-N(1)$ at the reserve $1$. As in Step~2 of the proof of Theorem~\ref{thm:two}, it suffices to show that
$\int L(r,v)\,d\mu(r)\le\lambda\,w^\ast(v)$ for every value $v$, where $L(r,v)$ is the worst-case loss of $v$ under $r$ and $w^\ast(v)=m+g(v)$ for $v\le1$, $w^\ast(v)=v$ for $v\ge1$.

\step{0}{$\mu$ is a probability measure} The numerator $n(s)$ of $y$ satisfies $n(t_0)=\Lambda>0$, and at any point where $n'=0$ we have $\bigl(\Lambda+\rho(1-t_0)\bigr)e^{-(s-t_0)}=\rho$ and hence $n(s)=\rho s>0$. Since
$n$ is convex or increasing, $n>0$ on $[t_0,\infty)$. So $N$ is nondecreasing; by~(a), $N(w)=\rho-\Lambda/t_0\ge0$ and the two formulas agree at $w$; and $N(1)\le1$ by~(b).

\step{1}{Values $v\le w$} Under a reserve $r<v$ the buyer posts $r$, because no price in $[w,1]$ is profitable; she trades with the cost-$0$ seller and nothing is lost. Under a reserve $r\ge v$ she loses
$g(v)=vF_0$. The condition is $vF_0\,(1-N(v))\le\lambda(m+vF_0)$, that is, $N(v)\ge\rho-\frac{\lambda m}{vF_0}=\rho-\frac{\Lambda(H-w)}{v}$, which holds by the definition of $N$.

\step{2}{Values $w<v\le1$} For $p\in[w,v)$ the profit $(v-p)\frac{H-1}{H-p}$ is decreasing in $p$, and at $p=w$ it equals $(v-w)F_0$, less than the profit $(v-r)F_0$ from a price $r<w$. So under a reserve $r<w$ the
buyer posts $r$ and loses $I(w,v)$, where $I(r,v)=\int_r^v(v-c)\,dF(c)$; under a reserve $r\in[w,v)$ she posts $r$ and loses $I(r,v)$; under a reserve $r\ge v$ she loses $g(v)$. Let
\[D(v)=N(w)I(w,v)+\int_w^vI(r,v)N'(r)\,dr+g(v)\bigl(1-N(v)\bigr)-\lambda\bigl(m+g(v)\bigr).\]
We show $D\equiv0$ on $[w,1]$. First, $D(w)=g(w)(1-N(w))-\lambda(m+g(w))=0$, because $N(w)=\rho-\lambda m/g(w)$. Next, $\partial_vI(r,v)=F(v)-F(r)$, $I(v,v)=0$ and $g'=F$ give
\begin{align*}D'(v)&=\rho F(v)-F_0N(w)-\int_w^vF(r)N'(r)\,dr-g(v)N'(v),\\ D''(v)&=\rho F'(v)-2F(v)N'(v)-g(v)N''(v).\end{align*}
With $g(w)=(H-1)t_0$ and $N'(w)=\frac{y(t_0)}{H-w}=\frac{\Lambda}{t_0^2(H-w)}$ we get $D'(w)=F_0\frac{\lambda m}{g(w)}-g(w)N'(w)=0$. Finally, with $s=t(v)$ we have $N'=\frac{y}{H-v}$ and $N''=\frac{y_s+y}{(H-v)^2}$, so
\[D''(v)=\frac{H-1}{(H-v)^2}\bigl[\rho-(s+2)\,y-s\,y_s\bigr]=0,\]
because $s^2e^sy(s)=\rho(s-1)e^s+\bigl(\Lambda+\rho(1-t_0)\bigr)e^{t_0}$ has derivative $\rho se^s$.

\step{3}{Values $1<v\le H$} As in Step~2 (and, for $v=H$, in the worst case) the buyer posts the reserve $r$ if $r<1$, and she loses $\int_{\max(r,w)}^1(v-c)\,dF(c)$, which is affine in $v$; under the reserve $1$ nothing is lost.
So $D_+(v):=\int L(r,v)\,d\mu(r)-\lambda v$ is affine on $(1,H]$. As $v\downarrow1$ it tends to $-g(1)(1-N(1))\le0$, by $D(1)=0$ and $w^\ast(1)=1$. At $v=H$ it vanishes: by Steps~1 and~2 of the proof of
Theorem~\ref{thm:ub} every reserve in $(0,1]$ loses exactly $L$ against $G$, so $\iint L(r,v)\,d\mu(r)\,dG(v)=L$; by Step~2 above the low values of $G$ contribute $\lambda(W^\ast-b_HH)$ to this integral; and $L=\lambda W^\ast$.
Hence $b_H\int L(r,H)\,d\mu(r)=\lambda b_HH$.

\step{4}{Values $v>H$} For $p\in[w,1]$ the profit $(v-p)\frac{H-1}{H-p}$ is now increasing in $p$, so under a reserve $r\in[w,1]$ the buyer posts $1$ and nothing is lost. Under a reserve $r<w$ she posts $r$ if and only if
$(v-r)F_0\ge v-1$, and then she loses $\int_w^1(v-c)\,dF(c)=(v-1)-(v-w)F_0+C$. Let $r(v)$ be the largest such reserve, so that $(v-r(v))F_0=v-1$; then the loss equals $(w-r(v))F_0+C$, the mass of the reserves
that cause it is $N(r(v))$, and $v=\frac{H-w-r(v)(H-1)}{1-w}$. The required inequality is~(c) with $r=r(v)$; it is trivial when $r(v)\le x_0$.
\end{proof}

\paragraph{The parameters of Theorem~\ref{thm:ub}.} At $H_0=2.1198357$ and $w_0=0.1347338$ the three conditions hold. First, $N(w)=0.06268\ldots>0$, which is~(a). Second, $1-N(1)=0.15374\ldots>0$, which is~(b); here the integral in the definition of $N$ has the closed form
\[\int_{t_0}^{t_1}y(s)\,ds=\Bigl[\rho\,\bigl(\ln s+\tfrac1s\bigr)+\bigl(\Lambda+\rho(1-t_0)\bigr)e^{t_0}\Bigl(E_1(s)-\frac{e^{-s}}{s}\Bigr)\Bigr]_{s=t_0}^{s=t_1}.\]
Third, in~(c) the left-hand side is at most $(wF_0+C)\,N(w)=0.04494\ldots$, because $N$ is nondecreasing, while the right-hand side decreases in $r$ and equals $\lambda H=0.42077\ldots$ at $r=w$. These four numbers were enclosed rigorously in ball arithmetic (Appendix~\ref{sec:status}). Hence the welfare guarantee against the seller of Theorem~\ref{thm:ub} is exactly $\rho^\ast$.
\begin{remark}
Condition~(a) fails when $w$ is small compared with $H$ (for example for $H=2.12$ and $w=0.09$). Then the worst buyer has no values near $w$, and the guarantee against $F$ is smaller than the value $\rho(H,w)$ of the instance.
We computed the guarantee against the sellers of this family numerically, by a linear program over randomized reserves, for $42$ pairs $(H,w)$ with $1.5\le H\le2.6$ and $0.005\le w\le0.2$. In no case was it below $\rho^\ast$;
the smallest value, $0.8014$ with a grid error of about $10^{-4}$, occurred at the pair closest to the parameters of Theorem~\ref{thm:ub}.
\end{remark}

\section{Formalization in Lean and computations}\label{sec:status}

This appendix is a record, in four parts: which statements are formalized in Lean and which are not; the computations behind the computer-assisted steps and the numerical checks; the files on which the proofs rely; and the table of weights of \thmadp.

Some of the results of this paper have been formalized in Lean~4~\cite{Lean4} with Mathlib~\cite{Mathlib}; this appendix says exactly which. The Lean files are included with this submission as ancillary files; the file \texttt{README.md} there maps each statement below to its formal theorem.

\paragraph{The formal model.} We formalized the model of Section~\ref{sec:model} for sellers with finite support: an offer is either staying out or an arbitrary real price
at or above the reserve, the seller accepts if and only if his cost is at most the price, and a best response is any allowed offer whose profit is at least that of every
allowed offer. Each formal theorem quantifies over all best responses, so every tie-breaking rule is covered. The formal proofs use no assumptions beyond Lean's standard axioms.

\paragraph{Formalized statements.}
\begin{itemize}
\item \emph{The lower bound of Theorem~\ref{thm:m1}.} For costs $c_1<\dots<c_k$ with $c_1\ge0$, positive weights and nonnegative buyer values: for a single value, for
finitely many buyer types, and for an arbitrary distribution of the buyer's value (assuming the two expectations exist).
\item \emph{The lower bound of Theorem~\ref{thm:twothirds}.} For finitely many buyer types and for an arbitrary distribution of the buyer's value.
\item \emph{An instance for Theorem~\ref{thm:twothirds}.} A two-cost seller and a two-value buyer with rational parameters, taken from the family in the proof, on which every reserve,
under every tie-breaking rule, obtains at most $0.668$ of the first-best gains from trade.
\item \emph{The lower bound of Theorem~\ref{thm:two}.} For finitely many buyer types: some reserve in $(c_1,c_2]$ obtains at least $R(q)$ of the first-best welfare. The
randomized reserve is constructed as a Stieltjes measure and the averaging step is an integral. Also formalized: $R(q)\ge R(q_0)$ for every $q\ge0$, where $q_0$ is the positive root of $q^3-q^2+2q-1$.
\item \emph{An instance for Theorem~\ref{thm:two}.} A two-cost seller and a two-value buyer with rational parameters on which every reserve, under every tie-breaking rule, obtains
at most $0.871$ of the first-best welfare.
\item \emph{Theorem~\ref{thm:gft}.} A variant of the instance in which the cumulative seller weights are $\sigma^i$, so that the ratio of consecutive cumulative weights is exactly $1/\sigma$:
for $2T<\sigma$, $0<\eta$ and $\eta n<1$, the first-best gains are at least $Tn(1-1/\sigma)(1-\eta n)$ and, for every reserve and every profile of best responses, the mechanism's gains
are at most $n+T-1+2T^2/\sigma$. Consequently, for every $N\ge1$ there is an instance on which the mechanism obtains at most a $7/N$ fraction of the first-best gains from trade.
\item \emph{Lemma~\ref{lem:pair}(b) for sellers with finite support.} For a seller with nonnegative costs and weights that sum to one, a reserve $r\ge0$, and any best response $p\le v$ of the value $v$ with $F(p)>0$: with $y=F(p)$,
the realized gains are at least $\widetilde\tau(y)$, and $\widetilde\tau(y)\le y\,w^\ast(v)$ (Steps~1 to~4, including the three facts of Step~2). Consequently, if $z>0$ is a lower bound for every $y\in(0,1]$ with
$\widetilde\tau(y)\le y\,w^\ast(v)$, the realized gains are at least $\widetilde\tau(z)$; this is the form in which the lemma is used. Fact (i) is proved through a discrete logarithmic inequality,
$\sum_{i\in B}f_i\big/\bigl(a_0+\sum_{j\in B:\,c_j\le c_i}f_j\bigr)\le\ln\frac{a_0+\sum_{j\in B}f_j}{a_0}$.
\item \emph{The inequalities of Lemma~\ref{lem:pair}(c) for sellers with finite support.} For a seller as in the previous item with $m>0$, reserves $0\le r\le r'<v$, and any best response $p\le v$ under the reserve $r$ with profit $\pi>0$:
the realized gains are at least $\pi+E(r)$; the profit under $r'$ is at most $\pi$; and (J1)--(J4) hold, both in the direct form in which they are derived in the proof and after the logarithmic change of variables, as stated in the lemma.
Here (J2) is proved through a second discrete inequality: if the total weight at or below each position $q\in[r,r']$ is at most $\pi/(v-q)$, then $(r'-r)a_0+\sum_{i}f_i(r'-c_i)\le\pi\ln\frac{v-r}{v-r'}$; and (J3) follows from (J2) at $r'=v-\pi$
and $F\le1$.
\end{itemize}

\paragraph{Not formalized.} Theorem~\ref{thm:lb}, Theorem~\ref{thm:ub} and Proposition~\ref{prop:exact} are not formalized, and neither are Proposition~\ref{prop:oneside} and the facts in Remark~\ref{rem:three} of Appendix~\ref{sec:oneside}. For Theorem~\ref{thm:lb}(a) the missing pieces are: Lemma~\ref{lem:pair} for sellers with infinite support; the convexity statement at the end of part (c) and the last step of part (b) (Step~5); the reduction of Step~1; and the computation of Step~4, which is verified by the interval-arithmetic program described there and not by Lean. For part (b) the inequalities (K1) and (K2) and the computation are, in addition, not formalized. Theorem~\ref{thm:ub} and Proposition~\ref{prop:exact} use
the exponential integral and a differential equation. Also not formalized: the tightness of Theorem~\ref{thm:m1} for general $k$, the limiting tightness statements of Theorems~\ref{thm:twothirds} and~\ref{thm:two}, Theorem~\ref{thm:two} for buyer
distributions with infinite support, and the results of Appendices~\ref{sec:conj} and~\ref{sec:so}. Theorem~\ref{thm:menus}(b) of Appendix~\ref{sec:menus} is not formalized either; its part~(a) rests on Theorem~\ref{thm:twothirds}, whose lower bound is formalized, and on the mirror map.

\paragraph{Computations.}
\begin{itemize}
\item \emph{The upper bound (Theorem~\ref{thm:ub}, Proposition~\ref{prop:exact}).} The constant $\rho^\ast=\rho(H_0,w_0)$ of Theorem~\ref{thm:ub} and the four numbers used for Proposition~\ref{prop:exact} at $(H_0,w_0)$ were enclosed in ball arithmetic (Arb, through \texttt{python-flint}, $256$ bits) by the ancillary program \texttt{certify\_arb.py}. It evaluates the closed forms given in the text at the exact decimals $H_0$ and $w_0$, uses no quadrature, and confirms $0.8015037351<\rho^\ast<0.8015037352$, $0<b_H<1$, $N(w)>0.0626$, $1-N(1)>0.1537$ and $(wF_0+C)N(w)<0.05<0.42<\lambda H$. In addition, $\rho(H,w)$ was evaluated numerically to 30 digits, as were the solution of~\eqref{eq:ode} and the constancy of
$L(r)$ computed from its definition. Discretized versions of the instance were evaluated in exact rational arithmetic ($0.806418$ with $32$ points).
\item \emph{Explicit instances.} The instance of
Theorem~\ref{thm:gft} was evaluated exactly for $T=n\le8$ ($0.2349$ at $T=n=8$, against the bound $0.2385$). The families in the tightness parts of
Theorems~\ref{thm:twothirds}, \ref{thm:two} and~\ref{thm:m1} were evaluated in exact rational arithmetic and agree with the stated formulas.
\item \emph{Seller-offering.} For Theorem~\ref{thm:so}, the formula was compared with a direct simulation of the mechanism combined with a linear program over randomized caps (14 random buyers, differences
at most $4\cdot10^{-4}$, the grid error), the instances of the tightness part were evaluated in exact rational arithmetic for four rational choices of $(b,u,\hat r)$ and agree with
$1-b/\Theta(\hat r)$, and the identities of Step~5 were verified symbolically. The script is included as an ancillary file.
\item \emph{Lemma~\ref{lem:pair} and Theorem~\ref{thm:lb}(a).} For Section~\ref{sec:lb}, part (b) of Lemma~\ref{lem:pair} was compared with a direct simulation of the mechanism on $59{,}675$ pairs of a reserve and a value for $1{,}500$ random sellers and on $800$ pairs for
sellers of the extremal shape; the simulated ratio was never below the bound, and came within $10^{-6}$ of it. For part (c), the inequalities (J1)--(J4) and the bound on the realized gains were evaluated on $85{,}108$ pairs of a reserve and a value
for $1{,}200$ sellers with the $71$ reserves of Table~\ref{tab:cert} in place; all hold, up to rounding errors of $10^{-14}$, and the smallest simulated value of the weighted ratio was $0.7786$. Solving the convex program of Step~1 in floating
point at the levels and at the midpoints between them gives $\min_aQ(a)\approx0.7781$. The verification of Step~4 took between $17$ seconds and six minutes on the machines we used, and was run on the files exactly as packaged. Both verifiers need only Python's standard library and \texttt{mpmath}; they were last run with Python~3.13 and \texttt{mpmath}~1.4.1. The scripts and the certificates are included as ancillary files.
\item \emph{\thmadp.} For \thmadp, the mixtures were found by alternating between the convex program of Step~1, with (K1) and (K2), on a grid of buyer levels that contains the levels of the reserves and a linear program for the weights; the grid had $141$ levels for the six classes outside $[0.44,0.60]$ and $123$ levels for the eight classes of width $0.02$. The certificates were then produced as for part (a), by cutting an interval of buyer levels into smaller ones until the bound of Step~3 exceeded $0.78401$. The verification of all fourteen classes was run on the files exactly as packaged. The fourteen mixtures were also simulated on $892$ sellers, with the buyer's actual offers, ties broken against welfare, and no relaxation: $400$ random sellers with $2$ to $14$ costs, $37$ two-cost sellers, the three-cost seller of Appendix~\ref{sec:conj}, discretizations of the seller of Theorem~\ref{thm:ub} and of $150$ other sellers of the same equal-revenue form, $300$ sellers of the extremal shape of Remark~\ref{rem:pair}, and discretizations of a uniform, an exponential and a Pareto law. For each seller the program computes $x(F)$, which ranged from $0.219$ to $1$, takes the mixture of a class that contains it, and evaluates $\sum_i\theta_i\,\varrho_{r(s_i)}(v)$ on a grid of more than $2{,}000$ buyer values. The smallest value found was $0.7848$, for a seller of the extremal shape; for the seller of Theorem~\ref{thm:ub} it was $0.7850$. The inequalities (K1) and (K2) were checked on all $46{,}613{,}271$ pairs of a reserve and a value that were examined, and none was violated. This is a test on these instances and plays no part in the proof; the program and the record of its output are in the ancillary files.
\item \emph{The sharper links.} The inequalities (J5) and (J2$'$) of Remark~\ref{rem:three} of Appendix~\ref{sec:oneside} were evaluated on $38{,}509$ pairs of reserves for random sellers with finite support; both hold up to rounding errors of $10^{-14}$.
\item \emph{One-sided reserves.} For Appendix~\ref{sec:oneside}, Proposition~\ref{prop:oneside}(b) was tested on five buyer distributions on a grid of $29$ prices: for each, a reserve mixture was computed from the buyer distribution alone, as the dual solution of a linear program, and its welfare (the true welfare, not the relaxed one) was evaluated against $3{,}000$ sellers; it was never below the value of the linear program. The search described at the end of that appendix is numerical evidence and is not used in any proof.
\item \emph{Proposition~\ref{prop:exact}, further checks.} For Proposition~\ref{prop:exact}, in addition to the enclosures above, the quantities in conditions (a)--(c) were evaluated with $40$ significant digits (condition~(c) at $2{,}001$ points), the identity $\int L(r,H)\,d\mu(r)=\lambda H$ was confirmed to $40$ digits for six pairs $(H,w)$,
and the guarantee computed by a linear program agreed with $\rho(H,w)$ to grid accuracy at the four of these pairs at which the conditions hold.
\item \emph{Price menus.} For Appendix~\ref{sec:menus}, the instances $I_\delta$ of Theorem~\ref{thm:menus} were evaluated in exact rational arithmetic for $\delta\in\{\frac12,\frac1{10},\frac1{100},\frac1{1000}\}$: the best fixed price, the best reserve, the best cap and the best menu on each side all obtain exactly $2/(3-\delta)$ of the first-best gains from trade, and the lottery of Remark~\ref{rem:lottery} obtains the fraction stated there. The best menu is computed by enumerating the monotone assignments of the offering party's types to the acceptance levels of the other side and testing each for prices that make it incentive compatible, which is a system of difference constraints. The numbers of Remark~\ref{rem:menusearch} come from a randomized local search with the same evaluator in floating point; the two instances reported there were re-evaluated in exact rational arithmetic. This is a search, not a proof, and it plays no part in Theorem~\ref{thm:menus}. The programs are in the ancillary folder \texttt{price\_menus}.
\end{itemize}

\paragraph{Files.} Table~\ref{tab:adaptweights} lists the weights of \thmadp. The proofs of Theorems~\ref{thm:lb} and~\ref{thm:ub} and the last step of Proposition~\ref{prop:exact} rely on the ancillary files of Table~\ref{tab:hashes} and on no others. In the two verifiers every linear inequality is formed from exact rationals: the tangent points of the certificates, which are stored as floating-point numbers, are read as the rationals they are, and the slope of the supporting line of (J4) is such a rational, whose intercept is then enclosed in interval arithmetic. No interval of the certificate of \thmadp\ needs a separate argument: each carries tangent points and multipliers.

\begin{table}[ht]
\centering\scriptsize
\begin{tabular}{ll}
\toprule
file (in \texttt{anc/}) & SHA-256\\
\midrule
\texttt{lower\_bound/mixture.json} & \texttt{dd74501e440d098c072d64a6de61696acf27c85ac2c8a81ff6c120b96912ab7d}\\
\texttt{lower\_bound/certificate.json.gz} & \texttt{fd9469f8eae0bfbeac7fa015a29fec5a401d4bdc112152e8491690b1c91a31ac}\\
\texttt{lower\_bound/verify\_certificate.py} & \texttt{056969fe1de508e77671d1b6c0c910272b9a6e05e3ef49c294be469af0b288e9}\\
\texttt{lower\_bound/adaptive\_mixtures.json} & \texttt{6482f5633d6a3e2e86c0b451630261617cbd53968f1d8930895970ece97dee2d}\\
\texttt{lower\_bound/adaptive\_certificate.json.gz} & \texttt{3da541a2ed5c8984ddd2dc1a618b1daf0cd391e4d4c843c43416584c880ccdbc}\\
\texttt{lower\_bound/verify\_adaptive.py} & \texttt{9fca83b5d67e8bd41d54bb37836431ed19e91b1b2785f2ef75484b11742e49f9}\\
\texttt{equal\_revenue/certify\_arb.py} & \texttt{a246fea0a3ca3adebc59f0f0821cf35b4337f702c8841814fa68981d62f66f7f}\\
\bottomrule
\end{tabular}
\caption{The ancillary files on which the computer-assisted steps rely, with their SHA-256 digests.}\label{tab:hashes}
\end{table}

\begin{table}[ht]
\centering\scriptsize
\setlength{\tabcolsep}{2pt}
\begin{tabular}{c|cccccccccccccc}
\toprule
 & \multicolumn{14}{c}{class $h$}\\
$s_i$ & 1 & 2 & 3 & 4 & 5 & 6 & 7 & 8 & 9 & 10 & 11 & 12 & 13 & 14\\
\midrule
0.10 & -- & -- & -- & .000004 & .000004 & -- & -- & .000003 & .000006 & .000005 & .000005 & -- & -- & --\\
0.12 & -- & -- & -- & .000001 & .000001 & -- & -- & .000001 & .000001 & .000001 & .000001 & .001792 & -- & --\\
0.14 & -- & -- & .000002 & .000307 & -- & -- & -- & -- & .000104 & .001550 & .001097 & -- & -- & --\\
0.16 & .000083 & .000031 & -- & .000002 & .000004 & .000050 & .000047 & .000001 & .000001 & .000003 & .000004 & -- & -- & .020901\\
0.18 & -- & -- & -- & -- & -- & -- & -- & -- & .000002 & .000006 & .000002 & -- & -- & .055662\\
0.20 & -- & -- & -- & .000003 & .000004 & -- & -- & .000001 & .000002 & .000008 & .000013 & -- & .014408 & .012543\\
0.22 & -- & -- & -- & .000003 & .000007 & -- & -- & .000008 & .000012 & .000012 & .000028 & .010488 & .075677 & .012705\\
0.24 & -- & -- & -- & .000002 & .000008 & .000001 & -- & .000008 & .000014 & .000119 & .023835 & .051550 & .014669 & .012717\\
0.26 & -- & -- & -- & .000003 & .000003 & .005308 & .018067 & .027117 & .023448 & .060349 & .076860 & .045551 & .014739 & .012824\\
0.28 & -- & -- & .023981 & .022765 & .042159 & .046203 & .049183 & .052602 & .077622 & .048777 & .016783 & .016351 & .015134 & .013250\\
0.30 & .011364 & .028327 & .037584 & .045198 & .035784 & .037563 & .032463 & .030162 & .018027 & .017472 & .016950 & .016352 & .015245 & .013384\\
0.32 & .032586 & .036586 & .015787 & .018819 & .020221 & .019802 & .019317 & .018839 & .018363 & .017823 & .017256 & .016867 & .015703 & .013884\\
0.34 & .024156 & .016338 & .016701 & .020858 & .020727 & .020134 & .019614 & .019128 & .018654 & .018197 & .017690 & .017093 & .016031 & .014215\\
0.36 & .013932 & .017624 & .018970 & .021535 & .021076 & .020613 & .020084 & .019593 & .019118 & .018623 & .018094 & .017531 & .016476 & .014600\\
0.38 & .016228 & .019030 & .021470 & .022034 & .021526 & .021050 & .020604 & .020131 & .019670 & .019216 & .018711 & .018275 & .017172 & .015288\\
0.40 & .019185 & .020029 & .023058 & .022609 & .022138 & .021638 & .021121 & .020667 & .020227 & .019806 & .019359 & .018795 & .017602 & .015798\\
0.42 & .020960 & .021347 & .024089 & .023232 & .022804 & .022357 & .021901 & .021371 & .020856 & .020421 & .019967 & .019422 & .018334 & .016452\\
0.44 & .022384 & .023970 & .025131 & .023895 & .023486 & .023088 & .022682 & .022263 & .021798 & .021258 & .020713 & .020400 & .019363 & .017405\\
0.46 & .023606 & .025876 & .025769 & .024798 & .024290 & .023866 & .023468 & .023075 & .022680 & .022286 & .021815 & .021169 & .020032 & .018085\\
0.48 & .025434 & .027743 & .027009 & .025911 & .025452 & .024928 & .024426 & .023998 & .023592 & .023196 & .022759 & .022470 & .021289 & .019306\\
0.50 & .026521 & .028475 & .027684 & .026937 & .026571 & .026185 & .025765 & .025270 & .024756 & .024287 & .023831 & .023267 & .022216 & .020169\\
0.52 & .028162 & .029930 & .028909 & .028110 & .027738 & .027366 & .027001 & .026629 & .026243 & .025816 & .025289 & .024639 & .023486 & .021486\\
0.54 & .030551 & .031605 & .030903 & .029640 & .029173 & .028767 & .028377 & .027992 & .027607 & .027229 & .026797 & .026553 & .025319 & .023089\\
0.56 & .032061 & .032727 & .032115 & .031426 & .031039 & .030601 & .030161 & .029714 & .029269 & .028853 & .028389 & .027788 & .026680 & .024402\\
0.58 & .034222 & .034502 & .033855 & .033207 & .032879 & .032526 & .032160 & .031782 & .031381 & .030958 & .030464 & .029812 & .028567 & .026455\\
0.60 & .037386 & .037312 & .036540 & .035371 & .035013 & .034657 & .034301 & .033940 & .033568 & .033192 & .032746 & .032534 & .031346 & .028763\\
0.62 & .039552 & .039256 & .038667 & .038003 & .037658 & .037308 & .036951 & .036579 & .036179 & .035774 & .035277 & .034627 & .033323 & .030972\\
0.64 & .043120 & .042447 & .042006 & .040922 & .040595 & .040248 & .039899 & .039544 & .039186 & .038832 & .038395 & .038190 & .036824 & .034194\\
0.66 & .046400 & .045384 & .044946 & .044380 & .044099 & .043799 & .043480 & .043142 & .042774 & .042402 & .041938 & .041278 & .040020 & .037151\\
0.68 & .050286 & .049293 & .048853 & .048414 & .048170 & .047908 & .047638 & .047354 & .047035 & .046703 & .046241 & .045519 & .044091 & .041181\\
0.70 & .055694 & .054570 & .054301 & .053197 & .052948 & .052691 & .052419 & .052127 & .051815 & .051501 & .051075 & .051016 & .049615 & .046027\\
0.72 & .061021 & .059632 & .059596 & .059282 & .059139 & .058951 & .058737 & .058496 & .058204 & .057896 & .057418 & .056660 & .055017 & .052263\\
0.74 & .067366 & .066069 & .066035 & .065897 & .065797 & .065671 & .065531 & .065374 & .065174 & .064966 & .064606 & .063910 & .062451 & .058736\\
0.76 & .075843 & .075163 & .075507 & .074666 & .074683 & .074669 & .074619 & .074529 & .074393 & .074242 & .073883 & .074016 & .072453 & .068863\\
0.78 & .085190 & .085052 & .085628 & .085794 & .085853 & .085835 & .085802 & .085762 & .085628 & .085473 & .085118 & .084351 & .082820 & .079740\\
0.80 & .076707 & .051682 & .034904 & .032710 & .028887 & .026210 & .024170 & .022765 & .022527 & .022679 & .026532 & .031734 & .053898 & .093243\\
0.85 & -- & -- & -- & .000001 & .000001 & .000007 & .000012 & .000006 & .000011 & .000014 & .000012 & -- & -- & .014247\\
0.90 & -- & -- & -- & .000008 & .000005 & -- & -- & -- & -- & .000039 & -- & -- & -- & --\\
0.95 & -- & -- & -- & .000056 & .000058 & -- & -- & .000027 & .000053 & .000016 & .000047 & -- & -- & --\\
\bottomrule
\end{tabular}
\caption{The weights $\theta^h_i$ of Theorem~\ref{thm:lb}(b), for the $39$ levels $s_i$ and the fourteen classes of Table~\ref{tab:adapt}. An entry $.012345$ stands for $0.012345$, and ``--'' for $0$. Every column sums to exactly one. The same numbers are in the ancillary file \texttt{adaptive\_mixtures.json}.}\label{tab:adaptweights}
\end{table}

\section{Reserves that depend on one distribution only}\label{sec:oneside}

In Theorem~\ref{thm:lb} the designer may look at both distributions. If the reserve may be random, one of them is enough, and it can be either one. For the seller's distribution this is immediate from the proof of Theorem~\ref{thm:lb}. For the buyer's
distribution it follows from a convexity property of the bound that the proof uses, which we isolate first.

\idea{The idea.} For a fixed seller the welfare is linear in the buyer's distribution, and that is why one randomized reserve can serve all buyers. For a fixed buyer the welfare is \emph{not} convex in the seller's distribution, because the price that the buyer offers depends on it. But the proof of Theorem~\ref{thm:lb} never uses the exact welfare. It uses a lower bound, the \emph{relaxed welfare} defined next, which counts the buyer's profit and the gains below the reserve and ignores the rest. The relaxed welfare is a supremum of linear functions of the seller's distribution, hence convex, and a minimax argument then produces a randomized reserve that depends on the buyer only.

For a seller distribution $F$, a reserve $r$ and a value $v$ let $\Pi_r(v)=\sup_{p\ge r}(v-p)F(p)$ be the largest profit that the value $v$ can make under the reserve $r$, and define the \emph{relaxed welfare}
\[\underline{w}_r(v)=\begin{cases}m+E(r)+\Pi_r(v)&\text{if }v>r,\\ m&\text{if }v\le r,\end{cases}\qquad\qquad \underline{W}_r(F,G)=\int\underline{w}_r\,dG.\]

\begin{lemma}\label{lem:relaxed}
\begin{enumerate}[label=(\alph*)]
\item $W_r(F,G)\ge\underline{W}_r(F,G)$ for every reserve $r$ and every tie-breaking rule.
\item For a fixed $G$ and a fixed $r$, the map $F\mapsto\underline{W}_r(F,G)$ is convex and $F\mapsto W^\ast(F,G)$ is linear: for $F=tF_1+(1-t)F_2$ with $0\le t\le1$,
\begin{align*}\underline{W}_r(F,G)&\le t\,\underline{W}_r(F_1,G)+(1-t)\,\underline{W}_r(F_2,G),\\ W^\ast(F,G)&=t\,W^\ast(F_1,G)+(1-t)\,W^\ast(F_2,G).\end{align*}
\item For every seller distribution $F$ with finite positive mean, the levels $s_i$ and the weights $\theta_i=\theta^h_i$ of \thmadp, where $h$ is a class that contains $x(F)$, satisfy $\sum_i\theta_i\,\underline{w}_{r(s_i)}(v)\ge0.784\,w^\ast(v)$ for every value $v$. The same holds with $0.775$ for the levels and weights of Table~\ref{tab:cert}, which do not depend on $F$.
\end{enumerate}
\end{lemma}
\begin{proof}
(a) Let $v>r$. If $\Pi_r(v)>0$, the buyer posts a price $p\ge r$ with profit $\Pi_r(v)$, and by Step~1 of the proof of Lemma~\ref{lem:pair}(b) the realized gains are $\Pi_r(v)+E(p)\ge\Pi_r(v)+E(r)$. If $\Pi_r(v)=0$, then $F=0$ on $[r,v)$, so
$E(r)=0$ and $\underline{w}_r(v)=m$. For $v\le r$ we also have $\underline{w}_r(v)=m$, and the welfare is always at least $m$.

(b) The quantities $m=\int c\,dF$, $E(r)=\int(r-c)^+dF$ and $w^\ast(v)=\int\max(v,c)\,dF$ are linear in $F$, and $\Pi_r(v)$ is a supremum of the linear functions $F\mapsto(v-p)F(p)$.

(c) The proofs of the two parts of Theorem~\ref{thm:lb} use the welfare under a reserve through three bounds only: $\varrho_r(v)\ge a$; the bound $\varrho_{r_i}(v)\ge a(1+e_i+e^{\zeta_i})$ of Lemma~\ref{lem:pair}(c); and, for $a<\frac1{1000}$, the bound of
Lemma~\ref{lem:pair}(b); the inequalities (J1)--(J4), (K1) and (K2) are statements about $F$ and about the profit $\pi_i=\Pi_{r_i}(v)$. The first two are bounds on $\underline w$: indeed $\underline{w}_r(v)\ge m=a\,w^\ast(v)$, and for $r_i<v$ and $m=1$ we have $\underline{w}_{r_i}(v)=1+e_i+\pi_i$. The third also holds for $\underline w$. To see this, let $r<v$ with
$\alpha(r)>\alpha(v)$, let $\pi=\Pi_r(v)$ and put $y'=\pi/(v-r)\in(0,1]$. Before taking logarithms, (J3) and (J4) read
\[E(v)-E(r)\le\pi\,(1-\ln y')\qquad\text{and}\qquad(v-r)+\frac{E(r)}{y'}\le w^\ast(v).\]
The first gives $\pi+E(r)\ge\widetilde\tau(y')$, with $\widetilde\tau$ as in~\eqref{eq:Tlow}. The second gives $\pi=(v-r)y'\le y'w^\ast(v)-E(r)$, and inserting this into the first gives $\widetilde\tau(y')\le y'\,w^\ast(v)$. Step~5 of the proof of
Lemma~\ref{lem:pair}(b), with $y'$ in place of $y$, now gives $\underline{w}_r(v)\ge(a+y_0(s,a))\,w^\ast(v)$.
\end{proof}

\begin{proposition}\label{prop:oneside}
\begin{enumerate}[label=(\alph*)]
\item \emph{The seller's distribution is enough.} Let the reserve be $r(s_i)$ with probability $\theta^h_i$, for the levels and weights of \thmadp, where $h$ is a class that contains $x(F)$. This randomized reserve depends on $F$ only, and for every buyer distribution $G$
and every tie-breaking rule its expected welfare is at least $0.784\,W^\ast(F,G)$.
\item \emph{The buyer's distribution is enough.} Let $G$ have finite support and let $\varepsilon>0$. There is a probability distribution $\theta$ on a finite set $\mathcal R$ of reserves, depending on $G$ and $\varepsilon$ only, such that for every seller distribution $F$
with finite mean and every tie-breaking rule
\[\sum_{r\in\mathcal R}\theta_r\,W_r(F,G)\ \ge\ (0.784-\varepsilon)\,W^\ast(F,G).\]
\end{enumerate}
\end{proposition}
\begin{proof}
(a) This is what the proof of \thmadp\ shows: the levels are fixed, the weights depend on $F$ only, and the bound holds for every single buyer value.

(b) We may assume $\E_G[v]>0$. Let $v_{\max}$ be the largest value in the support of $G$, put $\delta=\varepsilon\,\E_G[v]$, and let $\mathcal R$ consist of $0$, the values in the support of $G$, and the multiples of $\delta$ in $[0,v_{\max}]$.

\emph{Claim~1: for every $F$, $\max_{r\in\mathcal R}\underline{W}_r(F,G)\ge(0.784-\varepsilon)W^\ast(F,G)$.} If $\E[c]=0$, the cost is $0$ almost surely, so $\Pi_0(v)=v$ and $\underline{W}_0(F,G)=\E_G[v]=W^\ast(F,G)$, and the reserve $0\in\mathcal R$ will do; so let $\E[c]>0$. Integrating Lemma~\ref{lem:relaxed}(c) against $G$ gives $\sum_i\theta_i\underline{W}_{r(s_i)}(F,G)\ge0.784\,W^\ast(F,G)$, so some reserve $\hat r$, which may depend on $F$,
has $\underline{W}_{\hat r}(F,G)\ge0.784\,W^\ast(F,G)$. If $\hat r\ge v_{\max}$ then $\underline{W}_{\hat r}=m\le\underline{W}_0$. Otherwise let $r'$ be the largest element of $\mathcal R$ with $r'\le\hat r$. Then $\hat r-r'\le\delta$, and no value of the buyer lies in
$(r',\hat r]$, because every such value belongs to $\mathcal R$. So the same values exceed $r'$ and $\hat r$. For each of them $E(r')\ge E(\hat r)-(\hat r-r')$, because $F\le1$, and $\Pi_{r'}(v)\ge\Pi_{\hat r}(v)$. Hence
$\underline{W}_{r'}\ge\underline{W}_{\hat r}-\delta\ge0.784\,W^\ast-\varepsilon\,\E_G[v]$, and $W^\ast(F,G)\ge\E_G[v]$.

\emph{Claim~2: one mixture works for all sellers.} Put $\rho'=0.784-\varepsilon$ and let $\mathcal K$ be the set of vectors $y\in\mathbb{R}^{\mathcal R}$ for which there is a seller distribution $F$ with finite mean and $y_r\ge\underline{W}_r(F,G)-\rho'W^\ast(F,G)$ for all $r\in\mathcal R$.
By Lemma~\ref{lem:relaxed}(b) the set $\mathcal K$ is convex, and by Claim~1 no point of $\mathcal K$ has all its coordinates negative. By the separating hyperplane theorem there is a vector $\theta\ne0$ with $\theta\cdot y\ge\theta\cdot z$ for all $y\in\mathcal K$ and all $z$ with
negative coordinates. Since $\mathcal K$ contains $y+z$ for every $y\in\mathcal K$ and every $z\ge0$, we get $\theta\ge0$, and letting $z\to0$ we get $\theta\cdot y\ge0$ on $\mathcal K$. Normalize $\theta$ to have sum one. Then
$\sum_r\theta_r\underline{W}_r(F,G)\ge\rho'W^\ast(F,G)$ for every $F$, and Lemma~\ref{lem:relaxed}(a) completes the proof.
\end{proof}

\begin{remark}
Part (a) holds for every single buyer value. For comparison, a single reserve that depends on $F$ only obtains at most $0.7159$ in that sense, and~\cite{DS26} point out that this does not exclude a better guarantee for a distribution over
reserves; part (a) gives one. (The dual solution of the linear program in~\cite{DS26} gives $0.746$ in the same way.) For fixed-price mechanisms it is known that a randomized price that depends on one of the two distributions only achieves the same guarantee as a price that depends on both~\cite{CW23} (see also~\cite{LRW23} for the buyer's distribution); there the welfare is linear in each distribution separately. Proposition~\ref{prop:oneside} is a counterpart for buyer-offering with a reserve, at the level of the bound $0.784$.

The two parts rest on different facts. For a fixed seller the welfare is linear in $G$, so it suffices to find a randomized reserve that is good against every single buyer value, which is what the proof of Theorem~\ref{thm:lb} does. For a fixed buyer distribution the welfare is not
convex in $F$, because the price that the buyer posts depends on $F$. The relaxed welfare $\underline{W}_r$ is convex in $F$, and this is why part (b) is stated with the constant of \thmadp. The proof gives more: for every $G$ with finite support,
randomized reserves that depend on $G$ only guarantee $\inf_F\sup_r\underline{W}_r(F,G)/W^\ast(F,G)$, up to $\varepsilon$. Part (b) is not constructive. For a given $G$ and a given finite set of possible costs, $\theta$ is the dual solution of a linear
program.

On the instance of Theorem~\ref{thm:ub} every buyer posts the reserve, so that $\underline{W}_r=W_r$ there, and the infimum of $\sup_r\underline{W}_r/W^\ast$ over all instances is at most $\rho^\ast$. We searched for instances with a smaller value on a grid of $29$ prices: the outer search runs over buyer
distributions, and for each of them the worst seller is found exactly by a linear program, which is possible because of Lemma~\ref{lem:relaxed}(b). On that grid the discretized instance of Theorem~\ref{thm:ub} has value $0.8099$. Two runs that started from it found nothing smaller. Two runs that started from random buyer distributions reached $0.8105$ and $0.8117$ after about $26{,}000$ and $31{,}000$ steps, and the instances they approached have the shape of the instance of Theorem~\ref{thm:ub}: a seller with an atom at cost $0$ and otherwise the equal-revenue law of the highest buyer value, and a buyer with an atom at the top and a decreasing density below. This is numerical evidence only.
If the infimum is $\rho^\ast$, then the guarantee of buyer-offering with a reserve is $\rho^\ast$, and it is achieved, up to $\varepsilon$, by randomized reserves that depend on the buyer's distribution only.
\end{remark}

\begin{remark}[Three further facts]\label{rem:three}
The following statements are not used in the proofs of this paper. We record them because they sharpen or restate the tools of Section~\ref{sec:lb}.

\emph{(i) Sharper links between reserves.} In the setting of Lemma~\ref{lem:pair}(c), with $m=1$, put $\varphi_i=\pi_i/(v-r_i)=e^{\zeta_i-\ell_i}$. Then
\begin{align*}
&\text{(J5)}\quad \varphi_1\le\varphi_2\le\dots\le\varphi_n\le1,\\
&\text{(J2$'$)}\quad e_{i+1}-e_i\ \le\ \pi_i\Bigl(1+\ln\frac{\varphi_{i+1}}{\varphi_i}\Bigr)-\pi_{i+1}\qquad(1\le i<n).
\end{align*}
For (J5), let $p\ge r_i$ be a price below $v$. If $p\ge r_{i+1}$, then $\frac{(v-p)F(p)}{v-r_i}\le\frac{(v-p)F(p)}{v-r_{i+1}}\le\varphi_{i+1}$. If $p<r_{i+1}$, then $\frac{(v-p)F(p)}{v-r_i}\le F(p)\le F(r_{i+1})\le\varphi_{i+1}$, because $F$ is nondecreasing and
the price $r_{i+1}$ is allowed under the reserve $r_{i+1}$. Taking the supremum over $p$ gives $\varphi_i\le\varphi_{i+1}$, and $\varphi_n\le1$ is part of (J1). For (J2$'$), on $[r_i,r_{i+1}]$ we have $F(p)\le\pi_i/(v-p)$ by~\eqref{eq:ic} and $F(p)\le F(r_{i+1})\le\varphi_{i+1}$.
Let $\hat p=v-\pi_i/\varphi_{i+1}$. Then $r_i\le\hat p\le r_{i+1}$: the first inequality is $\varphi_i\le\varphi_{i+1}$ and the second is $\pi_{i+1}\le\pi_i$. Using the first bound on $[r_i,\hat p]$ and the second on $[\hat p,r_{i+1}]$,
\[e_{i+1}-e_i=\int_{r_i}^{r_{i+1}}F\ \le\ \pi_i\ln\frac{v-r_i}{v-\hat p}+\varphi_{i+1}\,(r_{i+1}-\hat p)=\pi_i\ln\frac{\varphi_{i+1}}{\varphi_i}+\pi_i-\pi_{i+1}.\]
The inequality (J5) is linear in $(\ell,\zeta)$, and (J2$'$) reads $\ln\bigl(e_{i+1}-e_i+e^{\zeta_{i+1}}\bigr)\le\zeta_i+\ln\bigl(1+(\ell_i-\zeta_i)-(\ell_{i+1}-\zeta_{i+1})\bigr)$, with a convex left-hand side and a concave right-hand side. It implies (J2), because
its right-hand side equals $\pi_i(\ell_i-\ell_{i+1})+\pi_i\,(1-\ln t-1/t)$ with $t=\pi_i/\pi_{i+1}\ge1$, and $1-\ln t-1/t\le0$. Numerically the gain is small: with (J5) and (J2$'$) added, the value of the convex program of Step~1 for the mixture of Table~\ref{tab:cert} rises from $0.7781$ to $0.7783$,
and the best value for the $39$ levels of \thmadp, without classes, rises from $0.7759$ to $0.7773$ (floating-point values on grids of buyer levels). So for these mixtures the joint bound of Lemma~\ref{lem:pair}(c) is already close to the truth, in line with the simulated values reported in Appendix~\ref{sec:status}.

\emph{(ii) A criterion that is pointwise in the seller's cost.} Let $G$ be a buyer distribution with finite mean, let $\mu$ be a probability measure on reserves, let $0<\rho<1$, and for every reserve $r$ and every value $v>r$ let $p(r,v)\in[r,v]$ be a price, measurable in $(r,v)$; it need not be the price
that the buyer would post. Suppose that for every cost $c\ge0$
\begin{equation}\label{eq:costwise}(1-\rho)\,c+\int\!\!\int_{v>r}\Bigl[(r-c)^++\bigl(v-p(r,v)\bigr)\mathbf 1\{c\le p(r,v)\}\Bigr]\,dG(v)\,d\mu(r)\ \ \ge\ \ \rho\,\E_{v\sim G}\bigl[(v-c)^+\bigr].\end{equation}
Then $\int W_r(F,G)\,d\mu(r)\ge\rho\,W^\ast(F,G)$ for every seller distribution $F$ with finite mean and every tie-breaking rule. Indeed, by Lemma~\ref{lem:relaxed}(a) and the definition of $\Pi_r$,
\[W_r(F,G)-m\ \ge\ \int_{v>r}\bigl[E(r)+\Pi_r(v)\bigr]\,dG(v)\ \ge\ \int_{v>r}\Bigl[E(r)+\bigl(v-p(r,v)\bigr)F\bigl(p(r,v)\bigr)\Bigr]\,dG(v),\]
and the last integrand is the expectation over $c\sim F$ of the bracket in~\eqref{eq:costwise}. Integrating~\eqref{eq:costwise} over $c\sim F$ therefore gives $(1-\rho)m+\int(W_r-m)\,d\mu\ge\rho\,\FB$, that is, $\int W_r\,d\mu\ge\rho\,(m+\FB)$. With $p(r,v)=r$ the
double integral is the expected gain of the fixed price $r$ against the cost $c$, and~\eqref{eq:costwise} is the condition under which a randomized fixed price that depends on $G$ only guarantees $\rho$ in~\cite[Section~3, inequality~(2) of the arXiv version]{LRW23}. The freedom to choose $p(r,v)$ is what buyer-offering adds: a buyer with a high value may be counted at a price above the reserve. The criterion does not by itself give a constant: one still has to find, for every $G$, a measure $\mu$ and prices $p(r,v)$ that satisfy it, and the worst $G$ solves a problem that is not convex.

\emph{(iii) Buyers above the highest cost.} Suppose that $F(\bar c)=1$ for some $\bar c$ and that $b=\Pr_G[v>\bar c]>0$. Let $G'$ be obtained from $G$ by moving the mass above $\bar c$ to its conditional mean $H=\E_G[v\mid v>\bar c]$. Then $W^\ast(F,G')=W^\ast(F,G)$ and $\sup_r\underline{W}_r(F,G')\le\sup_r\underline{W}_r(F,G)$.
Indeed, $w^\ast(v)=v$ for $v\ge \bar c$, which gives the first statement. For $r\le \bar c$ and $v>\bar c$ the function $v\mapsto\underline{w}_r(v)=m+E(r)+\Pi_r(v)$ is convex, as a supremum of affine functions, so Jensen's inequality gives $\underline{W}_r(F,G')\le\underline{W}_r(F,G)$. For $r>\bar c$ we have $\underline{w}_r(v)=v$ for $v>r$, hence
$\underline{W}_r(F,G')\le m\Pr_G[v\le \bar c]+bH=\underline{W}_{\bar c}(F,G)$. So in the question about the relaxed welfare in Section~\ref{sec:open} one may assume that the buyer has at most one value above the seller's highest cost.
\end{remark}

\section{Price menus}\label{sec:menus}

A reserve restricts the buyer's offers to $[r,\infty)$, and a cap restricts the seller's offers to $[0,r]$. This appendix allows an arbitrary set of offers, on either side. For gains from trade with two types on one side nothing is gained: the guarantee remains $2/3$.

\begin{definition}[Price menus]\label{def:menu}
A \emph{menu} is a nonempty closed set $O\subseteq[0,\infty)$. In \emph{buyer-offering with the menu $O$} the buyer, knowing her value $v$, either stays out or offers a price $p\in O$; the seller accepts if and only if $c\le p$, and the buyer chooses an offer that maximizes her profit $(v-p)F(p)$. In \emph{seller-offering with the menu $O$} the seller, knowing his cost $c$, either stays out or offers a price $p\in O$; the buyer accepts if and only if $v\ge p$, and the seller chooses an offer that maximizes his profit $(p-c)\Pr[v\ge p]$. We write $\mathrm{GFT}_O$ and $\mathrm{GFT}^O$ for the expected gains from trade of the two mechanisms, for a given tie-breaking rule.
\end{definition}

Buyer-offering with the reserve $r$ is the menu $[r,\infty)$, seller-offering with the cap $r$ is the menu $[0,r]$, and a one-point menu $\{p\}$ is the fixed price $p$. Profit-maximizing offers exist. For the buyer this is shown as in Section~\ref{sec:model}, on the compact set $O\cap[0,v]$. For the seller, $p\mapsto\Pr[v\ge p]$ is nonincreasing and left-continuous, hence upper semicontinuous, and $p\,\Pr[v\ge p]\to0$ as $p\to\infty$ because the buyer's value has a finite mean; so a positive supremum of his profit is attained on a compact subset of $O$. By~\cite[Proposition~2.6]{DS26}, buyer-offering with a set of allowed offers is the general form of a deterministic Bayesian incentive-compatible mechanism in which the seller has a dominant strategy, and symmetrically for the buyer.

\idea{The idea of the upper bound.} The instance has three pairs of types with gains: a low buyer with the low cost ($A$), a high buyer with the low cost ($B$), and a high buyer with the high cost ($C$), with $A=C$. The pairs $A$ and $C$ need different prices: $A$ trades only at a price of at most $1$, and $C$ only at a price of at least $\bar c>1$. If the buyer chooses from a menu that contains a price for $A$, the high buyer prefers that price to any price that would serve $C$, so $C$ is lost; if the menu contains no such price, $A$ is lost. The same happens when the seller chooses. Whatever the menu, one of the two equal pairs is lost.

\begin{theorem}\label{thm:menus}
\begin{enumerate}[label=(\alph*)]
\item If the seller's cost takes two values, some reserve obtains at least $\frac23\,\FB$; if the buyer's value takes two values, some cap does. Both statements hold for every tie-breaking rule.
\item For every $\delta\in(0,1)$ there is an instance $I_\delta=(F,G)$ with two costs and two values such that, for every menu $O$ and every tie-breaking rule,
\[\max\bigl(\mathrm{GFT}_O(F,G),\ \mathrm{GFT}^O(F,G)\bigr)\ \le\ \frac{2}{3-\delta}\,\FB(F,G),\]
with equality, under every tie-breaking rule, for the fixed price $\frac12$.
\end{enumerate}
Consequently, on the class of instances in which one side has two types, and on the class in which both sides do, the gains-from-trade guarantee of price menus, that is, the infimum over the instances of the supremum over the menus on either side, is exactly $2/3$.
\end{theorem}
\begin{proof}
(a) This is Theorem~\ref{thm:twothirds} and Corollary~\ref{cor:sogft}(a); the reserves and the caps used there are menus.

\smallskip
(b) We use one fact throughout. A profit-maximizing offer that is accepted with positive probability has a nonnegative profit. Hence a buyer who trades at the price $p$ has $v\ge p$ and trades only with costs $c\le p$, and a seller who trades at the price $p$ has $c\le p$ and trades only with values $v\ge p$. In particular every trade has nonnegative gains, so the gains of each type are at most its first-best gains.

\smallskip\noindent\emph{The instance.} Let
\[\bar c=\frac{1+\delta}{\delta^2},\qquad H=\frac{(1+\delta)^2}{\delta^2},\]
so that $1<\bar c<H$. The seller's cost is $0$ with probability $\delta$ and $\bar c$ with probability $1-\delta$. The buyer's value is $1$ with probability $1-\delta^2$ and $H$ with probability $\delta^2$. Thus $F(p)=\delta$ for $0\le p<\bar c$ and $F(p)=1$ for $p\ge\bar c$, while $\Pr[v\ge p]$ equals $1$ for $p\le1$, $\delta^2$ for $1<p\le H$, and $0$ for $p>H$.
The pair of the cost $\bar c$ and the value $1$ has no gains, because $\bar c>1$. Since $H-\bar c=(1+\delta)/\delta$, the other three pairs contribute
\begin{align*}
A&=\delta(1-\delta^2)\cdot1=\delta(1-\delta^2) &&\text{(low buyer with cost $0$)},\\
B&=\delta\cdot\delta^2\cdot H=\delta(1+\delta)^2 &&\text{(high buyer with cost $0$)},\\
C&=(1-\delta)\,\delta^2\,(H-\bar c)=\delta(1-\delta^2) &&\text{(high buyer with cost $\bar c$)}.
\end{align*}
So $A=C$, $\FB=A+B+C=\delta(1+\delta)(3-\delta)$ and $A+B=B+C=2\delta(1+\delta)=\frac{2}{3-\delta}\,\FB$. The construction rests on two strict inequalities:
\begin{equation}\label{eq:menuineq}
\text{(i)}\quad \delta\,(H-1)=\frac{1+2\delta}{\delta}\ >\ \frac{1+\delta}{\delta}=H-\bar c,\qquad\qquad\text{(ii)}\quad \delta^2\,\bar c=1+\delta\ >\ 1.
\end{equation}

\smallskip\noindent\emph{Buyer-offering with a menu $O$.} Fix a tie-breaking rule. The low buyer trades only at a price $p\le1$, hence only with the cost $0$; she contributes at most $A$, and nothing if $O\cap[0,1]=\emptyset$. The high buyer contributes at most her first-best gains $B+C$. Suppose that $O$ contains a price $p_0\le1$. Offering $p_0$ gives the high buyer the profit $\delta(H-p_0)\ge\delta(H-1)$, whereas every price $p\ge\bar c$ gives her $H-p\le H-\bar c$. By~\eqref{eq:menuineq}(i) no price in $[\bar c,\infty)$ is profit-maximizing for her. So she stays out or offers a price below $\bar c$, trades only with the cost $0$, and contributes at most $B$. Therefore $\mathrm{GFT}_O\le A+B$ if $O\cap[0,1]\ne\emptyset$, and $\mathrm{GFT}_O\le B+C$ otherwise.

\smallskip\noindent\emph{Seller-offering with a menu $O$.} Fix a tie-breaking rule. The seller with cost $\bar c$ trades only at a price $p\ge\bar c>1$, hence only with the high buyer and only if $p\le H$; he contributes at most $C$, and nothing if $O\cap[\bar c,H]=\emptyset$. The seller with cost $0$ contributes at most his first-best gains $A+B$. Suppose that $O$ contains a price $p_0\in[\bar c,H]$. Offering $p_0$ gives the seller with cost $0$ the profit $\delta^2p_0\ge\delta^2\bar c$, whereas every price $p\le1$ gives him $p\le1$. By~\eqref{eq:menuineq}(ii) no price in $[0,1]$ is profit-maximizing for him. So he stays out or offers a price above $1$, which only the high buyer can accept, and contributes at most $B$. Therefore $\mathrm{GFT}^O\le B+C$ if $O\cap[\bar c,H]\ne\emptyset$, and $\mathrm{GFT}^O\le A+B$ otherwise.

\smallskip\noindent\emph{Conclusion.} In all four cases the gains are at most $B+\max(A,C)=A+B=\frac{2}{3-\delta}\,\FB$. Under the fixed price $\frac12$, that is, buyer-offering with the menu $\{\frac12\}$, the low buyer's profit from offering is $\delta/2>0$ and the high buyer's is $\delta(H-\frac12)>0$; both offer under every tie-breaking rule and trade with the cost $0$, so the gains are $A+B$.

\smallskip
The last statement follows: by (a) the guarantee is at least $2/3$ on the larger class, and by (b) it is at most $\inf_\delta\frac{2}{3-\delta}=\frac23$ on the smaller one.
\end{proof}

\begin{remark}[All sets of offers]
The proof of part (b) uses no property of the set $O$, and it bounds every profit-maximizing choice. So the bound holds for every set of allowed offers, closed or not, whenever profit-maximizing offers exist, and hence, by~\cite[Proposition~2.6]{DS26}, for every deterministic mechanism of the kind considered there in which one of the two parties has a dominant strategy. For comparison, the second best guarantees $8/9$ of the first-best gains from trade when both sides have two types and $4/5$ when one side does~\cite{LQW26b}.
\end{remark}

\begin{remark}[Lotteries]\label{rem:lottery}
Theorem~\ref{thm:menus}(b) concerns deterministic menus, and the restriction cannot be dropped. On $I_\delta$ let the buyer choose between two options: to offer the price $\bar c$, or to offer the price $1$ on the understanding that this offer is passed on to the seller only with probability $q=\frac{1+\delta}{1+2\delta}$. The seller accepts an offer that reaches him if and only if it covers his cost, so he keeps a dominant strategy. The high buyer's profit is $H-\bar c$ from the first option and $q\,\delta(H-1)$ from the second; by~\eqref{eq:menuineq}(i) these are equal for this $q$, so offering $\bar c$ is profit-maximizing for her; the low buyer has a negative profit from the first option and zero profit from the second. With ties broken in favour of trade, the gains from trade are $qA+B+C$, that is, a fraction
\[\frac{qA+B+C}{\FB}=1-\frac{\delta(1-\delta)}{(1+2\delta)(3-\delta)}\]
of the first best, which tends to $1$ as $\delta\to0$. Lowering $q$ slightly, and the price of the second option to slightly below $1$, makes both preferences strict at an arbitrarily small loss. So randomized mechanisms in which one party has a dominant strategy are strictly stronger than price menus, and Theorem~\ref{thm:menus} says nothing about them.
\end{remark}

\begin{remark}[More than two types]\label{rem:menusearch}
The constant $2/3$ does not extend beyond two types. A randomized local search (Appendix~\ref{sec:status}) found an instance with three costs and three values on which every menu, on either side, obtains at most $0.6015$ of the first-best gains from trade, and an instance with four costs and four values on which every menu obtains at most $0.5978$. On both instances the best fixed price, the best reserve and the best cap obtain the same fraction as the best menu, although on other instances a menu obtains strictly more than every reserve and every cap. These are numerical findings, and the search had not converged; we do not know the guarantee of price menus for three or more types, nor for general distributions.
\end{remark}

\end{document}